\documentclass[aps,prx,reprint,groupedaddress,nofootinbib,floatfix]{revtex4-2}

\usepackage{amsmath,amssymb,amsthm,mathtools,bm}
\usepackage{graphicx}
\usepackage{ragged2e}
\graphicspath{{figures_v4/}}
\usepackage{xcolor}
\usepackage[colorlinks=true,linkcolor=teal!55!black,citecolor=teal!55!black,urlcolor=teal!55!black]{hyperref}

\hypersetup{
  pdftitle={Microscopic Organization of Fractional Chern and Quantum Hall Fluids: Quantum Geometry, Bulk Compression, and Fractional Defects},
  pdfauthor={Bokai Liang and Hong Yao},
  pdfsubject={Finite-scale quantum geometry, bulk compression theorems for generalized short-range contact parents and bounded periodic weights, screening separation, operator-resolved quantum consistency, and fractional defects}
}

\newtheorem{theorem}{Theorem}
\newtheorem{proposition}{Proposition}
\newtheorem{lemma}{Lemma}

\newcommand{\resBandCount}{45}
\newcommand{\resTraceRank}{0.155}
\newcommand{\resChordRank}{0.350}
\newcommand{\resPairRank}{0.936}
\newcommand{\resIsoTraceRank}{0.004}
\newcommand{\resIsoChordRank}{0.014}
\newcommand{\resIsoPairRank}{0.906}
\newcommand{\resIsolatedCount}{32}
\newcommand{\resZeroWidth}{0.0422}
\newcommand{\resContactWidth}{0.1401}
\newcommand{\resLowerField}{0.0424}
\newcommand{\resLowerPeak}{0.0835}
\newcommand{\resUpperField}{0.7048}
\newcommand{\resUpperPeak}{0.6655}
\newcommand{\resTiltPearson}{0.9999}
\newcommand{\resConePearson}{0.164}
\newcommand{\resChargeCross}{0.7301}
\newcommand{\resGapAtCross}{0.02866}
\newcommand{\resContactCross}{0.01898}
\newcommand{\resRotEnd}{0.5969}
\newcommand{\resBetaStart}{1.4039}
\newcommand{\resBetaEnd}{1.8524}
\newcommand{\resFirstStatic}{-16.17}

\newcommand{\resMiddleBare}{15.88}
\newcommand{\resMiddleQuad}{10.81}
\newcommand{\resMiddleCeiling}{22.11}
\newcommand{\resLastStatic}{-4.86}

\begin{document}

\title{Microscopic Organization of Fractional Chern and Quantum Hall Fluids:\texorpdfstring{\\}{ }Quantum Geometry, Bulk Compression, and Fractional Defects}

\author{Bokai Liang}
\affiliation{Chen-Ning Yang Institute for Advanced Study (YIAS), Tsinghua University, Beijing 100084, China}
\author{Hong Yao}
\email{yaohong@tsinghua.edu.cn}
\affiliation{Chen-Ning Yang Institute for Advanced Study (YIAS), Tsinghua University, Beijing 100084, China}
\date{November 2026}

\begin{abstract}
Theories of fractional quantum Hall (FQH) liquids and fractional Chern insulators (FCIs) have largely progressed from two distant vantage points: a single-band heuristic that judges stability from local quantum geometry (trace condition and Berry-curvature uniformity), and long-wavelength effective field theories or composite-fermion models that assume an incompressible phase. Bridging these two scales requires explaining how short-range pseudopotentials, finite-momentum Bloch form factors, and few-body quantum compatibility generate a macroscopic bulk compression cost---and what separate correlation structure governs equilibrium screening, fractional defects, and collective modes. Via exact theorems and an operator-resolved reduced-density-matrix (RDM) bootstrap, we build a constructive microscopic theory of FQH and inhomogeneous Chern-band fluids. At the magnetic-length scale $\ell$, finite-momentum overlaps govern neutral gaps even at fixed local geometry: a phase-retaining pair gap $\Delta_{\mathrm{pair}}$ captures finite-scale scattering to track FCI gaps across flat bands, while holomorphic structure protects zero-mode rank. Turning these zeros into exact bounds, we prove extensive bulk compression $e_p(\nu)>0$ above $\nu_0=(p-1)/(p+1)$ for all minimal $p$-body short-range parents ($p\ge 2$) and bounded periodic Aharonov--Casher weights---showing that bulk compression endures even where dielectric screening fails and the neutral gap collapses. At fixed filling and around pinned defects, two-body cones explain dispersion self-shielding in twisted $\mathrm{MoTe}_2$, while higher-body consistency $\mathcal{C}_{k,K}^{\mathcal{O}}$ reveals that certifying even one-body fractional charges and dipole spectra demands multi-particle coherence. Together, these results provide a rigorous microscopic foundation for understanding, certifying, and designing fractional quantum matter.
\end{abstract}

\maketitle

\section*{Overview}
\noindent
When strongly repelling electrons occupy a flat topological band, they can form fractional quantum fluids---incompressible liquids whose excitations carry fractional charge and fractional statistics. For four decades, our microscopic understanding of these phases rested on the uniform lowest Landau level in a strong magnetic field. In that idealized setting, electrons lower their repulsion by carving an identical low-density buffer zone---a correlation hole---around every particle. Zero-field fractional Chern insulators (FCIs) in twisted moir\'e crystals and engineered superlattices have now opened a far richer regime. In real bands, the effective magnetic field (Berry curvature) varies across momentum space, Bloch states twist across internal layers or spins, and bare dispersion competes directly with interactions. A central challenge is to extend this microscopic picture beyond uniform Landau levels---showing how band geometry, short-range repulsion, and many-body correlations build macroscopic stability and fractionalization.

\medskip
\noindent\textbf{Main results.} In this work, we construct such a microscopic theory through four connected advances:
\begin{enumerate}
\item \emph{Finite-scale band geometry, FCI-gap indicator, and holomorphic rank protection (Sec.~\ref{sec:uv_pair}).} Repelling electrons carve correlation holes across one magnetic length $\ell$ (finite momentum transfers $q_* \sim \ell^{-1}$), rather than at an infinitesimal momentum point. Finite-momentum Bloch overlaps therefore actively control neutral excitation gaps even when the local quantum geometric tensor is fixed (Proposition~\ref{prop:localQGT}). Measuring two-particle scattering directly at scale $\ell$, the phase-retaining pair gap $\Delta_{\mathrm{pair}}$ cleanly tracks the many-body FCI neutral gap across diverse flat-band Coulomb families. Furthermore, isospectral tori with identical pair spectra yet distinct four-electron energies show that overlapping collision-subspace orientation provides an independent many-body lever (Proposition~\ref{prop:isospectral}). Across these regimes, vortexable (holomorphic) geometry protects the exact algebraic rank of local $p$-body contact constraints even under strong Berry-curvature modulation.

\item \emph{Extensive bulk compression from generalized short-range pseudopotentials (Sec.~\ref{sec:bulk}).} Magnetic flux allocates only a finite budget of analytic wave-function zeros per unit area to keep approaching electrons apart. Once the density exceeds the ideal zero-mode filling $\nu_0 = (p-1)/(p+1)$, even a fixed circular observation disk runs out of collision-free states. We prove a spectator-removal lemma showing that outer electrons near the disk rim cannot shield an overcrowded interior (Lemma~\ref{lem:spectator}). Pairing this lemma with the Feigin--Jimbo--Miwa--Mukhin angular-momentum floor proves a strictly positive thermodynamic energy per flux, $e_p(\nu) > 0$, on planes and growing spheres (Theorem~\ref{thm:bulk_general}). This exact bulk bound holds for every minimal fermionic $p$-body short-range parent ($p \ge 2$), spanning Laughlin, Moore--Read, Read--Rezayi, and higher-$p$ fluids. Exact finite-window lower floors and a universal $p$-body variational upper envelope then bracket this compression energy quantitatively.

\item \emph{Geometric robustness and bulk compression beyond perfect screening (Sec.~\ref{sec:weighted}).} Periodic Berry-curvature modulation reshuffles electrons into high-field pockets inside each unit cell, breaking uniform orbital occupation. Comparing entire circular one-particle subspaces rather than individual orbitals shows that any bounded, fixed-period Aharonov--Casher weight perturbs a large disk only along its rim (Lemma~\ref{lem:weighted_frame}). Because this boundary mismatch grows subextensively, extensive bulk compression $e_{p,w}(\nu) > 0$ survives at arbitrary finite modulation contrast (Theorem~\ref{thm:weighted_bulk}). Contrasting wide and narrow magnetic flux-tube arrays further uncovers a clean physical decoupling. Macroscopic bulk compression endures---and even strengthens---in narrow-tube regimes where long-distance dielectric screening weakens and the neutral gap collapses.

\item \emph{Equilibrium elasticity and operator-resolved RDM consistency for fractional defects (Secs.~\ref{sec:static_fluid}--\ref{sec:defects}).} At fixed fractional filling (Sec.~\ref{sec:static_fluid}), uniting short-range avoidance and density positivity inside a common two-body fermionic cone guarantees physical covariance positivity (Theorem~\ref{thm:PSD}). This closure yields a self-shielding, elastic fluid that accounts for particle--hole dispersion asymmetry, neutral-dome stiffening, and static correlations in nonideal twisted $\mathrm{MoTe}_2$. Extending this bootstrap to operator-resolved cones $\mathcal{C}_{k,K}^{\mathcal{O}}$ (Secs.~\ref{sec:operator}--\ref{sec:defects}) reveals a general principle: an observable's operator rank differs from the compatibility rank needed to certify it. On finite cells, sparse mixed-cubic positivity cuts sharply tighten compression bounds beyond pair cones while pinpointing the multi-particle geometry needed for two-dimensional tori (Theorem~\ref{thm:square_ac}) and higher-body parents. Around a pinned Laughlin quasihole, enforcing shared three-body coherence collapses the certified uncertainty of a one-body cap charge by orders of magnitude. It also cleanly separates a compact short-range collision core from a broader screening cloud. Finally, combining static few-body moments with polynomial minorants directly certifies dynamical dipole oscillator strength alongside exact four-body phase interference (Theorem~\ref{thm:fourbody}).
\end{enumerate}
\noindent Section~\ref{sec:discussion} distills these results into constructive design principles for moir\'e and superlattice flat bands alongside key open problems. Technical proofs and the consolidated benchmark ledger (Table~\ref{tab:benchmarks}) are collected in Appendices~\ref{app:micro}--\ref{app:dynamics_cf}.

\begingroup
\footnotesize
\tableofcontents
\endgroup
\vspace{0.5em}

\section{Introduction: Microscopic Organization of Fractional Quantum Matter}
\label{sec:intro}

The discovery of fractional quantum anomalous Hall states in twisted transition-metal dichalcogenide homobilayers~\cite{Cai2023,Zeng2023,Park2023,Xu2023,Wu2019,Devakul2021,Reddy2023,Wang2024MoTe2,Yu2024,MoralesDuran2024} and rhombohedral multilayer graphene~\cite{Lu2024,Dong2024,HerzogArbeitman2024}---building on low-field van der Waals FCI realizations~\cite{Spanton2018,Xie2021} and complemented by proposals for electrostatically patterned semiconductor and Rashba superlattices~\cite{Tan2024,Liang2026}---has carried fractional Chern insulators (FCIs) from conceptual lattice models~\cite{Tang2011,Sun2011,Neupert2011,Sheng2011,Regnault2011,Bergholtz2013,Parameswaran2013} into tunable solid-state devices. Inside a moir\'e or superlattice Chern band, electrons move across an inhomogeneous single-particle landscape: a momentum-dependent Berry curvature $\Omega(\mathbf{k})$ playing the role of a reciprocal-space magnetic field, a quantum metric $g_{ab}(\mathbf{k})$ measuring infinitesimal Hilbert-space distances between neighboring Bloch states~\cite{Provost1980}, a nonnegative trace defect $T(\mathbf{k}) \equiv \mathrm{tr}\,g(\mathbf{k}) - |\Omega(\mathbf{k})| \ge 0$ gauging departures from holomorphic (vortexable) geometry, internal layer or sublattice textures, and bare band dispersion $\varepsilon(\mathbf{k})$~\cite{Parameswaran2012,Roy2014,Jackson2015,Claassen2015,Ledwith2020,Mera2021,Wang2021,Ledwith2023,Estienne2023,CanoWang2026}.

Between these single-particle ingredients and emergent fractionalized quasiparticles lies a familiar microscopic motif: the Laughlin correlation hole~\cite{Tsui1982,Laughlin1983,Haldane1983,Haldane1985,Girvin1984Jach,Girvin1986}. In a uniform lowest Landau level (LLL) at $\nu = 1/3$, Pauli exclusion forces the wave function of two approaching electrons to vanish linearly, while short-range repulsion attaches two extra relative zeros to clear the closest angular-momentum channel. Yet this local motif leaves the crucial intermediate scale unresolved, especially beyond the Landau level: once inhomogeneous Bloch bands reshape short-range collisions, how local avoidance builds macroscopic incompressibility, screening, and fractional defects remains wide open. Without a constructive bridge across this middle regime, theory has largely advanced from the two opposite ends of the length-scale axis. Near the ultraviolet end, single-band heuristics mimic a uniform LLL by suppressing $T(\mathbf{k})$ and the Berry-curvature fluctuation $F_\Omega \equiv \sqrt{\langle(\Omega-\bar{\Omega})^2\rangle_{\mathrm{BZ}}}/|\bar{\Omega}|$. Recent advances have steadily broadened and enriched this picture~\cite{Fujimoto2025,ShiCano2026,Sarkar2026,Liu2025,Zhang2026}: ideal Aharonov--Casher (AC) bands retain exact Laughlin zero modes even at $F_\Omega \sim O(1)$~\cite{AharonovCasher1979,Wang2021,Ledwith2023}, bare dispersion can actively stabilize an FCI by counteracting interaction-generated one-body potentials~\cite{Abouelkomsan2020,Shi2024,HuRanXiao2026,JinShi2026}, and bands with identical local quantum geometry can carry markedly different gaps once their finite-momentum Bloch overlaps diverge. Near the infrared end, topological field theories, geometric fluids, and composite-fermion constructions~\cite{Jain1989,Haldane2011,Read1994,MurthyShankar2003,MurthyShankar2012} capture fractional charge, braiding, and collective modes once an incompressible liquid is postulated, without tracing how local collisions construct macroscopic stability from the bottom up.

Bridging these extremes centers our study on a single physical question: \emph{How do microscopic collision rules, finite-scale band geometry, and overlapping quantum compatibility assemble a macroscopic bulk compression cost, and what separate correlation structure governs equilibrium screening, fractional defects, and collective excitations?}

\begin{figure*}[tp]
\centering
\includegraphics[width=0.90\textwidth]{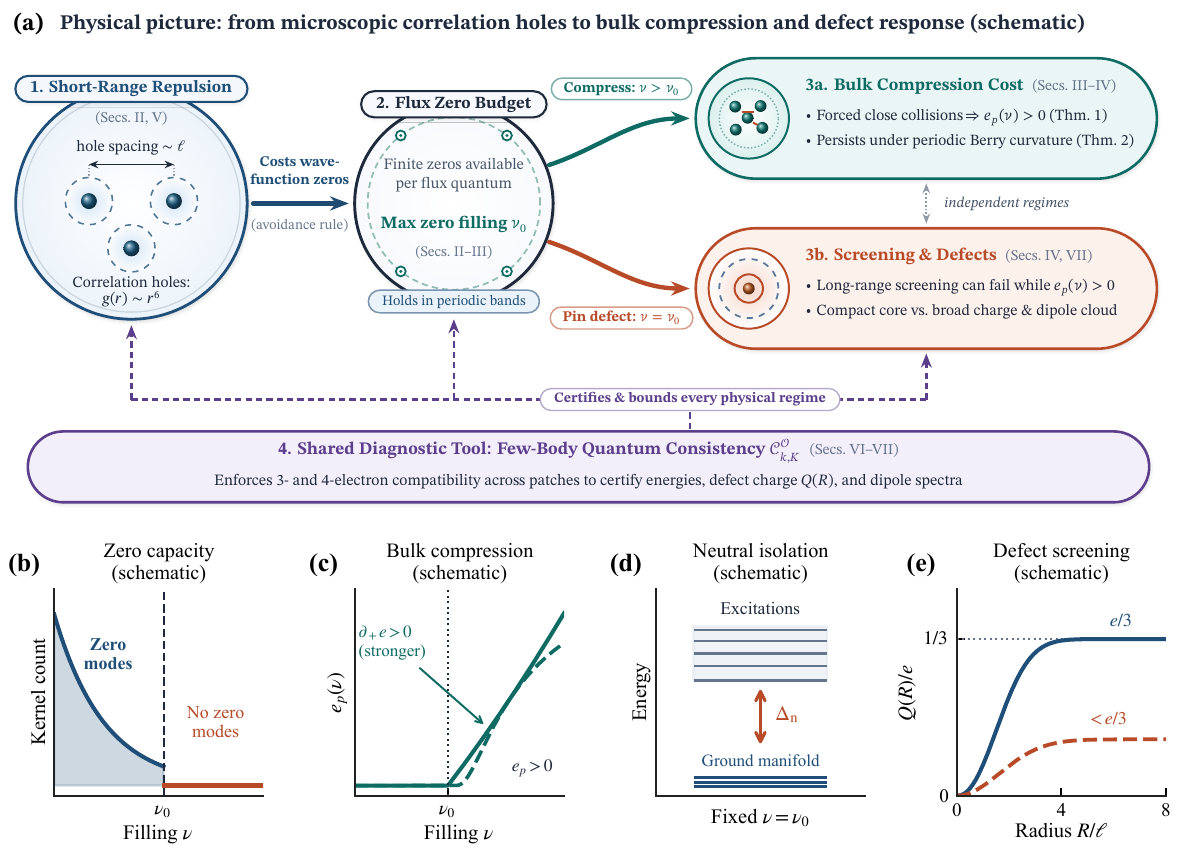}
\caption{Physical picture and separation of length scales (Sec.~\ref{sec:intro}). (a)~Schematic roadmap: (1)~short-range repulsion (Secs.~\ref{sec:uv_pair}, \ref{sec:static_fluid}) carves correlation holes of spacing $\sim\ell$ ($g(r)\sim r^6$ at $\nu=1/3$, $W_p=J_p^\dagger J_p$), consuming wave-function zeros; (2)~each flux quantum supplies only a finite zero budget, fixing a maximum zero-energy filling $\nu_0=(p-1)/(p+1)$ that holds in periodic bands (Secs.~\ref{sec:uv_pair}--\ref{sec:bulk}). Two independent regimes branch from this budget: (3a)~compressing above $\nu_0$ forces local collisions and guarantees $e_p(\nu)>0$ across all minimal $p$-body short-range parents (Theorem~\ref{thm:bulk_general}, Sec.~\ref{sec:bulk}) and periodic Berry curvature (Theorem~\ref{thm:weighted_bulk}, Sec.~\ref{sec:weighted}); (3b)~pinning a defect at $\nu=\nu_0$ probes long-range screening, which can fail even where $e_p(\nu)>0$, separating a compact collision core from a broader charge and dipole cloud (Secs.~\ref{sec:weighted}, \ref{sec:defects}). (4)~Few-body quantum consistency $\mathcal{C}_{k,K}^{\mathcal{O}}$ (Secs.~\ref{sec:operator}--\ref{sec:defects}) enforces 3- and 4-electron compatibility across patches to certify energies, defect charge $Q(R)$, and dipole spectra. (b--e)~Four schematic signatures separated throughout this article: zero-mode capacity (b), bulk compression $e_p(\nu)>0$ vs.\ stronger linear onset $\partial_+ e>0$ (c), neutral isolation $\Delta_{\mathrm{n}}$ at $\nu=\nu_0$ (d), and defect screening $Q(R)/e\to 1/3$ vs.\ dielectric suppression (e).}
\label{fig:roadmap}
\end{figure*}

To answer this question without hidden conflations, five physical properties that are often grouped informally under the word ``incompressibility'' must be kept strictly distinct [Fig.~\ref{fig:roadmap}(b--e)]:
\begin{enumerate}
\item \emph{Zero-mode capacity:} the maximum electron density $\nu_0$ at which a nonnegative parent interaction admits exact zero-energy ground states. Showing that no zero mode survives on a finite torus once a flux quantum is removed guarantees $E_0 > 0$, yet says nothing about whether $E_0 / N_\phi$ remains positive as the system grows.
\item \emph{Fixed-excess bulk compression:} a strictly positive thermodynamic energy per flux quantum, $e_p(\nu) = \liminf E_0/N_\phi > 0$, at any fixed excess filling $\nu > \nu_0$. Proving $e_p(\nu) > 0$ requires showing that a collision occurs with strictly positive probability inside a \emph{fixed finite observation window} whose size stays constant while the total volume diverges.
\item \emph{Linear onset slope:} a strictly positive right derivative $\partial_+ e_p(\nu_0) > 0$, meaning each dilute excess electron above $\nu_0$ pays a uniform nonzero energy penalty (a stronger condition than $e_p(\nu) > 0$ for every fixed $\nu > \nu_0$).
\item \emph{Neutral isolation:} an open excitation gap $\Delta_{\mathrm{n}}$ separating the ground manifold from neutral excitations at fixed electron number $N$ and fixed flux $N_\phi$.
\item \emph{Defect screening, quantized charge, and topological order:} long-distance Stillinger--Lovett screening of an inserted flux quantum, convergence of the regional charge deficit $Q(R)$ to $e/m_L$, and braided anyonic fusion spaces.
\end{enumerate}

Figure~\ref{fig:roadmap}(a) charts the organization of the paper around this separation of scales. Section~\ref{sec:uv_pair} begins at the microscopic collision scale $q_* \sim \ell^{-1}$. After explaining how short-range pseudopotentials carve the correlation hole, we prove via an exact spinor-winding family that finite-chord Fubini--Study distances steer neutral gaps even when the pointwise quantum geometric tensor (QGT) is held fixed (Proposition~\ref{prop:localQGT}). To capture this finite-scale scattering directly, we establish the indirect pair gap $\Delta_{\mathrm{pair}}$ of the phase-retaining two-particle spectrum $W(\mathbf{P})$ as a sharp microscopic indicator of FCI stability: whereas local trace excess and phase-blind chord averages fail across band families, $\Delta_{\mathrm{pair}}$ tracks the many-body FCI neutral gap cleanly across all \resBandCount{} flat-band Coulomb models (Spearman $r_s = \resPairRank$, Pearson $r = 0.97$; $r_s = \resIsoPairRank$ across the \resIsolatedCount{} $|C|=1$ bands). At the same time, two native nine-flux tori with identical sector-resolved pair spectra yet disjoint four-electron compression energies pinpoint where pair eigenvalues reach their limit and collision-subspace orientation takes over (Proposition~\ref{prop:isospectral}). We close Sec.~\ref{sec:uv_pair} by deriving the exact coincidence-jet factorization $J_p^w = M_{w^{p/2}} J_p^0(\bigwedge^p S_w)$, showing that holomorphic geometry protects the algebraic rank of local $p$-body collision constraints across strong periodic modulation.

Sections~\ref{sec:bulk} and~\ref{sec:weighted} form the theoretical centerpiece of the article, turning those protected local zeros into two constructive bulk-compression theorems. Showing that zero modes vanish on a finite cell above $\nu_0$ does not by itself guarantee a nonzero thermodynamic energy per flux $e_p(\nu) > 0$; a bulk proof must show that overcrowding forces local $p$-electron collisions with strictly positive probability inside a \emph{fixed finite circular disk} whose size stays constant as the full system diverges. Section~\ref{sec:bulk} builds that proof step by step on uniform geometries. Inspecting a single two-electron collision channel first shows why classical rules forbidding adjacent orbital occupations fail in two dimensions: electrons dodge short-range contact through quantum-coherent superpositions across pairs of identical total angular momentum, so the proof must track the exact algebraic kernel of all complete collision rows inside the disk. Representing zero-collision states as holomorphic polynomials---where orbital index $i$ measures angular momentum and disk radius grows as $\sqrt{i}$---the Feigin--Jimbo--Miwa--Mukhin (FJMM) ideal theorem~\cite{FJMM2002,BernevigHaldane2008,ReadRezayi1999} locks the total angular momentum of $n$ collision-free electrons above a hard quadratic floor $D_s(n) \approx n^2/(2\nu_0) - \frac{3}{2}n$: once local density exceeds $\nu_0$, electrons simply run out of angular-momentum room inside the disk. A subtle catch remains, because outer ``spectator'' electrons sitting near the disk rim carry large orbital indices that inflate total angular momentum even when the inner core is overcrowded. Proving an explicit \emph{spectator-removal lemma} (Lemma~\ref{lem:spectator}) shows that outer spectators cannot shield an overcrowded inner core in the full local Fock space, assembling Theorem~\ref{thm:bulk_general}: every minimal fermionic $p$-body short-range contact parent ($p \ge 2$, spanning Laughlin, Moore--Read, Read--Rezayi, and higher-$p$ fluids) carries a strictly positive thermodynamic energy per flux $e_p(\nu) > 0$ at every fixed excess $\nu > \nu_0 = (p-1)/(p+1)$ on both the homogeneous plane and growing spheres. We then bracket this floor quantitatively from below using exact rational finite-window certificates and a tightened degree-filtered asymptotic bound, and from above using a universal $p$-body variational upper envelope built by uniformly adding electrons to a zero-energy parent.

Section~\ref{sec:weighted} lifts the assumption of uniform orbital density altogether. Inside a periodically modulated moir\'e Chern band or inhomogeneous Aharonov--Casher (AC) magnetic field (described by a periodic positive weight $w(\mathbf{r})$ of finite contrast $w_{\max}/w_{\min} < \infty$), electrons crowd into high-field pockets inside every unit cell, destroying uniform orbital occupation; meanwhile, naively pulling an $N$-electron weighted state back to a uniform LLL rescales norms by $(w_{\max}/w_{\min})^N$ and collapses exponentially with $N$. Rather than comparing individual orbitals or global $N$-body norms, we compare \emph{whole} $j$-dimensional local circular one-particle subspaces before and after applying $w(\mathbf{r})$. Because Gaussian orbitals leak only across the boundary rim of a disk of area $2\pi j$, the subspace mismatch grows only subextensively as $O(j^{3/4})$---negligible beside the $O(j)$ bulk electron count inside the disk. Carrying this rim estimate into a weighted triangular-frame basis (Lemma~\ref{lem:weighted_frame}) preserves the inner angular-momentum deficit and yields Theorem~\ref{thm:weighted_bulk}: bulk compression $e_{p,w}(\nu) > 0$ survives every bounded, strictly positive, fixed-period AC weight at arbitrary finite contrast. To test whether long-distance screening and neutral isolation must survive alongside bulk compression, we pair Theorem~\ref{thm:weighted_bulk} with finite-radius magnetic solenoid arrays up to $N = 100$ electrons (comparing wide liquidlike flux tubes against narrow flux tubes that pin electrons into dense droplets and trigger the plasma-dielectric transition~\cite{Moitra2026}). Matched real-space Monte Carlo diagnostics and twelve-flux exact diagonalization reveal a striking physical decoupling: inside the narrow-solenoid regime, equilibrium dielectric screening breaks down and the $\nu = 1/3$ neutral gap plummets, yet fixed-excess bulk compression remains robust and even grows stronger.

With these bulk compression theorems established, Sec.~\ref{sec:static_fluid} examines how an equilibrium fluid of correlation holes responds at fixed fractional filling to two competing static perturbations: real-space magnetic field variations $\delta B(\mathbf{r})$ and momentum-space bare band dispersion $\varepsilon(\mathbf{k})$. Uniting pair avoidance and density positivity inside a single two-body fermionic cone restores nonperturbative covariance positivity (Theorem~\ref{thm:PSD}), reproduces static density-moment ratios in nonideal $2.4^\circ$ twisted $\mathrm{MoTe}_2$, explains why correlation holes self-shield against short-range Wick forces, predicts the sharp optimal-dispersion split between $\nu=1/3$ and $2/3$, and links short-range repulsion to correlation-hole tilt stiffness $K_{\mathrm{hole}}$.

Sections~\ref{sec:operator} and~\ref{sec:defects} develop and apply our diagnostic framework of \emph{operator-resolved quantum consistency}, $\mathcal{C}_{k,K}^{\mathcal{O}}$~\cite{Coleman1963,GarrodPercus1964,Mazziotti2012,Kull2024,Wang2024Cert,Gao2025,Gao2026}. The basic idea starts from a familiar bottleneck in many-body physics: evaluating an interaction energy uses only local snapshots of a few electrons at a time---the few-body reduced density matrices (RDMs) $\Gamma_k$---whereas storing the full $N$-electron wave function is exponentially intractable. Taken in isolation, a candidate pair snapshot can easily appear collision-free ($\mathrm{Tr}(W_2\Gamma_2) = 0$) even when no true $N$-electron zero mode exists. \emph{Quantum consistency} asks whether those local few-body snapshots can genuinely coexist as projections of a single physical $N$-fermion state ($N$-representability). That joint compatibility rests on two pillars: \emph{overlapping agreement} (tracing one electron out of a three-body snapshot must reproduce the two-body snapshot, and neighboring spatial patches must match on their overlap and obey translation homogeneity) and \emph{quantum positivity} (because no physical state admits negative probabilities or variances, every Hermitian square $\langle O^\dagger O\rangle \ge 0$ built from creation and annihilation operators $O$---covering particle pairs, hole pairs, particle--hole excitations, and off-diagonal quantum coherences---must stay nonnegative simultaneously). Enforcing a tractable convex subset of these rules wraps the true physical states inside an outer feasible region; extremizing an energy, regional charge, or spectral moment over that region delivers rigorous certified bounds without constructing the $N$-body wave function, while pinpointing which exact correlations drive the physics. Because two relaxations at the same particle rank $k$ behave very differently once boundary data or operator tests change, we index the feasible family explicitly as $\mathcal{C}_{k,K}^{\mathcal{O}}$ along three physical axes: particle rank $k$, spatial window $K$ (a global torus versus a local disk tied to its surroundings by homogeneous boundary equalities), and the declared family $\mathcal{O}$ of positivity tests $\langle O^\dagger O\rangle \ge 0$.

Section~\ref{sec:operator} puts this framework to work across four finite-cell tests. On a thin strip-like torus, Landau orbitals line up like parallel 1D wires so simple classical rules counting electrons in adjacent orbitals (\emph{orbital counters}) already bound compression energy; on an untwisted 2D square torus, $90^\circ$ (quarter-turn) Fourier rotational symmetry swaps horizontal and vertical strips and defeats those counters. Theorem~\ref{thm:square_ac} proves that even when periodic 2D AC modulation breaks quarter-turn symmetry, bounded-contrast 1D counters still vanish identically on large squares, showing why 2D compression requires circular windows or genuine multi-particle RDM consistency. Turning to full RDM relaxations on the two-channel $\nu = 1/5$ parent $V_1 + V_3$, standard two-body \emph{pair cones} enforce positivity only on particle-pair ($P$), hole-pair ($Q$), and particle--hole ($G$) matrices, while \emph{augmented pair cones} add three-operator anticommutators ($T_1, T_2'$) whose six-fermion pieces cancel identically under fermionic anticommutation so they still close on two-body marginals. Both leave an unphysical low-energy overhang where spurious pair snapshots slip through; keeping individual ordered mixed-cubic products $B^\dagger B$ (which retain genuine three-body correlations) lets a tiny sparse bank of positive dual operators break cleanly past augmented pair cones with exact rational lower bounds. Holding particle rank fixed on a twelve-orbital circular disk, boundary-completion ablations isolate the spatial axis $K$ by adding translation-invariant boundary pair equalities (linking interior pairs to pairs straddling the rim) and tracking how sharper boundary matching squeezes down the spurious zero-energy density. Most sharply, the non-Abelian Read--Rezayi $\mathbb{Z}_3$ state is governed by a four-body clustering interaction ($p = 4$, zero-mode ceiling $\nu_0 = 3/5$) penalizing any four electrons that meet simultaneously; compressing it onto a $(N,M) = (12,19)$ torus (twelve electrons in nineteen flux quanta) forces a genuine compression cost. Yet an explicit \emph{diagonal-preserving coherent repair} inside the five-particle marginal $\Gamma_5$ keeps every diagonal occupation probability completely fixed while tuning off-diagonal coherences to pass every quadratic and word-length-three positivity test at near-zero contact energy---proving directly that climbing from $p$ to $k = p + 1$ particles is not enough on its own unless $\mathcal{O}$ includes stronger quartic four-hole cuts.

Section~\ref{sec:defects} turns this same operator-resolved lens onto localized fractional defects and excitations. Measuring the excess charge $Q(R)$ inside a spherical cap around a point-pinned quasihole is a purely one-body density integral, yet two-body (quadratic) consistency lets unphysical marginals spread the one-fifth-cap ($x = 1/5$) charge of a $\nu = 1/3$ quasihole across a wide $0.65\,e$ interval; requiring those electrons to fit inside a shared three-body (cubic) state collapses the certified window by four orders of magnitude to width $1.11\times 10^{-5}\,e$ at $N = 5$ and proves a positive excess charge through $N = 7$. Real-space density and contact-energy profiles together with $N = 96$ position-count cumulants then separate the compact short-range collision core from the broader screening cloud, while compressed Moore--Read fusion matrices measure how sharply few-body marginals distinguish non-Abelian anyon fusion channels locally. Pairing an exact four-body phase-interference theorem (Theorem~\ref{thm:fourbody}) with static-to-dynamic dipole moment closure bounds both low- and high-frequency optical oscillator strength directly from static few-body marginals without solving time evolution. Section~\ref{sec:discussion} distills these complementary mechanisms into concrete design principles for moir\'e Chern bands and highlights five concrete open problems.

Our energetic theorems sit alongside several active mathematical and numerical programs. Admissible Jack polynomials characterize the symmetric clustering ideal~\cite{FJMM2002,BernevigHaldane2008,ReadRezayi1999}; turning that algebraic degree count into an extensive bulk energy lower bound requires the full-Fock positive operator inequality proved here. Local incompressibility bounds restricted to exact Laughlin zero modes~\cite{LiebRougerieYngvason2019}, rigorous thin-cylinder spectral-gap proofs~\cite{Nachtergaele2021}, and thermodynamic-window bootstrap computations~\cite{Gao2026} address complementary aspects of the same physics, while recent spherical $V_1$ spectral inequalities and local particle-removal descent theorems~\cite{OriginalGap2026,Gao2026gap,ScheerKhalaf2026,UniformStability2026} establish uniform linear onset for the spherical pair parent on their own domain. Throughout this paper, we keep analytical theorems, exact rational or outward-rounded finite-system certificates, variational and plasma closures, finite-size exact diagonalization (ED), and Monte Carlo sampling explicitly separated. Technical derivations, audit protocols, and a consolidated quantitative ledger (Table~\ref{tab:benchmarks}) appear in Appendices~\ref{app:micro}--\ref{app:dynamics_cf}.

\section{Microscopic Collision Geometry and Correlation-Hole Formation}
\label{sec:uv_pair}

Every microscopic account of a fractional Chern insulator starts at the distance where two repelling electrons actually scatter. Standard geometric heuristics inspect the local quantum geometric tensor (QGT), $\mathcal{Q}_{ab}(\mathbf{k}) = g_{ab}(\mathbf{k}) + \frac{i}{2}\epsilon_{ab}\Omega(\mathbf{k})$, in the differential limit $\mathbf{q} \to 0$~\cite{Provost1980,Roy2014}. That limit measures only how fast a Bloch wave function tilts over an infinitesimal momentum step. Electrons carving a correlation hole, however, interact across roughly one magnetic length $\ell$, sampling wave-function overlaps, geometric phases, and overlapping collision subspaces at finite momentum transfers $q_* \sim \ell^{-1}$.

This section unpacks how band geometry acts at that collision scale across four steps. First, we recall the relative angular momentum channels ($m = 1, 3, 5, \dots$), Haldane pseudopotentials, and full-transfer projected-band notation that set the correlation-hole scale $r_* \sim \ell$ (Sec.~\ref{sec:uv_hole}). Second, an explicit spinor-winding family demonstrates that finite-chord Fubini--Study distances can recover nearly the full neutral gap even while pointwise $g_{ab}(\mathbf{k})$, $\Omega(\mathbf{k})$, and $T(\mathbf{k}) > 0$ remain completely frozen (Sec.~\ref{sec:uv_qgt}, Proposition~\ref{prop:localQGT}). Third, diagonalizing the phase-retaining two-particle Hamiltonian $W(\mathbf{P})$ ranks relative neutral isolation across \resBandCount{} flat-band Coulomb models, while two native nine-flux tori carrying identical sector-resolved pair spectra yet disjoint four-electron compression energies reveal that collision-subspace orientation supplies independent many-body information invisible to pair eigenvalues alone (Sec.~\ref{sec:uv_pairbands}, Proposition~\ref{prop:isospectral}). Finally, Sec.~\ref{sec:uv_holomorphic} derives the exact coincidence-jet factorization for positive-weight AC bands, isolating the algebraic role of holomorphic geometry ($T(\mathbf{k}) = 0$) as exact rank protection of local $p$-particle collision constraints---the microscopic launchpad for our bulk compression theorems in Secs.~\ref{sec:bulk} and~\ref{sec:weighted}.

\subsection{Relative angular momentum and the correlation-hole scale}
\label{sec:uv_hole}

\begin{figure*}[tp]
\centering
\includegraphics[width=0.86\textwidth]{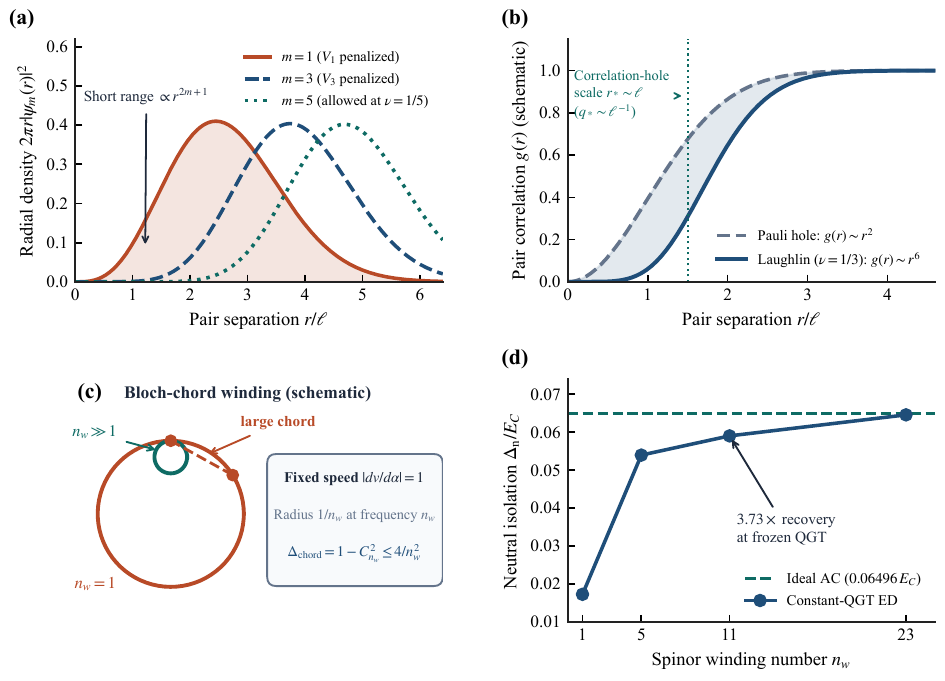}
\caption{Microscopic collision channels and finite-chord geometric control at fixed local QGT (Secs.~\ref{sec:uv_hole}--\ref{sec:uv_qgt}). (a)~Radial pair probability densities $2\pi r|\psi_m(r)|^2$ for the odd relative angular momentum channels $m = 1, 3, 5$ in the lowest Landau level [Eq.~\eqref{eq:rel_ang_mom}]: emptying $m = 1$ shifts pairs outward across the magnetic-length collision scale $r_* \sim \ell$. (b)~Illustrative short-distance pair correlation $g(r)$ contrasting a spin-polarized Pauli hole ($g(r)\sim r^2$, curve $1-e^{-r^2/(2\ell^2)}$) against a $\nu=1/3$ Laughlin correlation hole ($g(r)\sim r^6$, curve $[1-e^{-r^2/(2\ell^2)}]^3$). (c)~Geometric construction of Proposition~\ref{prop:localQGT}: an internal spinor $v_{n_w}(\theta)$ looping around a circle of radius $1/n_w$ at frequency $n_w$ keeps its local tangent speed $|\partial_\theta v_{n_w}| = |\partial_\theta\alpha|$ fixed (identical pointwise $g_{ab}, \Omega, T>0$) while collapsing finite-chord distortion $\Delta_{\mathrm{chord}}(n_w)\le 4/n_w^2$ at $q_*\sim\ell^{-1}$. (d)~Exact-diagonalization neutral isolation $\Delta_{\mathrm{n}} = E_4 - E_3$ on a modulated AC stripe ($a=1, u=0.08\,E_C, \lambda=0.2$, $N=6, M=18$): increasing $n_w$ from $1$ to $23$ lifts $\Delta_{\mathrm{n}}$ by $3.73\times$ ($0.01732 \to 0.06458\,E_C$) onto the ideal AC reference gap ($0.06496\,E_C$) while every pointwise QGT invariant stays frozen.}
\label{fig:hole_chord}
\end{figure*}

In a uniform lowest Landau level (LLL) of magnetic length $\ell = \sqrt{\hbar/(eB)}$, rotational invariance lets us decompose the wave function of any two spin-polarized electrons into a center-of-mass coordinate $Z = (z_1 + z_2)/2$ and a relative coordinate $z_{\mathrm{rel}} = z_1 - z_2$. Because fermions must be antisymmetric under particle exchange ($z_{\mathrm{rel}} \to -z_{\mathrm{rel}}$), only odd relative angular momenta $m = 1, 3, 5, \dots$ are permitted:
\begin{equation}
\psi_m(z_{\mathrm{rel}}) \propto z_{\mathrm{rel}}^m\,e^{-|z_{\mathrm{rel}}|^2/(8\ell^2)}, \qquad m = 1, 3, 5, \dots,
\label{eq:rel_ang_mom}
\end{equation}
whose radial probability density $2\pi r|\psi_m(r)|^2 \propto r^{2m+1} e^{-r^2/(4\ell^2)}$ peaks at $r_m = \ell\sqrt{2(2m+1)}$ [Fig.~\ref{fig:hole_chord}(a)]. Any rotationally symmetric pair potential $V(r)$ diagonalizes cleanly in this relative basis into Haldane pseudopotentials~\cite{Haldane1983},
\begin{equation}
H_{\mathrm{int}} = \sum_{i<j}\sum_{m\text{ odd}} V_m\,\hat{P}_m^{(ij)}, \qquad V_m = \langle\psi_m|V(r)|\psi_m\rangle,
\label{eq:haldane_Vm}
\end{equation}
where $\hat{P}_m^{(ij)}$ projects pair $(i,j)$ onto relative angular momentum $m$.

This decomposition exposes the microscopic anatomy of the correlation hole. For noninteracting polarized fermions, Pauli exclusion merely forbids $m = 0$, leaving the $m = 1$ channel occupied; the pair wave function vanishes linearly as $z_1 - z_2$, so the normalized pair correlation function $g(\mathbf{r}) = \langle\hat{\psi}^\dagger(0)\hat{\psi}^\dagger(\mathbf{r})\hat{\psi}(\mathbf{r})\hat{\psi}(0)\rangle / n^2$ opens quadratically as $g(r) \sim r^2$. Under strong short-range repulsion dominated by $V_1 \gg V_3 > V_5 > \dots$, the $\nu = 1/3$ Laughlin wave function $\Psi_L \propto \prod_{i<j}(z_i - z_j)^3 \exp(-\sum_k |z_k|^2/4\ell^2)$ empties the $m = 1$ channel completely ($\hat{P}_1^{(ij)}\Psi_L = 0$). Every pair now opens at $m = 3$, deepening the correlation hole to $g(r) \sim r^6$ [Fig.~\ref{fig:hole_chord}(b)]. Counting unordered pairs in a uniform fluid of density $n$ against a neutralizing background writes the interaction energy per particle as
\begin{equation}
\frac{E_{\mathrm{int}}}{N} = \frac{n}{2}\int d^2r\,V(\mathbf{r})\bigl[g(\mathbf{r}) - 1\bigr].
\label{eq:g_r_energy}
\end{equation}
Clearing probability out of $m = 1$ and pushing pairs toward $m = 3$ evacuates charge across a radius $r_* \sim \ell$, corresponding to finite momentum transfers $q_* \sim \ell^{-1}$.

To track this scattering inside an arbitrary isolated $C = +1$ Chern band of area $A$ and $M$ single-particle orbitals, we set $\ell = \sqrt{A/(2\pi M)} = 1$ unless dimensions are restored explicitly and measure Coulomb energies in units of $E_C = e^2/(\epsilon\ell)$ (writing $E_\ell = e^2/(\epsilon\ell)$ when pooling distinct lattice geometries). Letting $P$ project onto the active band and retaining all physical transfers $\mathbf{Q} = \mathbf{q} + \mathbf{G}$ ($\mathbf{q}$ in the first Brillouin zone, $\mathbf{G}$ a reciprocal lattice vector), the projected density operator reads $\bar{\rho}_{\mathbf{Q}} = \sum_{ij}(F_{\mathbf{Q}})_{ij} c_i^\dagger c_j$, where the full-transfer form-factor matrix is
\begin{equation}
(F_{\mathbf{Q}})_{ij} = \langle\psi_i| e^{i\mathbf{Q}\cdot\mathbf{r}} |\psi_j\rangle.
\label{eq:FQ_def}
\end{equation}
For $N$ electrons at $\nu = 1/3$ on a torus, we track neutral stability via the \emph{neutral isolation} $\Delta_{\mathrm{n}} \equiv E_4 - E_3$, separating the threefold ground manifold from the fourth eigenstate. Because the correlation hole forms around $q_* \sim \ell^{-1}$, our first test isolates how strongly finite-momentum Bloch overlaps control $\Delta_{\mathrm{n}}$ when the infinitesimal $\mathbf{q} \to 0$ quantum geometry is locked completely fixed.

\subsection{Finite-transfer overlaps at fixed local quantum geometry}
\label{sec:uv_qgt}

In projective Hilbert space, the separation between two Bloch states at finite momentum transfer $\mathbf{q}$ is governed by the squared Fubini--Study chord distance~\cite{Provost1980},
\begin{equation}
\begin{aligned}
d_{\mathrm{FS}}^2(\mathbf{k}, \mathbf{k}+\mathbf{q}) &\equiv 1 - \bigl|\langle u(\mathbf{k}+\mathbf{q}) | u(\mathbf{k})\rangle\bigr|^2\\
 &= g_{ab}(\mathbf{k})\,q^a q^b + O(q^3).
\end{aligned}
\label{eq:FS_chord}
\end{equation}
The local quantum metric $g_{ab}(\mathbf{k})$ fixes only the quadratic curvature at $\mathbf{q}\to 0$. Across physical collision transfers $q_* \sim \ell^{-1}$, higher-order terms in Eq.~\eqref{eq:FS_chord} take over---and inside a multi-orbital or multilayer moir\'e band, finite-chord overlaps can change substantially even when the pointwise metric never budges.

A simple geometric picture explains why. Imagine a unit vector tracing a circle on the unit sphere [Fig.~\ref{fig:hole_chord}(c)]. A vector sweeping slowly along a wide circle and a vector circling tightly around a small latitude circle of radius $1/n_w$ at angular rate $n_w$ share the exact same instantaneous tangent speed ($n_w \times n_w^{-1} = 1$). Over any finite step, however, the tightly looping vector barely departs from the pole, so its chord distance shrinks as $O(1/n_w)$. Implementing this construction as a real, co-located internal layer or sublattice spinor attached to an ideal AC Bloch state $u_\chi(\mathbf{k})$ (defined in Sec.~\ref{sec:uv_holomorphic}) yields an exact finite-size control.

\begin{proposition}[Finite-chord control at fixed local QGT]
\label{prop:localQGT}
Attach a normalized real, co-located internal spinor $v_{n_w}(\theta)$ to an ideal AC Bloch state $u_\chi(\mathbf{k})$, forming $u_{n_w}(\mathbf{k}) = u_\chi(\mathbf{k}) \otimes v_{n_w}(\theta)$ with $\theta = a_y k_y$ ($a_y$ denoting the magnetic unit-cell period) and
\begin{equation}
\begin{aligned}
v_{n_w}(\theta) = \Bigl(&\sqrt{1 - n_w^{-2}},\; n_w^{-1}\cos[n_w\alpha(\theta)],\\
 &n_w^{-1}\sin[n_w\alpha(\theta)]\Bigr)^T,
\end{aligned}
\label{eq:vn_spinor}
\end{equation}
for any smooth periodic function $\alpha(\theta)$ and integer harmonic $n_w \ge 1$. Every band in this family carries the exact same pointwise Berry curvature, quantum metric, and trace defect (nonzero wherever $\alpha$ varies):
\begin{equation}
\begin{aligned}
\Omega_{n_w}(\mathbf{k}) &= \Omega_\chi(\mathbf{k}),\\
g_{n_w,ab}(\mathbf{k}) &= g_{\chi,ab}(\mathbf{k}) + (\partial_a\alpha)(\partial_b\alpha),\\
T_{n_w}(\mathbf{k}) &= |\nabla\alpha(\mathbf{k})|^2.
\end{aligned}
\label{eq:QGT_invariance}
\end{equation}
Its finite-momentum overlap factor $C_{n_w}(\delta\alpha) = \langle v_{n_w}(\theta')|v_{n_w}(\theta)\rangle$ ($\delta\alpha = \alpha(\theta') - \alpha(\theta)$), however, satisfies
\begin{equation}
C_{n_w}(\delta\alpha) = 1 - \frac{1}{n_w^2}\bigl[1 - \cos(n_w\,\delta\alpha)\bigr],
\label{eq:Cn_overlap}
\end{equation}
so the excess chord distortion $\Delta_{\mathrm{chord}}(n_w) \equiv 1 - C_{n_w}(\delta\alpha)^2$ is bounded uniformly by $4/n_w^2$. Consequently, for any pair potential obeying $\sum_{\mathbf{Q}} |V(\mathbf{Q})|\,\|F_{\mathbf{Q}}\|_{\mathrm{op}}^2 < \infty$ on a fixed finite torus (holding all other Hamiltonian terms fixed), the many-body neutral isolation returns to that of the ideal AC band as
\begin{equation}
\begin{aligned}
\|H_{n_w} - H_{\mathrm{AC}}\|_{\mathrm{op}} &\le \binom{N}{2}\|W_{n_w} - W_{\mathrm{AC}}\|_{\mathrm{op}} = O(N^2/n_w^2),\\
\bigl|\delta(E_4 - E_3)\bigr| &\le 2\|H_{n_w} - H_{\mathrm{AC}}\|_{\mathrm{op}} = O(N^2/n_w^2),
\end{aligned}
\label{eq:weyl_bridge}
\end{equation}
while the pointwise trace defect $T_{n_w}(\mathbf{k})$ remains strictly unchanged.
\end{proposition}

The derivation is direct (details in Appendix~\ref{app:micro}). Because $v_{n_w}(\theta)$ is real and unit-normalized, its Berry connection vanishes identically, $\langle v_{n_w}|i\partial_a v_{n_w}\rangle = 0$, leaving $\Omega(\mathbf{k})$ unaltered. Differentiating Eq.~\eqref{eq:vn_spinor} produces $\partial_a v_{n_w} = (\partial_a\alpha)(0, -\sin[n_w\alpha], \cos[n_w\alpha])^T$, whose metric contribution $(\partial_a\alpha)(\partial_b\alpha)$ is independent of $n_w$; tensor-product additivity yields Eq.~\eqref{eq:QGT_invariance}. Over a finite momentum step $\delta\alpha$, Eq.~\eqref{eq:Cn_overlap} gives $|1 - C_{n_w}| \le 2/n_w^2$ and therefore $1 - C_{n_w}^2 = (1 - C_{n_w})(1 + C_{n_w}) \le 4/n_w^2$. Every pair form-factor product shifts by $O(n_w^{-2})$, summing over $\binom{N}{2}$ pairs bounds $\|H_{n_w} - H_{\mathrm{AC}}\|_{\mathrm{op}}$, and Weyl's eigenvalue inequality~\cite{Weyl1912} delivers Eq.~\eqref{eq:weyl_bridge}. Because the prefactor carries $\binom{N}{2}$, Eq.~\eqref{eq:weyl_bridge} is a finite-torus convergence theorem at fixed $(N,M)$, not a uniform thermodynamic-limit gap bound.

Exact diagonalization on a $\nu = 1/3$ torus ($N = 6, M = 18$) quantifies the size of this finite-chord effect [Fig.~\ref{fig:hole_chord}(d)]. Starting from a contact-stabilized AC stripe ($a = 1$, bare dispersion amplitude $u = 0.08\,E_C$, added Haldane $V_1$ coupling $\lambda = 0.2$) with winding profile $\alpha(\theta) = (0.7\cos\theta + 0.3\sin 2\theta)/2$, every harmonic $n_w$ shares identical pointwise $g_{ab}(\mathbf{k})$, $\Omega(\mathbf{k})$, and $T(\mathbf{k}) > 0$. Increasing $n_w$ through $1, 5, 11, 23$ suppresses finite-chord distortion and lifts $\Delta_{\mathrm{n}} = E_4 - E_3$ smoothly through $0.01732, 0.05398, 0.05904$, and $0.06458\,E_C$---a $3.73$-fold recovery approaching the unmodified ideal AC gap of $0.06496\,E_C$ (even at $n_w = 1$, the ground manifold keeps positive fixed-flux charge curvature $\Delta_e = 0.07919\,E_C$ and an isolated rank-three twist bundle of total Chern number $+1$; Table~\ref{tab:benchmarks}). Repelling electrons thus sense the macroscopic angular swing of internal layer or sublattice polarization across $\Delta k \sim \ell^{-1}$, rather than its infinitesimal derivative.

\subsection{Pair collision spectra and overlapping collision subspaces}
\label{sec:uv_pairbands}

Real spinor families like Eq.~\eqref{eq:vn_spinor} change overlap magnitudes without adding extra geometric phases. Across realistic moir\'e and multi-Landau-level bands, however, pair scattering combines overlap magnitudes, finite-momentum geometric phases, and the relative alignment of overlapping pair collision subspaces inside the many-body Hilbert space.

Retaining all reciprocal-lattice transfers $\mathbf{Q} = \mathbf{q} + \mathbf{G}$ in the normal-ordered projected Hamiltonian,
\begin{equation}
H = \sum_{ij} h_{ij} c_i^\dagger c_j + \frac{1}{2A}\sum_{\mathbf{Q}} V(\mathbf{Q}) :\!\bar{\rho}_{-\mathbf{Q}}\bar{\rho}_{\mathbf{Q}}\!:,
\label{eq:Hproj}
\end{equation}
writes the energy linearly in the one- and two-body reduced density matrices, $\gamma_{ik} = \langle c_k^\dagger c_i\rangle$ ($\mathrm{Tr}\,\gamma = N$) and $(\Gamma_2)_{ij;kl} = \langle c_k^\dagger c_l^\dagger c_j c_i\rangle$ ($i < j, k < l$, $\mathrm{Tr}\,\Gamma_2 = \binom{N}{2}$):
\begin{equation}
\langle H\rangle = \mathrm{Tr}(h\gamma) + \mathrm{Tr}(W\Gamma_2),
\label{eq:rdm_energy}
\end{equation}
with antisymmetrized pair matrix elements (for real even $V(\mathbf{Q}) = V(-\mathbf{Q})$)
\begin{equation}
\begin{aligned}
W_{ij;kl} = \frac{1}{A}\sum_{\mathbf{Q}} V(\mathbf{Q})\Bigl[&(F_{-\mathbf{Q}})_{ik}(F_{\mathbf{Q}})_{jl}\\
&- (F_{-\mathbf{Q}})_{il}(F_{\mathbf{Q}})_{jk}\Bigr].
\end{aligned}
\label{eq:W_pairmatrix}
\end{equation}
The two terms inside the bracket represent direct and exchange scattering. Their gauge-invariant relative phase probes finite Brillouin-zone triangles through the \emph{Bargmann invariant}~\cite{Bargmann1964} [Fig.~\ref{fig:pair_predictor}(a)],
\begin{align}
\mathcal{B}(\mathbf{k};\mathbf{q},\mathbf{q}') &= \langle u_{\mathbf{k}}|u_{\mathbf{k}+\mathbf{q}}\rangle\langle u_{\mathbf{k}+\mathbf{q}}|u_{\mathbf{k}+\mathbf{q}+\mathbf{q}'}\rangle\langle u_{\mathbf{k}+\mathbf{q}+\mathbf{q}'}|u_{\mathbf{k}}\rangle, \notag\\
\Phi_\triangle &= \arg\,\mathcal{B}(\mathbf{k};\mathbf{q},\mathbf{q}').
\label{eq:bargmann}
\end{align}
Whereas $\Phi_\triangle$ collapses to local Berry flux as $\mathbf{q}, \mathbf{q}' \to 0$, at collision transfers $q, q' \sim \ell^{-1}$ it captures nonlocal geometric holonomies that phase-blind scalar chord averages discard~\cite{Parameswaran2012,Roy2014}.

\subsubsection{Two-particle pair bands as an empirical stability screen}

Diagonalizing Eq.~\eqref{eq:W_pairmatrix} inside each conserved pair-momentum sector $\mathbf{P}$ gives the two-particle pair band structure $W(\mathbf{P}) = \sum_\alpha V_\alpha(\mathbf{P})|\Phi_\alpha(\mathbf{P})\rangle\langle\Phi_\alpha(\mathbf{P})|$~\cite{Okuma2023,Okuma2025}. In a uniform LLL, $W(\mathbf{P})$ reduces to flat Haldane pseudopotential levels~\cite{Haldane1983,Yang2017}, and on an $M$-orbital torus the repulsive $V_1$ collision manifold has rank $2M$---two upper levels per center-of-mass sector $\mathbf{P}$. In a general Chern band where rotational invariance is broken, the top two eigenvalues $V_{\mathrm{high}}(\mathbf{P})$ generalize that repulsive collision band. Measuring their separation from the remaining lower manifold $V_{\mathrm{low}}(\mathbf{P})$ defines the \emph{indirect pair gap},
\begin{equation}
\Delta_{\mathrm{pair}} = \min_{\mathbf{P}} V_{\mathrm{high}}(\mathbf{P}) - \max_{\mathbf{P}} V_{\mathrm{low}}(\mathbf{P}),
\label{eq:delta_pair}
\end{equation}
alongside the collision bandwidth $W_1 = \max_{\mathbf{P}} V_{\mathrm{high}}(\mathbf{P}) - \min_{\mathbf{P}} V_{\mathrm{high}}(\mathbf{P})$ and high--low mixing norm $\delta_{\mathrm{mix}} = \max_{\mathbf{P}}\|P_1(\mathbf{P})W(\mathbf{P})[1 - P_1(\mathbf{P})]\|_{\mathrm{op}}$ (with $P_1(\mathbf{P})$ projecting onto the reference ideal-$V_1$ collision subspace).

\begin{figure*}[tp]
\centering
\includegraphics[width=0.92\textwidth]{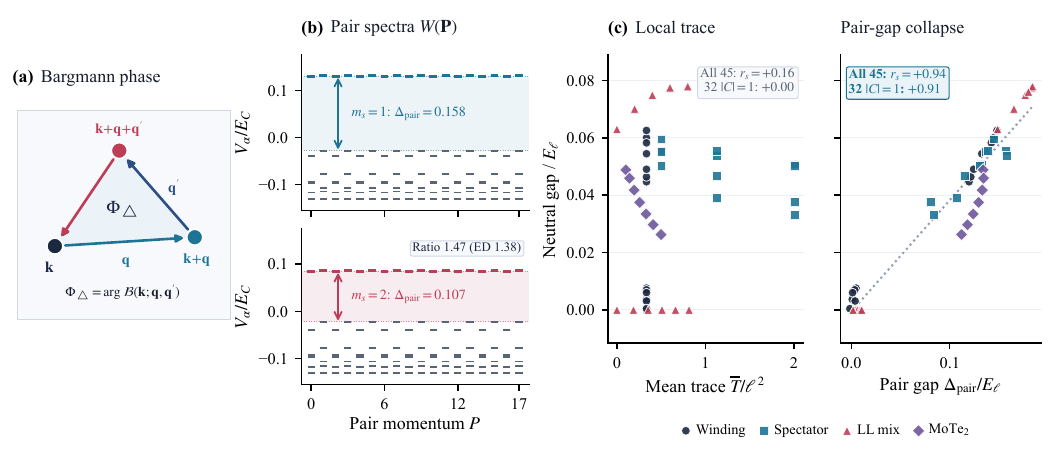}
\caption{Phase-retaining pair spectrum $W(\mathbf{P})$ as an empirical ultraviolet predictor of neutral isolation (Sec.~\ref{sec:uv_pairbands}). (a)~Finite-triangle Bargmann invariant $\mathcal{B}(\mathbf{k};\mathbf{q},\mathbf{q}')$ [Eq.~\eqref{eq:bargmann}] retaining nonlocal finite-momentum geometric phase $\Phi_\triangle$ discarded by scalar chord averages. (b)~Two-particle pair spectra $W(\mathbf{P})$ for uniform spectator bands $w_{m_s}(\theta)$ ($r = 0.6$, $N = 6, M = 18$) sharing identical pointwise QGT: $\Delta_{\mathrm{pair}}$ splits $m_s = 1$ ($0.1578\,E_C$) from $m_s = 2$ ($0.1071\,E_C$), tracking the many-body ED neutral-gap ratio ($1.473$ vs.\ $1.382$). (c)~Pooled benchmark of \resBandCount{} flat-band Coulomb models ($N = 6, M = 18$, common units $E_\ell$) spanning four band families: local mean trace excess $\bar{T}/\ell^2$ (left) fails to rank neutral isolation across families (signed $r_s = +\resTraceRank$; $+\resIsoTraceRank$ on the \resIsolatedCount{} confirmed $|C|=1$ bands), whereas $\Delta_{\mathrm{pair}}/E_\ell$ (right) gathers all four families onto one monotonic trend ($r_s = +\resPairRank$, Pearson $r = 0.97$; \resIsolatedCount{} $|C|=1$ bands: $r_s = +\resIsoPairRank$).}
\label{fig:pair_predictor}
\end{figure*}

Two finite-torus benchmarks illustrate what $W(\mathbf{P})$ captures. On a uniform background, attaching periodic spectator spinors $w_{m_s}(\theta) = (\sqrt{1-(r/m_s)^2},\,(r/m_s)\cos m_s\theta,\,(r/m_s)\sin m_s\theta)^T$ ($0 < r < 1$) generates identical pointwise QGTs for $m_s = 1$ and $m_s = 2$, yet distinct finite-chord overlaps. At $r = 0.6$ ($N = 6, M = 18$), Eq.~\eqref{eq:delta_pair} separates $m_s = 1$ from $m_s = 2$ ($\Delta_{\mathrm{pair}} = 0.157804$ vs.\ $0.107105\,E_C$, ratio $1.47336$), closely tracking the posterior ED neutral-gap ratio ($0.053775$ vs.\ $0.038912\,E_C$, ratio $1.38196$; Fig.~\ref{fig:pair_predictor}(b)). Pooling \resBandCount{} flat-band Coulomb models at $\nu = 1/3$ ($N = 6, M = 18$, common units $E_\ell$) across spinor-winding bands, periodic spectators, a tilted-cell twisted $\mathrm{MoTe}_2$ angle sweep, and a mixed-Landau-level family $F_\eta = (1 - \eta q^2\ell^2/2)F_0$ (analogous in spirit to higher-Chern and Hofstadter band comparisons~\cite{Andrews2018}), we score each descriptor against $y_i = (E_4 - E_3)_{\mathrm{ED}}^{(i)}/E_\ell$ (treating splittings below $10^{-9}\,E_\ell$ as tied at zero) using the signed Spearman rank correlation $r_s = \operatorname{corr}(\operatorname{rank}(x), \operatorname{rank}(y))$. Recall that $r_s$ measures monotonic rank ordering rather than absolute-gap accuracy: ideal-band expectations assign $r_s < 0$ to defect indicators such as $\bar{T}/\ell^2$ or scalar chord distortion $1 - \langle|F_{\mathbf{q}}|^2\rangle/e^{-q^2\ell^2/2}$ ($0.8 \le q\ell \le 1.5$), and $r_s \to +1$ to $\Delta_{\mathrm{pair}}/E_\ell$.

\begin{table}[tbp]
\centering
\caption{Signed Spearman rank correlations $r_s$ between ultraviolet descriptors and posterior ED neutral gaps $(E_4 - E_3)/E_\ell$ ($N = 6, M = 18$, common units $E_\ell$). Positive values for $\bar{T}/\ell^2$ and scalar chord distortion indicate sign reversal relative to ideal-band expectations ($r_s < 0$).}
\label{tab:uv_spearman}
\begin{ruledtabular}
\renewcommand{\arraystretch}{1.15}
\begin{tabular}{lcc}
\textbf{UV predictor $x_i$} & \textbf{All \resBandCount{} bands} & \textbf{\resIsolatedCount{} $|C|=1$} \\
\colrule
Mean trace excess $\bar{T}/\ell^2$ & $+\resTraceRank$ & $+\resIsoTraceRank$ \\
Scalar chord distortion & $+\resChordRank$ & $+\resIsoChordRank$ \\
Phase-retaining $\Delta_{\mathrm{pair}}/E_\ell$ & $+\resPairRank$ & $+\resIsoPairRank$ \\
\end{tabular}
\end{ruledtabular}
\end{table}

Table~\ref{tab:uv_spearman} and Fig.~\ref{fig:pair_predictor}(c) summarize the outcome. Opposing within-family trends (twisted $\mathrm{MoTe}_2$: $r_s = -1.0$; mixed Landau levels: $r_s = +0.83$) neutralize local trace excess across the cohort ($r_s = +\resTraceRank$, Pearson $r = 0.17$), and scalar chord distortion likewise stalls ($r_s = +\resChordRank$) once Bargmann phases are omitted. Phase-retaining $\Delta_{\mathrm{pair}}/E_\ell$, by contrast, ranks every family positively ($r_s = +\resPairRank$, Pearson $r = 0.97$) and holds inside the \resIsolatedCount{} confirmed $|C|=1$ bands ($r_s = +\resIsoPairRank$ vs.\ $+\resIsoTraceRank$ and $+\resIsoChordRank$). Diagonalizing $W(\mathbf{P})$ on $\binom{M}{2}$ pairs (in blocks of size $\sim M/2$) thus offers a fast in-sample screen for relative neutral isolation---though out-of-family extrapolation, charge gaps, and topological order remain independent diagnostics.

\subsubsection{Isospectral native tori and collision-subspace orientation}

\begin{figure*}[tp]
\centering
\includegraphics[width=0.86\textwidth]{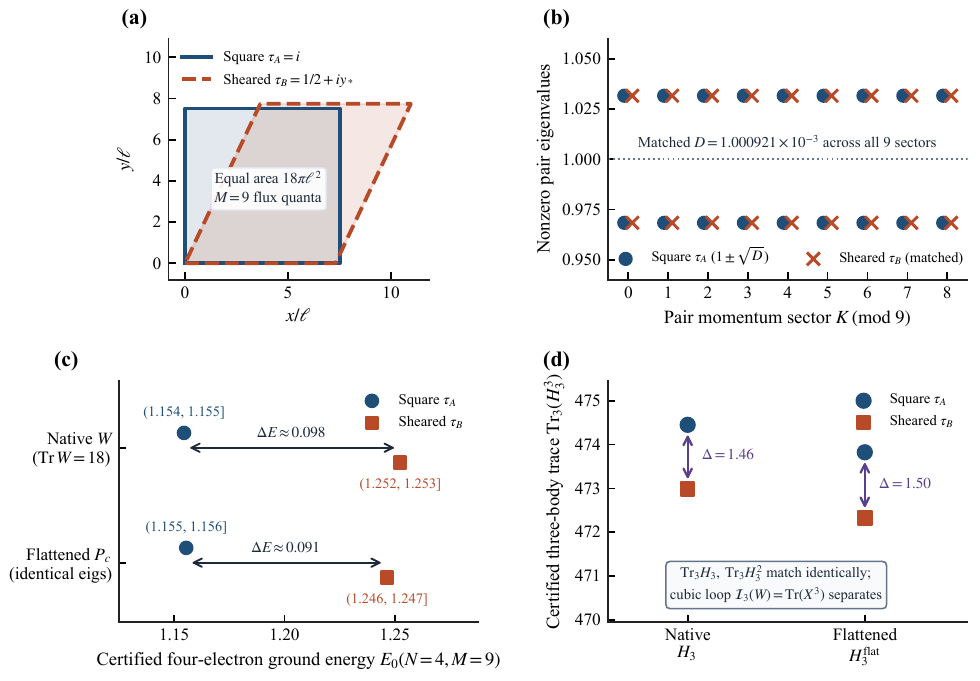}
\caption{Collision-subspace orientation beyond pair eigenvalues on nine-flux isospectral tori (Proposition~\ref{prop:isospectral}, Sec.~\ref{sec:uv_pairbands}). (a)~Equal-area square ($\tau_A = i$) and sheared ($\tau_B = 1/2 + iy_*$) tori at $M = 9$. (b)~Matched nonzero pair eigenvalues $1 \pm \sqrt{D}$ across all nine orbital-sum momentum sectors ($D = \frac{1}{2}\mathrm{Tr}(W_0^2) - 1 \approx 1.0009\times 10^{-3}$). (c)~Interval-certified four-electron compression energies ($N = 4, M = 9$, $\mathrm{Tr}\,W = 18$): both native contacts ($(1.154, 1.155]$ vs.\ $(1.252, 1.253]$) and support-flattened projectors $P_c$ ($(1.155, 1.156]$ vs.\ $(1.246, 1.247]$) split cleanly by $\sim 8\%\text{--}9\%$ despite identical pair spectra. (d)~Exact three-electron exchange-loop invariant [Eq.~\eqref{eq:three_traces_loop}]: $\mathrm{Tr}_3(H_3)$ ($126$) and $\mathrm{Tr}_3(H_3^2)$ ($234$) are locked identically by the pair spectrum, whereas $\mathrm{Tr}_3(H_3^3)$ registers closed three-pair loops $-\mathrm{Tr}(X^3)$ and immediately separates the two tori.}
\label{fig:isospectral}
\end{figure*}

Even if two Hamiltonians share the \emph{entire} two-particle spectrum identically, a distinct geometric ingredient remains invisible to pair eigenvalues: how the repulsive collision subspace sits inside the antisymmetric pair space $\wedge^2\mathcal{H}_1$, and how overlapping pairs interlock inside a many-electron state. A clean continuum construction on nine-flux tori isolates this effect with interval-certified precision [Fig.~\ref{fig:isospectral}].

\begin{proposition}[Isospectral native contacts with distinct compression energies]
\label{prop:isospectral}
Consider the isotropic projected $V_1$ pair contact on two flat nine-flux lowest-Landau-level tori of equal area $2\pi M\ell^2$ ($M = 9$), calibrated to common trace $\mathrm{Tr}\,W = 2M = 18$: the square torus $\tau_A = i$ and the modularly inequivalent sheared torus $\tau_B = \frac{1}{2} + i y_*$. There exists $y_* \in [1.0591969686853,\,1.0591969686856]$ at which the two native pair Hamiltonians have identical eigenvalues in every orbital-sum momentum sector. Yet their four-electron compression ground energies ($N = 4, M = 9$) occupy strictly disjoint interval-certified brackets:
\begin{equation}
\begin{aligned}
E_0^{\mathrm{nat}}(\tau_A = i) &\in (1.154,\,1.155],\\
E_0^{\mathrm{nat}}(\tau_B = \tfrac{1}{2}+iy_*) &\in (1.252,\,1.253].
\end{aligned}
\label{eq:isospectral_native}
\end{equation}
Flattening both positive pair eigenvalues in every sector to unity---forming the support-projector interaction $W_{\mathrm{flat}} = P_c$---preserves the split, giving $(1.155, 1.156]$ versus $(1.246, 1.247]$, and implies a strictly positive one-particle-unitary subspace distance $\min_u \|P_A - (\wedge^2 u) P_B (\wedge^2 u)^\dagger\|_{\mathrm{op}} > 0.015$.
\end{proposition}

Why can two physical contacts agree on every two-electron energy level yet diverge by nearly $9\%$ in four-electron compression energy? Because $M = 9$ is odd, shifting both single-particle orbital labels by $+1$ maps momentum block $s$ unitarily onto $s + 2 \pmod 9$, making all nine pair blocks unitarily equivalent with rank $2$ and trace $2$ [Fig.~\ref{fig:isospectral}(a,b)]. Their two positive eigenvalues $1 \pm \sqrt{D(\tau)}$ are fixed by the single scalar $D(\tau) = \frac{1}{2}\mathrm{Tr}(W_0(\tau)^2) - 1$ ($\approx 1.0009\times 10^{-3}$ at the matched point). All-transfer interval arithmetic (retaining transfers up to cutoff $24$, tail $< 10^{-38}$; Appendix~\ref{app:torus_iso}) brackets a sign change of $D(1/2 + iy) - D(i)$, guaranteeing an exact spectral match across every block. Because the support-flattened projectors $P_A$ and $P_B$ remain separated in Eq.~\eqref{eq:isospectral_native} [Fig.~\ref{fig:isospectral}(c)], neither internal eigenvalue weighting nor any single-particle basis rotation $u$ can bring the two geometries into coincidence.

Tracing powers of the three-electron lift $H_3(W) = W^{(12)} + W^{(23)} + W^{(13)}$ reveals precisely where overlapping subspace orientation first enters. Expanding $H_3(W)^q$ by canonical anticommutation yields (Appendix~\ref{app:torus_iso})
\begin{equation}
\begin{aligned}
\mathrm{Tr}_3(H_3) &= (M - 2)\,\mathrm{Tr}_2(W),\\
\mathrm{Tr}_3(H_3^2) &= (M - 4)\,\mathrm{Tr}_2(W^2) + \mathrm{Tr}_1\!\bigl[K(W)^2\bigr],\\
\mathrm{Tr}_3(H_3^3) &= (M - 6)\,\mathrm{Tr}_2(W^3)\\
 &\quad + 3\,\mathrm{Tr}_1\!\bigl[K(W)K(W^2)\bigr] - \mathrm{Tr}(X^3),
\end{aligned}
\label{eq:three_traces_loop}
\end{equation}
where $K(A)_{ik} = \sum_j A_{ij;kj}$ is the filled-band contraction of a two-body operator $A$, and decomposing $W = \sum_\alpha |\phi_\alpha\rangle\langle\phi_\alpha|$ into antisymmetric pair wave-function matrices $Z_{\alpha,ij} = \langle ij|\phi_\alpha\rangle$ defines the \emph{exchange-loop matrix}
\begin{equation}
X_{(\alpha,i),(\beta,j)} = \sum_{s=0}^{M-1} Z_{\alpha,js}^*\, Z_{\beta,is}.
\label{eq:X_loop}
\end{equation}
Magnetic-translation irreducibility forces $K(W)$ and $K(W^2)$ to be multiples of the identity fixed purely by the pair spectrum, locking both $\mathrm{Tr}_3(H_3) = 126$ and $\mathrm{Tr}_3(H_3^2) = 234$ identically across $\tau_A$ and $\tau_B$. Only the third moment contains the closed three-pair exchange loop $-\mathrm{Tr}(X^3)$ tracing how pairs $(12)$, $(23)$, and $(31)$ share a common electron [Fig.~\ref{fig:isospectral}(d)], immediately splitting the two tori into disjoint brackets: $(474.44, 474.46)$ for the square versus $(472.97, 473.00)$ for the sheared torus (flattened projectors: $(473.81, 473.84)$ vs.\ $(472.31, 472.35)$). Notice the proper scope: while $\mathrm{Tr}(X^3)$ detects subspace orientation using three-electron traces alone, held-out fixed-period tests show that its sign does not universally order four-electron ground energies. Taken together, Table~\ref{tab:uv_spearman} and Proposition~\ref{prop:isospectral} highlight a concrete lesson: \emph{pair collision scales and overlapping collision-subspace alignment supply complementary physical information.}

\subsection{Holomorphic rank protection and scale--compatibility separation}
\label{sec:uv_holomorphic}

If finite-momentum pair spectra set collision energy scales while subspace alignment shapes multi-particle compatibility, what exact role does ideal holomorphic band geometry ($T(\mathbf{k}) = 0$) play? Holomorphic structure does not need to flatten Berry curvature; instead, it protects the \emph{algebraic rank and zero-mode dimension} of local $p$-particle collision constraints across $O(1)$ Berry-curvature modulations.

To keep one consistent weight convention across every section of this paper (including Secs.~\ref{sec:weighted} and~\ref{sec:static_fluid}), define an ideal Aharonov--Casher (AC) band~\cite{AharonovCasher1979,Wang2021,Ledwith2023} by a smooth, strictly positive periodic \emph{probability weight} $w(\mathbf{r}) = e^{-2\chi(\mathbf{r})} > 0$, multiplying each reference LLL orbital $\phi_j(\mathbf{r})$ by the real amplitude $\sqrt{w(\mathbf{r})} = e^{-\chi(\mathbf{r})}$. Forming the positive one-body Gram operator $T_w = P_0 w P_0$ on the reference LLL space ($P_0$) and symmetric orthonormalizing with $S_w = T_w^{-1/2}$ builds orthonormal physical AC orbitals $\psi_j(\mathbf{r}) = \sqrt{w(\mathbf{r})}(S_w\phi_j)(\mathbf{r})$ and exact full-transfer form factors
\begin{equation}
F_w(\mathbf{Q}) = S_w\!\left[\sum_{\mathbf{G}} c_{\mathbf{G}}\, F_0(\mathbf{Q} + \mathbf{G})\right]\!S_w,
\label{eq:AC_FQ}
\end{equation}
where $c_{\mathbf{G}}$ are the Fourier coefficients of $w(\mathbf{r})$. In our numerical stripe benchmarks (Secs.~\ref{sec:uv_qgt} and~\ref{sec:static_fluid}), we use $w_a(x) = e^{2a\cos(Gx)}/I_0(2a)$ with $G^2\ell^2 = \pi$ (or $2\pi$ on square cells), where amplitude $a$ drives nonperturbative Berry-curvature swings ($F_\Omega = 0.9138$ at $a = 1$; $1.300$ at $a = 1.8676$) while preserving $T(\mathbf{k}) \equiv 0$.

Now consider a short-range $p$-particle contact interaction $W_p$ penalizing the leading fermionic coincidence channel ($p = 2$ for Laughlin pairs, $p = 3$ for Moore--Read triples, $p = 4$ for Read--Rezayi quadruples, and higher $p$)~\cite{ReadRezayi1999,Simon2007,Lee2015}. Look explicitly at the pair case ($p = 2$) first. Any antisymmetric two-electron LLL wave function $\Psi_0(z_1, z_2)$ vanishes on the diagonal $z_1 = z_2$; its leading relative derivative defines the linear \emph{coincidence-jet map} $(J_2^0\Psi_0)(z) \propto [(\partial_{z_1} - \partial_{z_2})\Psi_0](z, z)$, producing the nonnegative contact operator $W_2^0 = (J_2^0)^\dagger J_2^0$ (which on a uniform plane is exactly $V_1$). Passing to the weighted AC band multiplies $\Psi_0$ by $\sqrt{w(\mathbf{r}_1)w(\mathbf{r}_2)}$ and pulls back the orbitals via $S_w \wedge S_w$. When the relative derivative $\partial_{z_1} - \partial_{z_2}$ strikes the smooth factor $\sqrt{w(\mathbf{r}_1)w(\mathbf{r}_2)}$, it multiplies $\Psi_0(z, z) \equiv 0$ and drops out identically! Only the derivative acting on $\Psi_0$ survives, picking up the pointwise factor $w(\mathbf{r})$ along the coincidence diagonal.

The exact same cancellation holds for every $p \ge 2$: any antisymmetric $p$-electron wave function vanishes at coincidence at least as fast as the minimal Vandermonde polynomial $\prod_{1\le i<j\le p}(z_i - z_j)$, so any coincidence derivative hitting the scalar product $\prod_{i=1}^p \sqrt{w(\mathbf{r}_i)}$ multiplies a lower-order antisymmetric jet that vanishes identically at coincidence. Consequently, the weighted $p$-body coincidence jet factorizes exactly:
\begin{equation}
W_p^w = (J_p^w)^\dagger J_p^w, \qquad J_p^w = M_{w^{p/2}}\, J_p^0\!\left(\bigwedge\nolimits^{\!p} S_w\right),
\label{eq:jet_rank}
\end{equation}
where $M_{w^{p/2}}$ multiplies pointwise by $w(\mathbf{r})^{p/2} > 0$ along the coincidence diagonal (so $W_p^w$ carries probability weight $w(\mathbf{r})^p$). Because both $M_{w^{p/2}}$ and $\bigwedge^p S_w$ are invertible, exact algebraic rank invariance follows immediately on any $M$-orbital torus (by genus-one Riemann--Roch for the degree-$pM$ center-of-mass bundle):
\begin{equation}
\operatorname{rank} J_p^w = \operatorname{rank} J_p^0 \le pM,\quad \dim\ker W_p^w = \dim\ker W_p^0.
\label{eq:rank_invariance}
\end{equation}

Writing $P_c$ for the orthogonal projector onto the nonzero collision subspace $\operatorname{ran} W_p$ and $[w_{\min}^{\mathrm{spec}}, w_{\max}^{\mathrm{spec}}]$ for the range of nonzero eigenvalues of $W_p$ yields a clean \emph{scale-versus-compatibility decomposition} of the $N$-electron ground energy:
\begin{equation}
w_{\min}^{\mathrm{spec}}\, C_N(P_c) \;\le\; E_0(W_p) \;\le\; w_{\max}^{\mathrm{spec}}\, C_N(P_c),
\label{eq:energy_compat_bridge}
\end{equation}
where $C_N(P_c) \equiv \min_{\Gamma_p}\mathrm{Tr}(P_c\Gamma_p)$ is a purely geometric measure of how incompatible the collision subspace $P_c$ is with $N$-electron antisymmetry. Equations~\eqref{eq:jet_rank}--\eqref{eq:energy_compat_bridge} clarify why holomorphic geometry matters physically: positive-weight modulation preserves the exact collision zero space while rotating $P_c$ and rescaling $[w_{\min}^{\mathrm{spec}}, w_{\max}^{\mathrm{spec}}]$. We now show how these protected local collision zeros assemble a macroscopic bulk compression cost across arbitrary clustering orders.

\section{From Local Wave-Function Zeros to Extensive Bulk Compression}
\label{sec:bulk}

Having seen in Sec.~\ref{sec:uv_pair} how finite-scale interactions carve a correlation hole and how holomorphic geometry preserves the algebraic rank of local $p$-particle collision constraints, we confront the first central bridge between microscopic collisions and macroscopic physics. On a finite torus, showing that no exact zero mode survives once a flux quantum is removed proves $E_0 > 0$, yet leaves open whether the energy \emph{per flux quantum} stays positive in the thermodynamic limit: a sequence of positive total energies could vanish after dividing by area. Securing an extensive bulk compression cost $e_p(\nu) = \liminf E_0/N_\phi > 0$ demands proving that collisions occur with strictly positive probability inside a \emph{fixed finite observation window} whose size never grows with system volume.

This section establishes that bridge in full generality across arbitrary minimal $p$-body short-range contact interactions ($p = 2, 3, 4, \dots$). We start by reviewing why magnetic flux sets the global budget of holomorphic zeros on the torus and why finite-size zero emptiness falls short of a bulk energy density (Sec.~\ref{sec:bulk_flux}). Next, we build the complete local collision rows $B_t$ on a symmetric-gauge disk, work through a concrete two-electron coherent cancellation to show why simple orbital counting fails in two dimensions, and invoke the Feigin--Jimbo--Miwa--Mukhin (FJMM) admissible Jack ideal to obtain the exact local fermionic degree floor $D_s(n)$ (Sec.~\ref{sec:bulk_degree}). In Sec.~\ref{sec:bulk_thm}, we prove an explicit spectator-removal lemma (Lemma~\ref{lem:spectator}) and combine it with a local degree-balance operator to establish Theorem~\ref{thm:bulk_general}: every minimal fermionic $p$-body short-range contact parent carries $e_p(\nu) > 0$ at every fixed excess filling above $\nu_0 = (p-1)/(p+1)$, both on the homogeneous plane and along growing spheres. Section~\ref{sec:bulk_eos} quantitatively brackets the compression equation of state using exact rational finite-window certificates, a tightened degree-filtered asymptotic proof, and a general $p$-body variational upper envelope. Finally, Sec.~\ref{sec:bulk_dilute} separates fixed-excess bulk compression from dilute single-flux defects and spherical local energy-descent coercivity.

\subsection{Magnetic flux as the budget of holomorphic zeros}
\label{sec:bulk_flux}

Why does removing even one magnetic flux quantum lift the ground energy of a nonnegative parent contact Hamiltonian $H_p = \sum_{|I|=p} W_p^{(I)}$ strictly above zero? Pointlike electrons have no classical hard-sphere diameter. Instead, magnetic flux allocates a finite number of holomorphic zeros per unit area that the antisymmetric wave function can distribute among colliding electrons~\cite{Haldane1983,Haldane1985,Haldane1985b}. On a torus $E$ of area $2\pi M\ell^2$, the magnetic line bundle $L$ has degree $N_\phi = M$, while on a Haldane sphere of flux $N_\phi = m$ the lowest Landau level holds $M = m + 1$ orbitals.

Every $N$-electron torus state is an alternating holomorphic section $\Psi(z_1, \dots, z_N)$ of $L^{\boxtimes N}$, carrying $M$ zeros in each electron coordinate $z_i$. Restricting $\Psi$ to a one-dimensional holomorphic test curve $z_i(u) = b_i + a_i u$ ($u \in E$) with integers $a_i$ not all zero satisfying $\sum_i a_i = 0$ (pinning the center of mass) and generic offsets $b_i$ yields a single-variable section $\psi(u)$ whose total number of zeros on $E$ equals the pulled-back bundle degree $M\sum_i a_i^2$. For the Laughlin pair contact ($p = 2$), $\Psi$ must vanish to third order on every pair coincidence $z_i = z_j$. Each coincidence $(a_i - a_j)u + (b_i - b_j) = 0$ has $(a_i - a_j)^2$ distinct solutions on $E$, forcing
\begin{equation}
M\sum_{i=1}^N a_i^2 \;\ge\; 3\sum_{1\le i<j\le N}(a_i - a_j)^2 \;=\; 3N\sum_{i=1}^N a_i^2,
\label{eq:laughlin_zero_count}
\end{equation}
and hence $M \ge 3N$~\cite{Laughlin1983,Haldane1983}.

An analogous pullback count governs the non-Abelian Moore--Read triple contact ($p = 3$, $N \ge 3$)~\cite{MooreRead1991,ReadRezayi1996}. Factoring out one torus prime form---the periodic cousin of $(z_i - z_j)$, built from the odd Jacobi theta function $\vartheta_1(z_i - z_j)$---for every pair strips away antisymmetry and leaves a symmetric holomorphic section $F(z_1, \dots, z_N)$ whose triple coincidence $F(z, z, z, \dots)$ vanishes. Permutation symmetry forces a third electron approaching a fused pair to generate at least a second-order zero. Fusing the maximal number of disjoint pairs for which the restricted section remains nonzero leaves grouped coordinates $x_1, \dots, x_g$ of cluster sizes $c_i \in \{1, 2\}$ ($\sum_i c_i = N$). Approaching two distinct clusters creates a zero of order at least $2c_i c_j$, plus $1$ whenever both are unfused singles ($c_i = c_j = 1$). Pulling back along $x_i(u) = b_i + a_i u$ with $\sum_i c_i a_i = 0$ forces (Appendix~\ref{app:torus_iso})
\begin{equation}
M\sum_i c_i a_i^2 \;\ge\; 2N\sum_i c_i a_i^2 + \sum_{\substack{i<j \\ c_i=c_j=1}}(a_i - a_j)^2,
\label{eq:mr_flux_ineq}
\end{equation}
locking $M \ge 2N$ (and showing that at half filling $M = 2N$, at most one unpaired single can remain). On the sphere, the densest zero-mode thresholds sit at flux $N_\phi = 3N - 3$ for Laughlin and $N_\phi = 2N - 3$ (even $N$) for Moore--Read.

By the rank invariance established in Sec.~\ref{sec:uv_holomorphic} [Eq.~\eqref{eq:rank_invariance}], these finite-size flux bounds pass unchanged to every smooth positive-weight ideal AC band. Crossing below threshold empties the global zero space and guarantees $E_0(H_p) > 0$. Turning that global obstruction into a strictly positive energy \emph{per flux quantum} $e_p(\nu) > 0$, however, requires counting analytic zeros inside a local observation window of fixed orbital count $K$.

\subsection{Complete collision rows, coherent avoidance, and the FJMM degree floor}
\label{sec:bulk_degree}

Consider the minimal fermionic $p$-body short-range contact parent (generalized Haldane pseudopotential) for any integer $p \ge 2$ ($p = 2$ Laughlin, $p = 3$ Moore--Read, $p = 4$ Read--Rezayi $\mathbb{Z}_3$, and higher-$p$ parents)~\cite{ReadRezayi1999,Simon2007,Lee2015}. Define the three structural parameters
\begin{equation}
s \equiv p - 1, \qquad \nu_0 \equiv \frac{s}{s + 2} = \frac{p - 1}{p + 1}, \qquad d_0 \equiv \binom{p}{2}.
\label{eq:cluster_params}
\end{equation}
In the planar lowest Landau level (symmetric gauge, $\ell = 1$), the unit-normalized parent projects every $p$-electron cluster onto its unique minimal relative Vandermonde state of total degree $d_0$, summed equally across all center-of-mass angular-momentum orbitals.

Focus on the finite disk spanned by the first $K$ symmetric-gauge orbitals ($i = 0, 1, \dots, K-1$), with normalized wave functions $\phi_i(z) = (2\pi\,2^i i!)^{-1/2} z^i e^{-|z|^2/4}$ whose peak radius sits at $\sqrt{2i}\,\ell$. For an ordered $p$-tuple $I = (i_1 < \dots < i_p)$, write the Vandermonde factor $\Delta(I) = \prod_{1\le a<b\le p}(i_b - i_a)$ and the annihilation word $c_I = c_{i_p}\cdots c_{i_1}$ (acting with the lowest index first). At each total orbital angular momentum $t = d_0 + h$ ($h \ge 0$), the normalized planar collision row is
\begin{equation}
B_t = \left[\frac{h!}{p^h \prod_{j=0}^{p-1} j!}\right]^{1/2} \sum_{\substack{|I|=p \\ \sum I = t}} \frac{\Delta(I)\,c_I}{\sqrt{\prod_{i\in I} i!}},
\label{eq:general_contact_row}
\end{equation}
normalized by the discrete Vandermonde identity $\sum_{|I|=p,\,\sum I = t}\Delta(I)^2/\prod_{i\in I} i! = p^h\prod_{j=0}^{p-1} j!/h!$.

Before advancing to general $p$, it is illuminating to inspect a single two-electron row ($p = 2$, $d_0 = 1$) at $t = 3$ ($h = 2$). Only two pairs of symmetric-gauge orbitals sum to $t = 3$: $(0, 3)$ with $\Delta = 3$, and $(1, 2)$ with $\Delta = 1$. Substituting into Eq.~\eqref{eq:general_contact_row} gives
\begin{equation}
B_3 = \frac{\sqrt{3}}{2}\,c_3 c_0 + \frac{1}{2}\,c_2 c_1.
\label{eq:B3_worked}
\end{equation}
Notice what Eq.~\eqref{eq:B3_worked} tells us physically [Fig.~\ref{fig:bulk_mech}(a)]: an individual Slater determinant such as $|1, 2\rangle$ occupies two neighboring orbitals and pays collision weight $|1/2|^2 = 1/4$, yet the coherent superposition $|\psi_{\mathrm{avoid}}\rangle = \frac{1}{2}|0, 3\rangle - \frac{\sqrt{3}}{2}|1, 2\rangle$ satisfies $B_3|\psi_{\mathrm{avoid}}\rangle = 0$ identically! In two dimensions, electrons avoid short-range collisions through \emph{quantum-coherent superpositions across pairs of identical total angular momentum}, not by obeying a classical rule forbidding adjacent orbital occupations. That is why naive classical orbital counters fail on large 2D systems (as Sec.~\ref{sec:op_geometry} proves directly), and why a genuine bulk proof must work with the full algebraic kernel of $B_t$.

Because every orbital index $i \in I$ participating in Eq.~\eqref{eq:general_contact_row} obeys $i \le t$, every collision row with $d_0 \le t < K$ sits \emph{completely inside} the $K$-orbital window. Summing these complete rows defines the nonnegative local Fock-space contact operator
\begin{equation}
J_{p,K} = \sum_{t = d_0}^{K-1} B_t^\dagger B_t,
\label{eq:J_pK}
\end{equation}
acting on the full $2^K$-dimensional local Fock space, where the particle number inside the window fluctuates freely. In any magnetically homogeneous planar state of bulk energy per flux quantum $e_p$, each normalized center-of-mass row carries the exact same expectation $\langle B_t^\dagger B_t\rangle = e_p / p$: a charge-$p$ center-of-mass degree of freedom hosts $p$ orbitals per electron flux quantum, and homogeneity forces its reduced density matrix to commute with all center-of-mass magnetic translations. Summing over the $K - d_0$ complete rows inside the window gives the exact normalization bridge
\begin{equation}
\langle J_{p,K}\rangle = \frac{K - d_0}{p}\,e_p.
\label{eq:J_pK_norm}
\end{equation}

Which local electron numbers $n$ and total angular degrees $L = \sum_{i=0}^{K-1} i\,n_i$ can populate $\ker J_{p,K}$ at zero collision energy? Take any $n$-particle vector $v \in \ker J_{p,K}$ of total degree $L < K$, and represent it as an antisymmetric polynomial $F(z_1, \dots, z_n)$ via $\psi(z) = \sum_{j=0}^{K-1} c_j z^j/\sqrt{j!}$. Differentiating $p$ coordinates at orders $0, 1, \dots, p-1$ along a $p$-particle coincidence produces the falling-factorial determinant $\prod_{a<b}(i_b - i_a) = \Delta(I)$ on every $p$-tuple $I$---which, at each remaining cluster degree $t \le L < K$, is a nonzero scalar multiple of $B_t$ acting alongside arbitrary spectator annihilators. Since $B_t v = 0$ for all $d_0 \le t < K$, the leading $p$-particle coincidence jet vanishes identically. Dividing out the global Vandermonde $\Delta_n(z_1, \dots, z_n) = \prod_{1\le a<b\le n}(z_a - z_b)$ leaves a \emph{symmetric} polynomial quotient $Q(z_1, \dots, z_n)$: the differentiated internal Vandermonde contributes $\prod_{a=0}^{p-1} a! \neq 0$, while generic spectator coordinates leave all remaining Vandermonde factors nonzero, forcing $Q$ to vanish whenever $p = s + 1$ arguments coincide.

Here the Feigin--Jimbo--Miwa--Mukhin (FJMM) ideal theorem~\cite{FJMM2002} delivers the exact local degree floor. The ideal of symmetric polynomials vanishing at $(s + 1)$-fold coincidences is spanned by $(s, 2)$-admissible Jack polynomials~\cite{BernevigHaldane2008,ReadRezayi1999}, whose sorted partitions obey the spacing rule $\mu_{i+s} \ge \mu_i + 2$, minimized by $\mu_i = 2\lfloor(i-1)/s\rfloor$. (This counts dimensions in the polynomial basis; as Eq.~\eqref{eq:B3_worked} already showed, individual Slater determinants inside a 2D zero mode mix coherently rather than freezing into a single 1D root string.) Multiplying back by the global Vandermonde of degree $\binom{n}{2}$ locks the minimum fermionic total degree of every nonzero $n$-particle vector in $\ker J_{p,K}$ at
\begin{equation}
\begin{aligned}
D_s(n) &= \binom{n}{2} + 2\sum_{j=0}^{n-1}\left\lfloor\frac{j}{s}\right\rfloor\\
 &= \frac{n^2}{2\nu_0} - \frac{3n}{2} + \frac{b(s - b)}{s}, \qquad b = n \bmod s.
\end{aligned}
\label{eq:Ds_degree}
\end{equation}
Since $b(s-b) \ge 0$, every local zero-energy state satisfies the quadratic degree floor $2L \ge n^2/\nu_0 - 3n$. Table~\ref{tab:fjmm_patterns} summarizes these exact parameters across $p = 2, 3, 4, 5$. Direct integer elimination of the factorially rescaled coincidence maps independently checks this algebra across $209$ degree sectors in one implementation and $149$ complementary sectors (reaching $n = 10$) in another: for $(p, n) = (2, 5), (3, 7), (4, 8), (5, 9)$, the first nonzero kernel appears precisely at $L = 30, 39, 42, 48$ with nullity $1$ in every case. These finite integer checks confirm our normalization; the arbitrary-$p$ bulk theorem below rests strictly on the algebraic proof.

\begin{table}[tbp]
\centering
\caption{Minimal fermionic $p$-body clustering parents, critical zero-mode fillings $\nu_0 = (p-1)/(p+1)$, densest $(s,2)$-admissible Jack root patterns (fermionic orbital occupations), quadratic FJMM degree floors $D_s(n)$ [Eq.~\eqref{eq:Ds_degree}], and exact integer-verified first nonzero kernel degrees $L_{\min}$ (nullity $1$ in every case; Sec.~\ref{sec:bulk_degree}).}
\label{tab:fjmm_patterns}
\scriptsize
\setlength{\tabcolsep}{2.0pt}
\begin{ruledtabular}
\renewcommand{\arraystretch}{1.16}
\begin{tabular}{lcccc}
\textbf{Parent ($p, s$)} & $\nu_0$ & \textbf{Root pattern} & $D_s(n)$ ($s|n$) & $(n, L_{\min})$ \\
\colrule
Laughlin ($2, 1$) & $1/3$ & $100100\dots$ & $\frac{3}{2}n^2 - \frac{3}{2}n$ & $(5, 30)$ \\
Moore--Read ($3, 2$) & $1/2$ & $110011\dots$ & $n^2 - \frac{3}{2}n$ & $(7, 39)$ \\
Read--Rezayi ($4, 3$) & $3/5$ & $111001\dots$ & $\frac{5}{6}n^2 - \frac{3}{2}n$ & $(8, 42)$ \\
$\mathbb{Z}_4$ cluster ($5, 4$) & $2/3$ & $111100\dots$ & $\frac{3}{4}n^2 - \frac{3}{2}n$ & $(9, 48)$ \\
\end{tabular}
\end{ruledtabular}
\end{table}

\subsection{Spectator removal and the constructive bulk-compression theorem}
\label{sec:bulk_thm}

\begin{figure*}[tp]
\centering
\includegraphics[width=0.86\textwidth]{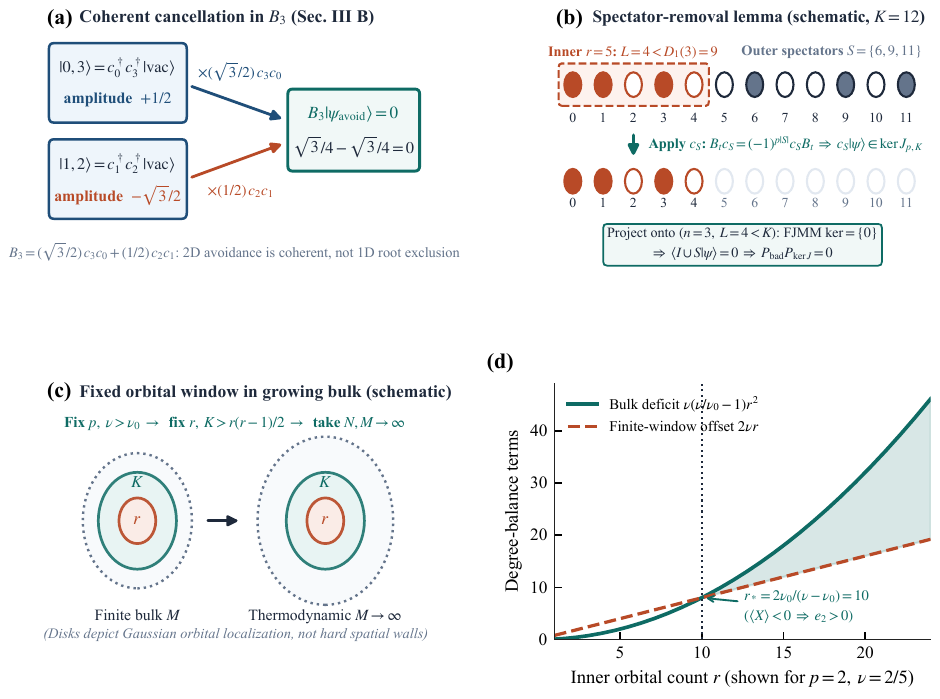}
\caption{Constructive mechanism turning local holomorphic zeros into extensive bulk compression (Secs.~\ref{sec:bulk_degree}--\ref{sec:bulk_thm}, Lemma~\ref{lem:spectator}, and Theorem~\ref{thm:bulk_general}). (a)~Single collision row $B_3 = \frac{\sqrt{3}}{2}c_3 c_0 + \frac{1}{2}c_2 c_1$ [Eq.~\eqref{eq:B3_worked}]: although $|1,2\rangle$ occupies adjacent orbitals, the coherent superposition $\frac{1}{2}|0,3\rangle - \frac{\sqrt{3}}{2}|1,2\rangle$ sits strictly inside $\ker B_3$, illustrating why 2D avoidance is quantum-coherent rather than classical orbital exclusion. (b)~Spectator-removal lemma (Lemma~\ref{lem:spectator}): annihilating any outer spectator configuration $S \subseteq \{r, \dots, K-1\}$ maps $\ker J_{p,K}$ into itself and confines forbidden inner degrees $L_r < D_s(n_r) \le \binom{r}{2} < K$ to the empty-kernel sector, forcing $J_{p,K} \succeq \lambda_{p,K} P_{\mathrm{bad}}$. (c)~Order of limits: holding the local orbital window $(r, K)$ fixed while taking system size $N, M \to \infty$. (d)~Inner-disk degree balance $X = 2L_r - n_r^2/\nu_0 + 3n_r$ [Eq.~\eqref{eq:X_balance}] at $p = 2, \nu = 2/5$: above $r_* = 2\nu_0/(\nu - \nu_0) = 10$, the quadratic bulk deficit $\nu(\nu/\nu_0 - 1)r^2$ overtakes the linear finite-window offset $2\nu r$, forcing $\langle X\rangle < 0$ and $e_2 > 0$.}
\label{fig:bulk_mech}
\end{figure*}

A subtle step stands between Eq.~\eqref{eq:Ds_degree} and a bulk energy lower bound. Inside a finite local disk of $K$ orbitals, a many-body state can simultaneously occupy inner orbitals ($i < r$) and outer orbitals ($r \le i < K$), so the \emph{total} window degree $L_K$ may easily exceed $K$ even when the inner $r$ orbitals are overcrowded! Why can outer spectator electrons sitting in $\{r, \dots, K-1\}$ not shield an overcrowded inner disk from paying a collision penalty? The following lemma answers that question directly [Fig.~\ref{fig:bulk_mech}(b)].

\begin{lemma}[Spectator-removal lemma]
\label{lem:spectator}
Fix $p \ge 2$, choose an inner disk of $r$ orbitals ($0 \le i < r$), and choose a larger window $K > \binom{r}{2}$. Let $n_r = \sum_{i=0}^{r-1} n_i$ and $L_r = \sum_{i=0}^{r-1} i\,n_i$ be the inner electron count and inner total degree, and let $P_{\mathrm{bad}}$ project onto the subspace of the full $2^K$-dimensional local Fock space spanned by Fock states violating the FJMM floor on the inner disk, $L_r < D_s(n_r)$. Then $P_{\mathrm{bad}}$ is strictly orthogonal to $\ker J_{p,K}$:
\begin{equation}
P_{\mathrm{bad}}\,P_{\ker J_{p,K}} = 0, \qquad J_{p,K} \;\succeq\; \lambda_{p,K}\,P_{\mathrm{bad}},
\label{eq:spectator_lemma}
\end{equation}
where $\lambda_{p,K} > 0$ is the smallest nonzero eigenvalue of $J_{p,K}$ on the finite $2^K$-dimensional local Fock space.
\end{lemma}

\begin{proof}
Let $|\psi\rangle \in \ker J_{p,K}$, so $B_t|\psi\rangle = 0$ for every $d_0 \le t < K$. Fix any outer spectator subset $S \subseteq \{r, \dots, K-1\}$ and form $|\chi\rangle = c_S|\psi\rangle$, where $c_S = \prod_{j\in S} c_j$ annihilates the outer spectators. Because every collision row $B_t$ is a homogeneous polynomial of degree $p$ in the annihilation operators, it obeys the exact sign-commutation identity $B_t c_S = (-1)^{p|S|} c_S B_t$, ensuring $B_t|\chi\rangle = 0$ for all $d_0 \le t < K$ and therefore $|\chi\rangle \in \ker J_{p,K}$.

Since every term $B_t^\dagger B_t$ preserves total particle number $\hat{N}_K = \sum_{j=0}^{K-1} n_j$ and total orbital degree $\hat{L}_K = \sum_{j=0}^{K-1} j\,n_j$, the operator $J_{p,K}$ commutes with both $\hat{N}_K$ and $\hat{L}_K$. Consequently, every joint eigenspace component $|\chi_{n, L}\rangle$ of $|\chi\rangle$ also belongs to $\ker J_{p,K}$. Now take any forbidden inner outcome $(n_r, L_r)$ with $L_r < D_s(n_r)$. Because any subset of the first $r$ orbitals has total degree at most $\binom{r}{2} < K$, we have $L_r < K$, so the FJMM degree floor Eq.~\eqref{eq:Ds_degree} applies directly to the entire vector $|\chi_{n_r, L_r}\rangle \in \ker J_{p,K}$ and forces $|\chi_{n_r, L_r}\rangle = 0$ identically. In particular, its component with empty outer orbitals---which is precisely the amplitude of $|\psi\rangle$ on inner occupation $(n_r, L_r)$ accompanied by outer spectator set $S$, up to a fermionic sign---vanishes identically. Since $S$ and the forbidden inner pair $(n_r, L_r)$ were arbitrary, $P_{\mathrm{bad}}|\psi\rangle = 0$ for every $|\psi\rangle \in \ker J_{p,K}$, proving $P_{\mathrm{bad}} P_{\ker J_{p,K}} = 0$.

On the finite $2^K$-dimensional local Fock space, spectral decomposition gives $J_{p,K} \succeq \lambda_{p,K}(I - P_{\ker J_{p,K}})$. Because $P_{\mathrm{bad}}$ and $I - P_{\ker J_{p,K}}$ are orthogonal projections with $\operatorname{ran} P_{\mathrm{bad}} \subseteq (\ker J_{p,K})^\perp$, we have $P_{\mathrm{bad}} \preceq I - P_{\ker J_{p,K}}$ and hence $J_{p,K} \succeq \lambda_{p,K} P_{\mathrm{bad}}$.
\end{proof}

Lemma~\ref{lem:spectator} turns the algebraic degree floor directly into a volume-independent lower bound on bulk energy per flux quantum [Fig.~\ref{fig:bulk_mech}(c,d)].

\begin{theorem}[Constructive bulk compression for generalized short-range contact parents]
\label{thm:bulk_general}
For every fixed integer $p \ge 2$ ($s = p - 1$, $\nu_0 = (p - 1)/(p + 1)$, $d_0 = \binom{p}{2}$), choose an inner orbital count $r > s$ and a window cutoff $K > \binom{r}{2}$, and let $\lambda_{p,K} > 0$ be the smallest nonzero eigenvalue of $J_{p,K}$ on the full $2^K$-dimensional local Fock space. Then the bulk energy per flux $e_p(\nu)$ of the minimal $p$-body Vandermonde parent---both for magnetically homogeneous planar states and along growing spheres ($N/M \to \nu$)---obeys
\begin{equation}
e_p(\nu) \;\ge\; \frac{ps\,\lambda_{p,K}\,\nu}{2(K - d_0)(r - s)}\,\Bigl[\bigl(\nu/\nu_0 - 1\bigr)r - 2\Bigr]_+,
\label{eq:bulk_general}
\end{equation}
where $[x]_+ \equiv \max(x, 0)$. In particular, choosing any integer $r > 2\nu_0/(\nu - \nu_0)$ guarantees $e_p(\nu) > 0$ at every fixed excess filling $\nu > \nu_0$.
\end{theorem}

\begin{proof}
The proof unfolds in four transparent steps:

\emph{Step 1 (Forbidden inner projection).} By Lemma~\ref{lem:spectator}, every forbidden inner outcome ($L_r < D_s(n_r)$) sits orthogonally to $\ker J_{p,K}$, yielding $J_{p,K} \succeq \lambda_{p,K} P_{\mathrm{bad}}$ on the local $2^K$-dimensional Fock space.

\emph{Step 2 (Local degree-balance operator).} Define on the inner $r$ orbitals
\begin{equation}
X \equiv 2L_r - \frac{n_r^2}{\nu_0} + 3n_r.
\label{eq:X_balance}
\end{equation}
On every allowed inner configuration ($L_r \ge D_s(n_r)$), Eq.~\eqref{eq:Ds_degree} forces $X \ge 0$. On \emph{every} configuration---including forbidden ones---Pauli exclusion enforces $n_r \le r$ and $L_r \ge \binom{n_r}{2}$ (achieved by filling the innermost $n_r$ orbitals $0, 1, \dots, n_r - 1$), giving the pointwise lower floor
\begin{equation}
X \;\ge\; n_r(n_r - 1) - \frac{n_r^2}{\nu_0} + 3n_r = 2n_r - \frac{2}{s}n_r^2 \;\ge\; -\frac{2r(r - s)}{s},
\label{eq:X_pauli}
\end{equation}
since the concave parabola $2n - (2/s)n^2$ reaches its minimum on $\{0, 1, \dots, r\}$ at $n = r > s$. Combining $X \ge 0$ on $I - P_{\mathrm{bad}}$ with Eq.~\eqref{eq:X_pauli} on $P_{\mathrm{bad}}$ produces the operator bound
\begin{equation}
P_{\mathrm{bad}} \;\succeq\; -\frac{s}{2r(r - s)}\,X.
\label{eq:Pbad_X}
\end{equation}

\emph{Step 3 (Homogeneous density and Jensen's inequality).} In a magnetically homogeneous planar state of filling $\nu$, every orbital carries mean occupation $\langle n_i\rangle = \nu$, so $\langle n_r\rangle = \nu r$ and $2\langle L_r\rangle = 2\sum_{i=0}^{r-1} i\nu = \nu r(r - 1)$. Applying Jensen's inequality $\langle n_r^2\rangle \ge \langle n_r\rangle^2 = \nu^2 r^2$ inside Eq.~\eqref{eq:X_balance} forces
\begin{equation}
\langle X\rangle \;\le\; \nu r(r - 1) - \frac{\nu^2 r^2}{\nu_0} + 3\nu r = -\nu r\bigl[(\nu/\nu_0 - 1)r - 2\bigr].
\label{eq:X_jensen}
\end{equation}
Chaining Eqs.~\eqref{eq:J_pK_norm}, \eqref{eq:spectator_lemma}, \eqref{eq:Pbad_X}, and \eqref{eq:X_jensen} yields Eq.~\eqref{eq:bulk_general} directly. Notice the order of limits: one first fixes $p \ge 2$ and $\nu > \nu_0$, chooses finite $r > 2\nu_0/(\nu - \nu_0)$ and $K > \binom{r}{2}$, and only then sends total volume to infinity. No uniform cluster spectral gap enters the argument.

\emph{Step 4 (Exact transfer to growing spheres).} On a sphere of flux $m$ ($M = m + 1$ orbitals), the minimal $p$-body contact multiplet has total spin $pm/2 - d_0$ and dimension $R_{p,M} = pM - p^2 + 1$. Averaging any ground state over $SU(2)$ rotations leaves the energy invariant while equalizing every orbital occupation to $N/M$ and every normalized contact-row expectation to $E_p/R_{p,M}$. At fixed $t < K$, the spherical collision rows carry $\Delta(I)\sqrt{\prod_{i\in I}\binom{m}{i}}$ and converge entrywise to $B_t^{\mathrm{pl}}$. To ensure that the smallest nonzero eigenvalue $\lambda_{p,K}(M)$ converges cleanly without accidental rank collapse, introduce the positive diagonal orbital scalings $g_i(m) = \sqrt{(m)_i/m^i}$ (falling factorial $(m)_i = m(m-1)\cdots(m-i+1)$) and $D_n = \mathrm{diag}\prod_{i\in I} g_i(m)$. Direct substitution verifies the exact algebraic factorization
\begin{equation}
B_t^{\mathrm{sph}} = \gamma_t\,D_{n-p}^{-1} B_t^{\mathrm{pl}} D_n, \qquad \gamma_t > 0.
\label{eq:sphere_transfer}
\end{equation}
Because $D_n$ is invertible and approaches the identity as $m \to \infty$ at fixed $K$, the spherical contact stack keeps the exact same kernel rank in every local number sector and obeys $\lambda_{p,K}(M) \to \lambda_{p,K} > 0$. Replacing $p$ by $R_{p,M}/M \to p$ transfers Eq.~\eqref{eq:bulk_general} to every growing spherical sequence ($N/M \to \nu$, where energy per orbital and per flux coincide asymptotically).
\end{proof}

Both the power and the exact boundaries of Theorem~\ref{thm:bulk_general} stand in plain view. On the positive side, it proves an unconditional extensive compression cost for \emph{every} minimal fermionic $p$-body contact order $p = 2, 3, 4, \dots$---covering Laughlin, Moore--Read, Read--Rezayi $\mathbb{Z}_3$, and higher-$p$ parents in a single constructive stroke---and automatically caps the filling of any complete-row zero face at $\nu_0(1 + 2/r)$. On the cautious side, because $\lambda_{p,K}$ decreases as $r$ and $K$ expand near $\nu \downarrow \nu_0$, Eq.~\eqref{eq:bulk_general} does not by itself prove a uniform positive right slope $\partial_+ e_p(\nu_0) > 0$, a square-torus thermodynamic limit, or a neutral excitation gap.

\subsection{Quantitative equation of state: rational lower floors and general upper envelopes}
\label{sec:bulk_eos}

\begin{figure*}[tp]
\centering
\includegraphics[width=0.86\textwidth]{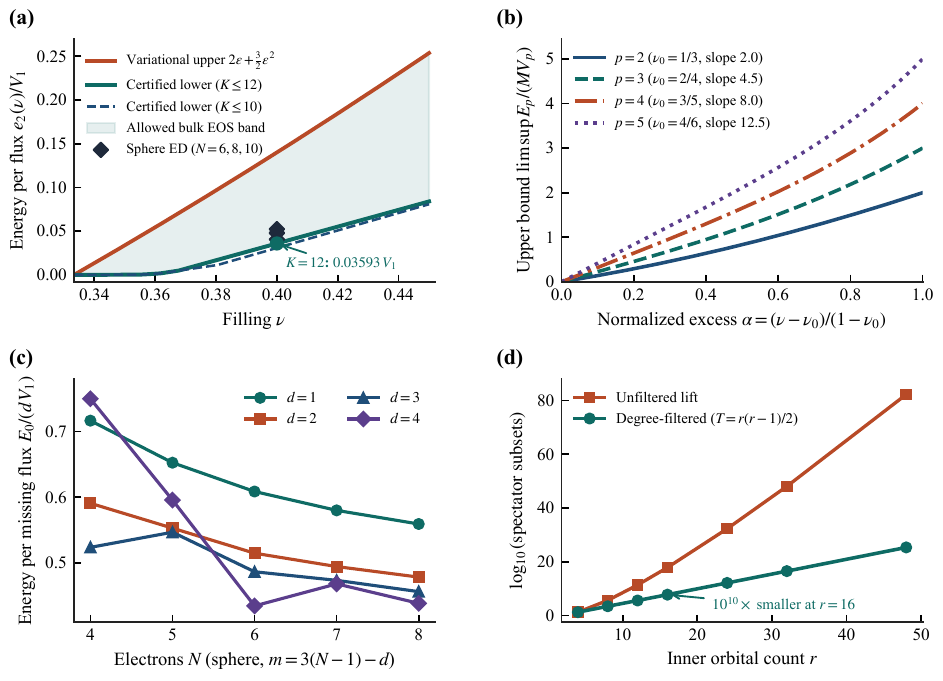}
\caption{Quantitative compression equation of state, general-$p$ variational upper envelopes, spherical dilute-defect calibration, and degree-filtered spectator counts (Secs.~\ref{sec:bulk_eos}--\ref{sec:bulk_dilute}). (a)~Certified rational planar $V_1$ lower bounds $e_2(\nu)/V_1$ from $K \le 10$ and $K \le 12$ symmetric-gauge windows with diagonal pair homogeneity (reaching $0.03593\,V_1$ at $\nu = 2/5$), exact spherical ED at $N/M = 2/5$ ($N = 6, 8, 10$), and the variational upper envelope Eq.~\eqref{eq:sivupper} ($2\epsilon + \frac{3}{2}\epsilon^2$ at $p = 2$). (b)~Universal clustered-parent variational upper envelopes $\frac{p}{p+1}[p\alpha + \alpha^p]$ [Eq.~\eqref{eq:sivupper}] across minimal clustering orders $p = 2, 3, 4, 5$. (c)~Exact spherical $V_1$ ground energy per missing flux $E_0/(d\,V_1)$ for $d = 1\text{--}4$ across $N = 4\text{--}8$. (d)~Spectator subset multiplicity versus inner orbital count $r$, comparing unfiltered subsets against the degree-filtered cutoff $T = \binom{r}{2}$ [Eq.~\eqref{eq:degree_filter}], a $10^{10}$-fold reduction at $r = 16$.}
\label{fig:cluster_comp}
\end{figure*}

Theorem~\ref{thm:bulk_general} guarantees $e_p(\nu) > 0$ at every fixed excess $\epsilon = \nu - \nu_0 > 0$. To pin down the actual bulk compression equation of state quantitatively, we pair optimized exact rational finite-window lower bounds with a tightened degree-filtered asymptotic estimate and a universal variational upper envelope [Fig.~\ref{fig:cluster_comp}].

\emph{Exact rational lower floors at $\nu = 2/5$.} Rather than bounding $J_{p,K}$ through a single coarse spectral gap $\lambda_{p,K}$, we search directly on the $2^K$-dimensional local Fock space for nonnegative operator certificates
\begin{equation}
Y = c I + \sum_{t=1}^{K-1} w_t B_t^\dagger B_t - \sum_{i=0}^{K-1} h_i n_i + \sum_\alpha \mu_\alpha E_\alpha \;\succeq\; 0,
\label{eq:local_affine_cert}
\end{equation}
normalized by $\sum_t w_t = 2$ (so $\langle\sum_t w_t B_t^\dagger B_t\rangle = e_2(\nu)$ in any homogeneous state), where $\{E_\alpha\}$ are optional zero-mean homogeneous diagonal pair-translation equalities. Rescaling every Fock determinant $|I\rangle$ by $\sqrt{\prod_{i\in I} i!}$ turns every matrix entry into an exact rational number, audited by fraction-free positive pivots with zero floating-point tolerance. At $\nu = 2/5$ ($V_1 = 1$), a ten-orbital rows-only certificate ($E_\alpha = 0$, $1{,}024$ pivots) establishes $e_2(2/5) \ge 0.0198904$ (and a twelve-orbital rows-only witness certifies positive energy above $\nu = 0.349074$, while a matching zero-energy local density matrix reaches $\nu = 0.345067$). Incorporating homogeneous diagonal pair-translation identities tightens the certified floors sharply across growing windows [Fig.~\ref{fig:cluster_comp}(a)]: $K = 6$ certifies $0.0214559$ ($0.0217903$ in an affine family), $K = 8$ reaches $0.0281243526534$ (bounded by a rational zero witness at $\nu = 0.353553397\dots$), $K = 10$ reaches $0.03080893$, and $K = 12$ reaches
\begin{equation}
e_2(2/5) \;\ge\; 0.0359280558492\,V_1.
\label{eq:K12_floor}
\end{equation}
Tracing twenty certified affine lines $e_2(\nu) \ge a(\epsilon - \epsilon_K)$ across prescribed slopes $a$ maps the slope--threshold frontier directly: at $a = 1/2$, diagonal pair homogeneity pulls $\epsilon_K$ down from $0.050343$ (rows only) to $0.030444$ at $K = 8$ and $0.024955$ at $K = 10$.

\emph{Degree-filtered spectator asymptotics.} For the planar $V_1$ parent at small excess $\epsilon = \nu - 1/3$, we can tighten the scaling of the finite-window floor analytically without ever leaving the local window. Set $T = \binom{r}{2}$ and $K = T + 1$. Using Gao's uniform planar full-Fock spectral gap $g = 1/5$~\cite{Gao2026gap} on degree-bounded blocks, compress the $n$-body inequality to total degree at most $T$ \emph{before} lifting to the $K$-orbital Fock space. Every forbidden inner configuration sits inside a degree block with empty kernel, and every spectator subset $S$ entering the lifted summand $B_t^\dagger(\prod_{i\in S} n_i)B_t \preceq B_t^\dagger B_t$ obeys $\sum_{i\in S} i \le T - t$. Counting distinct-part partitions bounds the total spectator multiplicity $C_r$ by
\begin{equation}
C_r \;\le\; 2 e^{uT}\prod_{j\ge 1}\bigl(1 + e^{-uj}\bigr) \;\le\; 2\exp\!\left(uT + \frac{\pi^2}{12u}\right)
\label{eq:degree_filter}
\end{equation}
for every $u > 0$ (the prefactor $2$ accounts for orbital $0$). Already at $r = 16$, Eq.~\eqref{eq:degree_filter} shrinks spectator multiplicity by ten orders of magnitude, from $6.80\times 10^{17}$ down to $52{,}242{,}424$ [Fig.~\ref{fig:cluster_comp}(d)].

Optimizing $u = \pi/\sqrt{12T}$ yields $C_r \le 2\exp(\pi\sqrt{T/3}) \le 2\exp(\pi r/\sqrt{6})$. Now fix any small parameter $\delta > 0$ and pick the inner disk size
\begin{equation}
r = \left\lceil\frac{2(1 + \delta)}{3\epsilon}\right\rceil.
\label{eq:r_fixed_delta}
\end{equation}
With this choice, the excess bracket in Eq.~\eqref{eq:X_jensen} satisfies $(3\nu - 1)r - 2 = 3\epsilon r - 2 \ge 2\delta > 0$, remaining uniformly positive for every $\epsilon > 0$. Combining $g P_{\mathrm{bad}} \preceq C_r J_{2,K}$ with Eqs.~\eqref{eq:J_pK_norm}, \eqref{eq:Pbad_X}, and~\eqref{eq:X_jensen} gives $e_2(1/3+\epsilon)/V_1 \ge \mathrm{poly}(\epsilon,\delta)\,e^{-\pi r/\sqrt{6}}$. Taking $\epsilon \downarrow 0$ at fixed $\delta > 0$ eliminates all polynomial prefactors under $\epsilon\log(\cdot)$ and produces $\liminf_{\epsilon\downarrow 0}\,\epsilon\log[e_2(1/3+\epsilon)/V_1] \ge -\frac{2(1+\delta)\pi}{3\sqrt{6}}$; letting $\delta \downarrow 0$ then proves the exact finite-window asymptotic rate
\begin{equation}
\liminf_{\epsilon\downarrow 0}\,\epsilon\log\!\left(\frac{e_2(1/3 + \epsilon)}{V_1}\right) \;\ge\; -\frac{2\pi}{3\sqrt{6}}.
\label{eq:exp_rate}
\end{equation}
This removes the $\log(1/\epsilon)$ penalty of crude subset counting, while remaining a conservative finite-window lower guarantee rather than the true physical equation of state.

\emph{General $p$-body variational upper envelope.} Bounding the bulk energy density from \emph{above} reveals a direct correlation identity valid for every minimal contact order $p \ge 2$. On a sphere of $M = m + 1$ orbitals, Schur averaging expresses the minimal $p$-body parent as an $SU(2)$ rotation integral over the highest-spin compact Slater $p$-tuple:
\begin{equation}
H_p = (pM - p^2 + 1)\int d\Omega\,\prod_{j=0}^{p-1} n_j(\Omega).
\label{eq:schur_Hp}
\end{equation}
Starting from any compatible spherical zero state of $n_0$ electrons ($n_0$ a multiple of $s$, $m = n_0/\nu_0 - 3$, leaving $h = M - n_0$ holes), apply the basis-covariant single-carrier addition channel $\Phi(\rho) = (M - n)^{-1}\sum_j c_j^\dagger \rho c_j$ sequentially $l$ times~\cite{Weerasinghe2016}. In any rotated orbital frame, this fills $l$ of the $h$ empty orbitals uniformly without replacement. Let $P_k$ be the rotation-averaged probability that exactly $k$ holes occupy the compact $p$-tuple $\{0, \dots, p-1\}$ ($P_0 = 0$ because the initial state is a zero mode, while $P_1, \dots, P_p$ depend only on equilibrium correlations through rank $p - 1$). The probability that all $k$ vacancies get filled is $f(k) = \binom{l}{k}/\binom{h}{k}$, yielding the exact variational energy
\begin{equation}
E_p^{\mathrm{trial}} = (pM - p^2 + 1)\sum_{k=1}^{p} P_k\,\frac{\binom{l}{k}}{\binom{h}{k}}.
\label{eq:exact_trial_Pk}
\end{equation}
Its initial slope at $\nu_0$ is $p P_1 / (1 - \nu_0)$: the leading dilute collision occurs when a newly added electron plugs the single remaining vacancy of an almost-complete local $p$-cluster. For the Moore--Read parent ($p = 3$) in the homogeneous plane, $P_1$ reduces directly to the equilibrium pair-channel occupations $u_1, u_3$ (normalized relative-$1$ and relative-$3$ pair rows): $P_1 = \frac{9}{4}u_1 + \frac{3}{4}u_3$ (two occupied orbitals inside $\{0,1,2\}$ form $(0,1)$, $(0,2)$ in channel $1$, or $(1,2)$ splitting $1/4$ and $3/4$ between channels $1$ and $3$).

Because $f(k)$ is discretely convex for $k + 2 \le h$, replacing $f(k)$ by its linear chord joining $k = 1$ to $k = p$ uses only the known mean $\bar{k} = ph/M$ and eliminates all higher-order state dependence. Taking $n_0/M \to \nu_0$ and setting $\alpha = (\nu - \nu_0)/(1 - \nu_0)$ yields the universal $p$-body variational upper envelope
\begin{equation}
\limsup_{M\to\infty}\frac{E_p(\nu)}{M} \;\le\; \frac{p}{p + 1}\bigl[p\alpha + \alpha^p\bigr], \qquad 0 \le \alpha \le 1,
\label{eq:sivupper}
\end{equation}
whose initial slope at $\nu_0$ equals $p^2/2$ [Fig.~\ref{fig:cluster_comp}(b), verified across twelve direct cluster evaluations for $p = 2, 3, 4, 5$]. At $p = 2$, the two endpoints $k = 1, 2$ exhaust the distribution and Eq.~\eqref{eq:sivupper} reproduces the exact iterated pair-addition formula $2\epsilon + \frac{3}{2}\epsilon^2$~\cite{Weerasinghe2016} [Fig.~\ref{fig:cluster_comp}(a)]. A single Krylov variational step in $\{I, H\}$ gauges the remaining variational slack: at $(n, M) = (5, 10)$, it drops the $V_1$ trial energy from $2.26667$ to $2.09962$ against exact diagonalization $1.64056$.

\subsection{Fixed-excess bulk compression versus dilute defects}
\label{sec:bulk_dilute}

Comparing fixed-excess bulk compression against dilute missing-flux sectors sharpens the distinction laid out in Sec.~\ref{sec:intro}. For the spherical $V_1$ pair parent, a recently proved local energy-descent theorem~\cite{UniformStability2026} constructs a dissipative Lindblad flow obeying $\partial_t\langle H\rangle \le -c\langle H\rangle$ and $-\partial_t\langle\hat{N}\rangle \le L_0\langle H\rangle$ with uniform constants $c, L_0 > 0$ at sufficiently large flux $m$. Because divisibility by $\Delta^3$ requires $3(n - 1) \le m$ in every zero-energy sector, combining that local-descent bound with the kernel count enforces linear particle-number coercivity across all three flux residues:
\begin{equation}
E_{n,m} \;\ge\; \frac{c}{L_0}\,\bigl[n - 1 - \lfloor m/3\rfloor\bigr]_+,
\label{eq:sivdescent}
\end{equation}
so a flux deficit $d = 3(n - 1) - m > 0$ costs at least $(c/L_0)\lceil d/3\rceil$. That prior spherical descent mechanism establishes positivity of the linear onset slope $\partial_+ e_2(1/3) > 0$ on growing spheres; proving an analogous uniform linear onset for higher-$p$ short-range parents ($p \ge 3$) or for periodically modulated bands remains an open challenge.

Direct spherical $V_1$ exact diagonalization supplies concrete finite-size calibration [Fig.~\ref{fig:cluster_comp}(a,c)]. At $N = 8$, the exact ground energy per missing flux across $d = 1, 2, 3, 4$ is $0.55939, 0.47852, 0.45640$, and $0.43860\,V_1$; at fixed $N/M = 2/5$, the energy per orbital climbs across $N = 6, 8, 10$ through $0.04059, 0.04785$, and $0.05240\,V_1$, sitting cleanly between our $K = 12$ rational lower bound ($0.03593\,V_1$) and the variational upper envelope ($0.1400\,V_1$). Because changing flux at fixed $N$ entangles area and curvature shifts, probing interactions between two missing-flux quasielectrons requires holding flux fixed ($d = 2$) and varying the angular separation between two attractive point pins: at $N = 5$ with pin strength $-0.12\,V_1$ each, the parent-contact shift varies by $\approx 0.0041\,V_1$ between $60^\circ$ and $180^\circ$ (shrinking more than tenfold at $-0.03\,V_1$), while two repulsive point quasiholes stay strictly at zero parent and pin energy at any distinct centers.

\section{Geometric Robustness of Bulk Compression and Independent Screening}
\label{sec:weighted}

Theorem~\ref{thm:bulk_general} leaned directly on spatial homogeneity: on a uniform plane or rotation-averaged sphere, every orbital carries identical mean occupation $\nu$, locking $\langle n_r\rangle = \nu r$ and $2\langle L_r\rangle = \nu r(r - 1)$ identically. Inside a modulated moir\'e Chern band or a periodic Aharonov--Casher (AC) magnetic field, electrons crowd into high-field pockets inside every unit cell, destroying uniform orbital occupation. Can strong periodic quantum geometry defeat the bulk compression theorem? And if bulk compression endures, must long-distance dielectric screening endure alongside it?

This section delivers our second central theorem and separates those two physical fates cleanly. Section~\ref{sec:weighted_setup} sets up the weighted periodic AC geometry in self-contained form and explains why global $N$-body metric comparisons fail exponentially in particle number. Section~\ref{sec:weighted_thm} derives the $O(j^{3/4})$ local-frame occupation mismatch induced by Gaussian orbital leakage, proves a weighted triangular-frame lemma (Lemma~\ref{lem:weighted_frame}), and establishes Theorem~\ref{thm:weighted_bulk}: every bounded, positive, continuous fixed-period AC weight preserves $e_{p,w}(\nu) > 0$ at arbitrary finite contrast $w_{\max}/w_{\min} < \infty$. Sections~\ref{sec:weighted_screening} and~\ref{sec:weighted_solenoid} then test this theorem directly against finite-radius magnetic solenoid arrays~\cite{Moitra2026}, combining real-space Monte Carlo density maps, inverse dielectric responses up to $N = 100$, and twelve-flux exact diagonalization to show that macroscopic fixed-excess compression thrives even where equilibrium dielectric screening breaks down and the neutral gap collapses.

\subsection{Why periodic geometry demands a local-frame comparison}
\label{sec:weighted_setup}

Let $P$ project onto the reference planar lowest Landau level ($\ell = 1$). Following the unified weight convention of Sec.~\ref{sec:uv_holomorphic}, consider a periodic, strictly positive continuous probability weight $w(\mathbf{r}) = e^{-2\chi(\mathbf{r})}$ defined on a fixed primitive lattice cell and bounded uniformly by
\begin{equation}
0 < w_{\min} \le w(\mathbf{r}) \le w_{\max} < \infty.
\label{eq:w_bounds}
\end{equation}
On $\operatorname{ran} P$, the positive one-body Gram operator $T_w = P w P$ satisfies $w_{\min} I \preceq T_w \preceq w_{\max} I$. Its inverse square root $S_w = T_w^{-1/2}$ generates the isometric embedding $U_w = M_{\sqrt{w}}\,S_w$ mapping reference LLL orbitals $\phi_j$ onto orthonormal physical AC orbitals $\psi_j(\mathbf{r}) = \sqrt{w(\mathbf{r})}(S_w\phi_j)(\mathbf{r})$. We fix the microscopic coupling of the leading $p$-body coincidence jet $W_p^w = (J_p^w)^\dagger J_p^w$ [Eq.~\eqref{eq:jet_rank}] and study any planar many-body state invariant under magnetic translations of the periodic lattice (or cell-averaged to mean electron density $\nu/(2\pi)$). Because $U_w$ is an isometry commuting with periodic magnetic translations, the trace per unit cell---and thus the filling $\nu$---is preserved identically.

Why can we not simply pull an $N$-electron weighted state back to an unweighted LLL state via $\mathcal{M}_{w^{-1/2}}^{\otimes N}$ and invoke Theorem~\ref{thm:bulk_general}? Because the $N$-particle norm factor rescales as $(w_{\max}/w_{\min})^N$, collapsing exponentially to zero as $N \to \infty$! (A complementary contractive particle-loss channel avoids exponential $N$-scaling on spheres, yet loses all lower-bound resolution once contrast exceeds $\nu/\nu_0$; Appendix~\ref{app:local_frame}.) Proving bulk compression at \emph{arbitrary} finite contrast $w_{\max}/w_{\min} < \infty$ requires comparing only the total particle number and angular degree carried by a single local circular observation frame.

\subsection{Subextensive local-frame mismatch and the weighted bulk theorem}
\label{sec:weighted_thm}

\begin{figure*}[tp]
\centering
\includegraphics[width=0.86\textwidth]{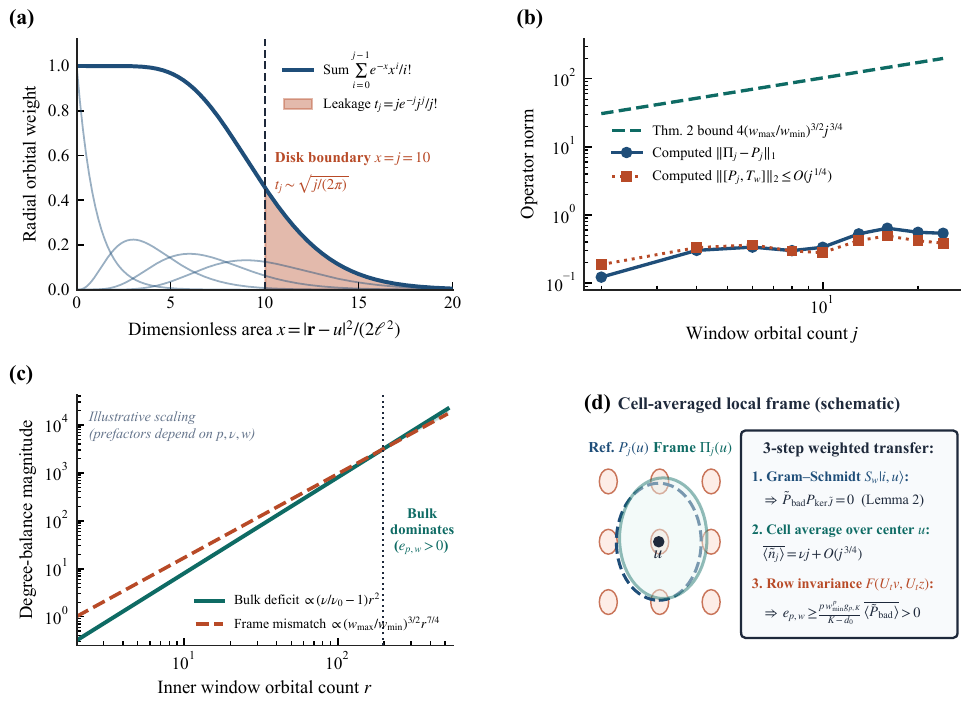}
\caption{Local-frame mechanism proving bulk compression under bounded periodic AC weights (Sec.~\ref{sec:weighted_thm}, Lemma~\ref{lem:weighted_frame}, and Theorem~\ref{thm:weighted_bulk}). (a)~Exact radial Poisson weight of the first $j = 10$ symmetric-gauge orbitals versus dimensionless area $x = |\mathbf{r} - u|^2/(2\ell^2)$: orbital leakage outside the disk rim obeys $t_j = j e^{-j}j^j/j! \sim \sqrt{j/(2\pi)}$ [Eq.~\eqref{eq:disk_leak}]. (b)~Direct numerical audit on a 2D periodic weight confirming $\|[P_j, T_w]\|_2 \le O(j^{1/4})$ and $\|\Pi_j - P_j\|_1$ well below the analytical $4(w_{\max}/w_{\min})^{3/2} j^{3/4}$ upper envelope [Eq.~\eqref{eq:frame_bound}]. (c)~Illustrative scaling competition inside the cell-averaged degree balance [Eq.~\eqref{eq:weighted_X}]: at any fixed excess $\nu > \nu_0$, the $O(r^2)$ bulk capacity deficit overtakes the $O(r^{7/4})$ subextensive local-frame mismatch above a finite window size $r$. (d)~Schematic of the three-step weighted transfer: upper-triangular Gram--Schmidt on $S_w|i,u\rangle$ (Lemma~\ref{lem:weighted_frame}), primitive-cell averaging over $u$, and continuous row translation invariance.}
\label{fig:weighted_mech}
\end{figure*}

Translate the reference projection $Q = P_j(u)$ onto the first $j$ circular symmetric-gauge orbitals to an arbitrary center $u$ in the plane, and define $\Pi_j(u)$ as the orthogonal projection onto the deformed $j$-dimensional local subspace $S_w\operatorname{ran} P_j(u)$. Although $w(\mathbf{r})$ reshuffles individual orbital occupations strongly inside every unit cell, we now show that $\Pi_j(u)$ and $P_j(u)$ differ in trace norm only by a subextensive $O(j^{3/4})$ local-frame mismatch driven by Gaussian orbital leakage across the disk rim [Fig.~\ref{fig:weighted_mech}(a,b)].

Let $\mathbf{1}_j$ denote pointwise multiplication by the indicator function of the disk of area $2\pi j$ centered at $u$. In dimensionless radial area $x = |\mathbf{r} - u|^2/2$, the diagonal kernel of $P_j(u)$ is the truncated Poisson sum $e^{-x}\sum_{i=0}^{j-1} x^i/i!$. Integrating the Gaussian tail outside $x = j$ yields an exact closed form for the Hilbert--Schmidt orbital leakage $t_j$ (Appendix~\ref{app:local_frame}):
\begin{equation}
t_j \equiv \|(1 - \mathbf{1}_j)Q\|_2^2 = \|\mathbf{1}_j(P - Q)\|_2^2 = j e^{-j}\frac{j^j}{j!} \;\le\; \sqrt{j},
\label{eq:disk_leak}
\end{equation}
which scales asymptotically as $\sqrt{j/(2\pi)}$ by Stirling's formula [Fig.~\ref{fig:weighted_mech}(a)]. Because pointwise multiplication by $w(\mathbf{r})$ commutes with $\mathbf{1}_j$, inserting $\mathbf{1}_j + (1 - \mathbf{1}_j) = 1$ splits $(P - Q)wQ = (P - Q)\mathbf{1}_j w Q + (P - Q)w(1 - \mathbf{1}_j)Q$, immediately bounding the off-diagonal block by $\|(P - Q)wQ\|_2 \le 2w_{\max}\sqrt{t_j}$ and the commutator by $\|[Q, T_w]\|_2 = \sqrt{2}\|(P - Q)wQ\|_2 \le 2\sqrt{2}\,w_{\max}\,j^{1/4}$.

Next, carry this commutator through the inverse square root $S_w = T_w^{-1/2}$ via the operator resolvent integral $T_w^{-1/2} = \pi^{-1}\int_0^\infty t^{-1/2}(T_w + t)^{-1}\,dt$:
\begin{equation}
\begin{aligned}
\|[Q, S_w]\|_2 &\le \frac{1}{\pi}\int_0^\infty \frac{t^{-1/2}\,dt}{(w_{\min} + t)^2}\,\|[Q, T_w]\|_2\\
 &= \frac{1}{2 w_{\min}^{3/2}}\|[Q, T_w]\|_2 \;\le\; \frac{\sqrt{2}\,w_{\max}}{w_{\min}^{3/2}}\,j^{1/4}.
\end{aligned}
\label{eq:comm_Sw}
\end{equation}
On $\operatorname{ran} Q$, the isometric basis spanning $\Pi_j$ is $V = S_w Q(Q S_w^2 Q)^{-1/2}$. Because $(Q S_w^2 Q)^{-1/2} \preceq \sqrt{w_{\max}}\,Q$, its leakage outside $Q$ satisfies $\|(1 - Q)V\|_2 \le \sqrt{w_{\max}}\|(1 - Q)S_w Q\|_2$. For two equal-rank projections, $\|\Pi_j - Q\|_2^2 = 2\|(1 - Q)V\|_2^2$, while $\operatorname{rank}(\Pi_j - Q) \le 2j$. Applying Cauchy--Schwarz between the trace norm and Hilbert--Schmidt norm ($\|\Pi_j - Q\|_1 \le \sqrt{2j}\,\|\Pi_j - Q\|_2$) converts $O(j^{1/4})$ leakage into an explicit $O(j^{3/4})$ subextensive local-frame bound valid for \emph{every} one-body density matrix $0 \preceq \gamma \preceq I$ and every center $u$ [Fig.~\ref{fig:weighted_mech}(b)]:
\begin{equation}
\begin{aligned}
\bigl|\mathrm{Tr}\,\gamma\bigl(\Pi_j(u) - P_j(u)\bigr)\bigr| &\;\le\; \|\Pi_j(u) - P_j(u)\|_1\\
 &\;\le\; 4\left(\frac{w_{\max}}{w_{\min}}\right)^{3/2} j^{3/4} \;\equiv\; h_j.
\end{aligned}
\label{eq:frame_bound}
\end{equation}
Read Eq.~\eqref{eq:frame_bound} physically: even though the actual Gaussian orbital leakage scales as $t_j = O(j^{1/2})$, converting the $O(j^{1/4})$ Hilbert--Schmidt frame commutator into a trace-norm bound across $2j$ rank directions yields an explicit $O(j^{3/4})$ subextensive local-frame mismatch---strictly slower than the $O(j)$ area of the disk!

To transfer Lemma~\ref{lem:spectator} into the weighted frame without losing the FJMM degree floor, we orthonormalize the local basis in strictly ascending order:

\begin{lemma}[Weighted triangular-frame lemma]
\label{lem:weighted_frame}
Fix a window center $u$ and cutoff $K > \binom{r}{2}$. Apply Gram--Schmidt orthonormalization in ascending orbital order $i = 0, 1, \dots, K-1$ to the pulled-back vectors $\{S_w|i, u\rangle\}_{i=0}^{K-1}$, defining orthonormal weighted local orbitals $|\tilde{i}, u\rangle$ with creation/annihilation operators $\tilde{c}_i^\dagger, \tilde{c}_i$ such that $\operatorname{span}\{|\tilde{0},u\rangle, \dots, |\tilde{j}-1,u\rangle\} = \operatorname{ran}\Pi_j(u)$ for every $1 \le j \le K$. Let $\tilde{B}_t$ be the pulled-back complete collision row ($d_0 \le t < K$) and $\tilde{J}_{p,K} = \sum_{t=d_0}^{K-1} \tilde{B}_t^\dagger \tilde{B}_t$. Defining the weighted inner occupation $\tilde{n}_r = \sum_{i=0}^{r-1}\tilde{c}_i^\dagger\tilde{c}_i$, weighted inner degree $\tilde{L}_r = \sum_{i=0}^{r-1} i\,\tilde{c}_i^\dagger\tilde{c}_i$, and forbidden inner projector $\tilde{P}_{\mathrm{bad}} = \mathbf{1}[\tilde{L}_r < D_s(\tilde{n}_r)]$, we have identically
\begin{equation}
\tilde{P}_{\mathrm{bad}}\,P_{\ker\tilde{J}_{p,K}} = 0, \qquad \tilde{J}_{p,K} \;\succeq\; g_{p,K}\,\tilde{P}_{\mathrm{bad}},
\label{eq:weighted_frame_lemma}
\end{equation}
with a uniform center-independent positive spectral floor
\begin{equation}
g_{p,K} = w_{\max}^{-p}\left(\frac{w_{\min}}{w_{\max}}\right)^{K - p}\lambda_{p,K} > 0.
\label{eq:g_pK}
\end{equation}
\end{lemma}

\begin{proof}
Because Gram--Schmidt proceeds in ascending order, the $K\times K$ matrix relating the pulled-back vectors $S_w|i,u\rangle$ to the orthonormal basis $|\tilde{k},u\rangle$ is upper triangular with strictly positive diagonal: $S_w|i, u\rangle = \sum_{k=0}^i R_{ki}|\tilde{k}, u\rangle$. Pulling each annihilation operator back through $S_w$ therefore yields the lower-triangular dual relation $\tilde{B}_t = \Gamma(R^\dagger)^{-1} B_t \Gamma(R^\dagger)$ on the $2^K$-dimensional local Fock space, where $\Gamma(R^\dagger)$ acts as the $n$-fold exterior power $\bigwedge^n R^\dagger$ on the $n$-particle sector. Consequently, every $|\tilde{\psi}\rangle \in \ker\tilde{J}_{p,K}$ is the image $|\tilde{\psi}\rangle = \Gamma(R^\dagger)^{-1}|\psi\rangle$ of an unweighted zero state $|\psi\rangle \in \ker J_{p,K}$.

Now inspect how $(R^\dagger)^{-1}$ acts on single-particle indices. Because $R^\dagger$ is lower triangular, its inverse $(R^\dagger)^{-1}$ is also lower triangular: it maps each orbital index $k$ exclusively onto a linear combination of indices $j \ge k$! Applying $\bigwedge^n (R^\dagger)^{-1}$ to any $n$-particle determinant $|k_1 < \dots < k_n\rangle$ in $|\psi\rangle$ therefore generates only determinants $|j_1 < \dots < j_n\rangle$ whose sorted indices dominate term by term ($j_a \ge k_a$ for every $a$). In particular, if $j_1 < \dots < j_{n_r} < r$ occupy the inner $r$ orbitals, then $k_1 < \dots < k_{n_r}$ must also lie strictly inside $\{0, \dots, r-1\}$, with inner degree obeying
\begin{equation}
\tilde{L}_r(J) = \sum_{a=1}^{n_r} j_a \;\ge\; \sum_{a=1}^{n_r} k_a \;\ge\; D_s(n_r),
\label{eq:triangular_dom}
\end{equation}
where the second inequality holds because $|\psi\rangle \in \ker J_{p,K}$ carries zero amplitude on every forbidden inner outcome by Lemma~\ref{lem:spectator}! Thus every determinant in $\ker\tilde{J}_{p,K}$ obeys $\tilde{L}_r \ge D_s(\tilde{n}_r)$, proving $\tilde{P}_{\mathrm{bad}} P_{\ker\tilde{J}_{p,K}} = 0$. Finally, polar decomposition of the $K$ pulled-back columns gives positive part $A$ with singular values inside $[w_{\max}^{-1/2}, w_{\min}^{-1/2}]$; factoring the $n$-electron deformed stack up to unitaries as $(I\otimes(\bigwedge^{n-p} A)^{-1})B_n(\bigwedge^n A)$ bounds its least nonzero singular value from below by $g_{p,K}$ in Eq.~\eqref{eq:g_pK} (Appendix~\ref{app:local_frame}).
\end{proof}

Combining Eq.~\eqref{eq:frame_bound} with Lemma~\ref{lem:weighted_frame} completes the weighted bulk compression theorem [Fig.~\ref{fig:weighted_mech}(c,d)].

\begin{theorem}[Bulk compression under bounded periodic quantum geometry]
\label{thm:weighted_bulk}
Let $w(\mathbf{r})$ be any continuous, strictly positive, periodic probability weight on a fixed primitive cell obeying $0 < w_{\min} \le w(\mathbf{r}) \le w_{\max} < \infty$. For every fixed minimal fermionic $p$-body short-range contact parent ($p \ge 2$, fixed microscopic jet coefficient) and every fixed excess filling $\nu > \nu_0 = (p-1)/(p+1)$, any cell-translation-invariant planar state (or periodic cell average) carries a strictly positive bulk energy per flux quantum:
\begin{equation}
e_{p,w}(\nu) \;\ge\; \frac{p\,w_{\min}^p\,g_{p,K}}{K - d_0}\,\overline{\langle\tilde{P}_{\mathrm{bad}}\rangle} \;>\; 0,
\label{eq:weighted_bulk}
\end{equation}
with $g_{p,K}$ given by Eq.~\eqref{eq:g_pK} for sufficiently large fixed $r$ and $K > \binom{r}{2}$.
\end{theorem}

\begin{proof}
Average the local-frame observables over window centers $u$ across one primitive lattice cell (denoted by an overbar). Because integrating the translated rank-$j$ reference projection $P_j(u)$ over one cell resolves the identity identically, we have $\overline{\langle d\Gamma(P_j(u))\rangle} = \nu j$ even when the microscopic density varies sharply across the cell. By Eq.~\eqref{eq:frame_bound} and the nested span property $\operatorname{ran}\Pi_j(u) = \operatorname{span}\{|\tilde{0},u\rangle,\dots,|\tilde{j}-1,u\rangle\}$, the cell-averaged weighted occupation $m_j \equiv \overline{\langle\tilde{n}_j(u)\rangle}$ satisfies $|m_j - \nu j| \le h_j = O(j^{3/4})$ for every $1 \le j \le r$.

Now rewrite the weighted inner degree by summation by parts,
\begin{equation}
\tilde{L}_r(u) = (r - 1)\tilde{n}_r(u) - \sum_{j=1}^{r-1} \tilde{n}_j(u),
\label{eq:sum_by_parts}
\end{equation}
so its cell average deviates from the uniform value $\frac{1}{2}\nu r(r-1)$ by at most $(r - 1)h_r + \sum_{j=1}^{r-1} h_j = O(r^{7/4})$. Applying Jensen's inequality jointly over the cell coordinate $u$ and the quantum expectation inside $\tilde{X}(u) = 2\tilde{L}_r(u) - \tilde{n}_r(u)^2/\nu_0 + 3\tilde{n}_r(u)$ yields
\begin{equation}
-\overline{\langle\tilde{X}\rangle} \;\ge\; \nu\bigl(\nu/\nu_0 - 1\bigr)r^2 - O_{p,\,w_{\max}/w_{\min}}\bigl(r^{7/4} + r\bigr).
\label{eq:weighted_X}
\end{equation}
At any fixed excess $\nu > \nu_0$, the $O(r^2)$ bulk capacity deficit overtakes the $O(r^{7/4})$ subextensive local-frame mismatch once $r$ is chosen large enough [Fig.~\ref{fig:weighted_mech}(c)]. Fixing such an $r$ and $K > \binom{r}{2}$, the Pauli operator bound Eq.~\eqref{eq:Pbad_X} (which applies identically to $\tilde{X}(u)$ and $\tilde{P}_{\mathrm{bad}}(u)$) guarantees $\overline{\langle\tilde{P}_{\mathrm{bad}}\rangle} > 0$.

Finally, convert $\overline{\langle\tilde{P}_{\mathrm{bad}}\rangle}$ into physical energy. Cell-averaging the pulled-back polarized product $F(v, z)$ of two translated charge-$p$ center-of-mass oscillator rows shifts the integration cell under any continuous displacement $t$, leaving $F(U_t v, U_t z) = F(v, z)$ strictly invariant even in a strongly nonuniform state; differentiating the displacement generators acting solely on the smooth LLL vectors $U_t v$ equates all consecutive diagonal center-of-mass row expectations (Appendix~\ref{app:local_frame}), and the charge-$p$ coherent-state resolution supplies $p$ modes per electron flux quantum. Because the physical coincidence jet Eq.~\eqref{eq:jet_rank} carries pointwise factor $w(\mathbf{r})^p \ge w_{\min}^p$, combining Lemma~\ref{lem:weighted_frame} with $\overline{\langle\tilde{P}_{\mathrm{bad}}\rangle} > 0$ yields Eq.~\eqref{eq:weighted_bulk}.
\end{proof}

Notice two subtle points about regularity and physical scope. First, the local-frame bound Eq.~\eqref{eq:frame_bound}, Lemma~\ref{lem:weighted_frame}, and the continuous translation-invariance identity differentiate only the reference LLL orbitals $U_t v$, never $w(\mathbf{r})$ itself; only boundedness $0 < w_{\min} \le w(\mathbf{r}) \le w_{\max} < \infty$ enters those steps, while pointwise continuity of $w(\mathbf{r}) > 0$ suffices to define the coincidence jet $M_{w^{p/2}}$ cleanly. In particular, uniform-field magnetic solenoid disks (whose magnetic field $\delta B \in L^\infty$ has a jump discontinuity at the disk boundary) generate potentials $\chi(\mathbf{r})$ with $\nabla^2\chi \propto \delta B$, which by elliptic regularity are automatically $C^1$---and their Fourier-truncated realizations are $C^\infty$---placing every finite-radius solenoid array squarely inside Theorem~\ref{thm:weighted_bulk}! Second, uniform contrast bounds on a fixed physical period are essential: the guaranteed constant $g_{p,K}$ degrades if $w_{\max}/w_{\min}$ diverges, and a singular point-solenoid limit violates Eq.~\eqref{eq:w_bounds}.

\subsection{Screening as an independent long-distance property}
\label{sec:weighted_screening}

Theorem~\ref{thm:weighted_bulk} shows that bounded periodic AC geometry cannot destroy macroscopic fixed-excess compression: local holomorphic wave-function zeros enforce $e_{p,w}(\nu) > 0$ at every finite contrast $w_{\max}/w_{\min} < \infty$. Does preserving those same local zeros also guarantee perfect long-distance screening of an inserted fractional charge?

A recent plasma-mapping analysis by Moitra and Sodemann Villadiego~\cite{Moitra2026}---building on classical two-dimensional one-component plasma (2D OCP) studies~\cite{Stillinger1968,Caillol1982} and periodic-field plasma transitions~\cite{Clerouin1987,Alastuey1988,Choquard1989}---reveals a clear negative answer. On a triangular array of magnetic flux disks hosting three flux quanta per primitive cell at $\nu = 1/3$, squeezing the disk radius $\sigma/b$ concentrates the AC probability weight $w(\mathbf{r})$ sharply onto the flux tubes and drives the equilibrium Laughlin plasma into a dielectric regime characterized by incomplete screening and algebraic correlations. Yet every finite-radius solenoid disk profile has strictly positive continuous periodic weight and therefore obeys Theorem~\ref{thm:weighted_bulk}! Putting that prior plasma mechanism alongside Theorem~\ref{thm:weighted_bulk} establishes one of our central physical conclusions: \emph{local wave-function zeros enforce a macroscopic bulk compression cost even when the equilibrium fluid loses long-distance screening.}

To observe this decoupling directly in real space and momentum space at fixed physical period, we simulate regular $l \times l$ primitive-cell arrays at equilibrium ($N = l^2$, $M = 3N$, total area $A = 2\pi M$, primitive area $6\pi$ containing three flux quanta). Our triangular solenoid family places uniform-field disks of radius $\sigma/b = 0.48$ (wide) or $\sigma/b = 0.18$ (narrow) in each primitive cell (lattice constant $b$, mean field $1$, solving Poisson's equation for the nonzero Fourier harmonics $4J_1(|\mathbf{G}|\sigma)/(|\mathbf{G}|^3\sigma)$ of $\log w$). Alongside these solenoids we test a strongly modulated square weight $\log w = 2a(\cos Gx + \cos Gy)$ ($a = 3$), a uniform control, and a growing-period control. (A smooth one-flux moir\'e band need not enter the same dielectric regime.)

We sample physical electron positions directly from the squared torus Jastrow wave function (integrating the unnormalized center-of-mass theta factor over both boundary twists to form the neutral periodic plasma mixture; Appendix~\ref{app:charge_sampling}). Writing $\rho_{\mathbf{q}} = \sum_{j=1}^N e^{-i\mathbf{q}\cdot\mathbf{r}_j}$ for the physical electron density Fourier sum and $C_{\mathbf{G}\mathbf{G}'}(\mathbf{q}) = A^{-1}\langle\delta\rho_{\mathbf{q}+\mathbf{G}}^*\delta\rho_{\mathbf{q}+\mathbf{G}'}\rangle$ for the connected physical density covariance, the leading cell-averaged inverse dielectric response at finite wavevector is~\cite{Moitra2026}
\begin{equation}
d(\mathbf{q}) = 1 - \frac{12\pi C_{00}(\mathbf{q})}{|\mathbf{q}|^2}.
\label{eq:inv_dielectric}
\end{equation}
Perfect Stillinger--Lovett screening~\cite{Stillinger1968} sends $d(\mathbf{q} \to 0) \to 0$, whereas incomplete dielectric screening holds $d(\mathbf{q}) > 0$. Retaining the full physical electron position density here (before subtracting the single-particle interband cyclotron term discussed later in Sec.~\ref{sec:fluid_quantum}) is essential; substituting a projected guiding-center structure factor would drop the $O(q^2)$ cyclotron piece required in Eq.~\eqref{eq:inv_dielectric}.

\subsection{Bulk compression survives the collapse of equilibrium screening}
\label{sec:weighted_solenoid}

\begin{figure*}[tp]
\centering
\includegraphics[width=0.88\textwidth]{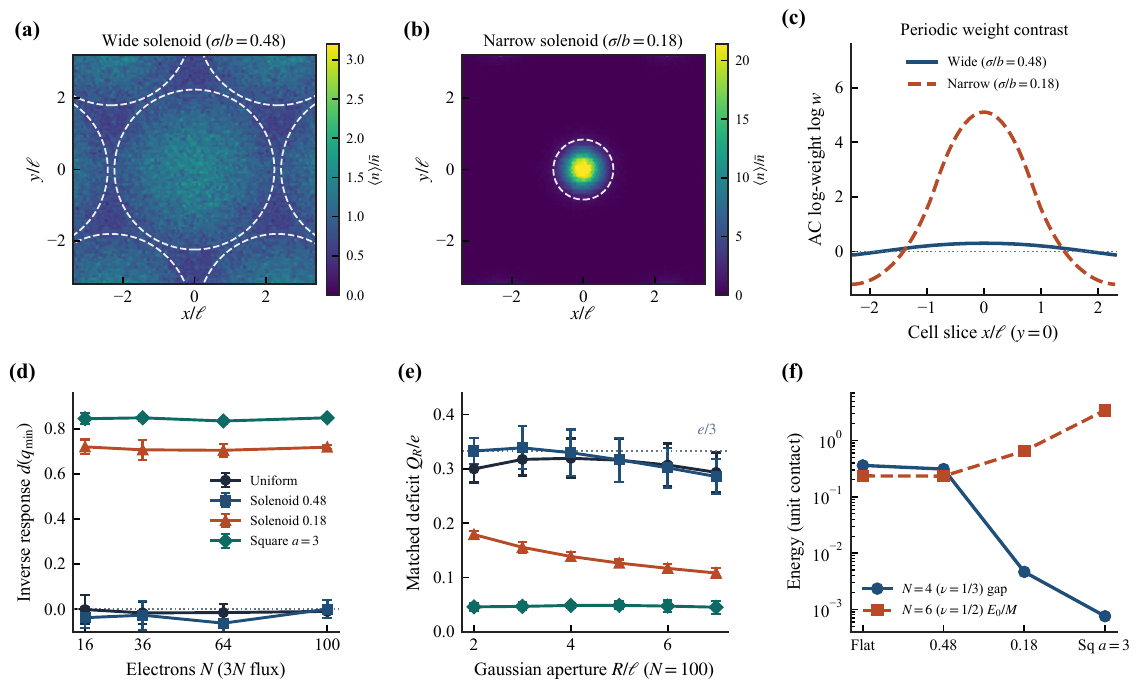}
\caption{Real-space localization and decoupling of equilibrium screening from bulk compression across periodic solenoid lattices (Secs.~\ref{sec:weighted_screening}--\ref{sec:weighted_solenoid}). (a,b)~Monte Carlo physical electron density $\langle n(\mathbf{r})\rangle/\bar{n}$ at $N = 100$ ($300$ flux quanta, three fluxes per primitive cell) for wide ($\sigma/b = 0.48$) versus narrow ($\sigma/b = 0.18$) triangular solenoid disks (dashed white circles mark the uniform-field flux tubes): narrowing the flux tube pins electrons into dense droplets ($\langle n\rangle/\bar{n} > 20$) centered directly on each solenoid. (c)~Cell slice ($y = 0$) of the AC log-weight $\log w(x, 0)$ contrasting gentle modulation at $\sigma/b = 0.48$ against steep localization at $\sigma/b = 0.18$. (d)~Physical inverse dielectric response $d(q_{\min})$ [Eq.~\eqref{eq:inv_dielectric}] across $N = 16\text{--}100$: wide solenoids match the uniform liquid ($d \approx 0$), whereas narrow solenoids ($0.719\pm 0.009$) and the square $a=3$ weight ($0.850\pm 0.008$) remain strongly dielectric. (e)~Equal-number Gaussian-aperture quasihole charge deficit $Q_R/e$ at $N = 100$ (dotted line marks $e/3$): wide solenoids screen to $0.317\pm 0.040\,e$ at $R = 5\ell$, dropping to $0.127\pm 0.007\,e$ (narrow) and $0.049\pm 0.007\,e$ (square $a=3$). Error bars in (d,e) are approximate pointwise 95\% half-widths across independent chains. (f)~Exact diagonalization on the same twelve-flux torus ($M = 12$, zero twist, unit physical contact): narrowing solenoids collapses the $N = 4$ ($\nu = 1/3$) neutral gap ($0.31085 \to 0.00463$; square $0.00076$) while driving the $N = 6$ ($\nu = 1/2$) bulk compression energy per flux steeply upward ($0.23292 \to 0.65133$; square $3.44456$).}
\label{fig:geom_screen}
\end{figure*}

Direct Monte Carlo sampling up to $N = 100$ together with exact diagonalization on the same periodic family puts the physical separation in plain view [Fig.~\ref{fig:geom_screen}].

Panels~\ref{fig:geom_screen}(a--c) display the real-space mechanism directly. In the wide-solenoid array ($\sigma/b = 0.48$), $\log w$ varies gently across the primitive cell and the Monte Carlo electron density $\langle n(\mathbf{r})\rangle/\bar{n}$ remains nearly liquidlike across overlapping flux disks. Squeezing the disk radius to $\sigma/b = 0.18$ steepens $\log w$ by more than six orders of magnitude in peak-to-valley ratio of $w$, pulling electrons into tight circular droplets ($\langle n\rangle/\bar{n} > 20$) centered directly inside each solenoid tube.

Across $N = 16, 36, 64, 100$, the narrow solenoids maintain a large, stable inverse dielectric response: $d(q_{\min}) = 0.721, 0.708, 0.705$, and $0.719$ [Fig.~\ref{fig:geom_screen}(d)]. At $N = 100$ (quoting approximate pointwise $95\%$ half-widths across independent chains), wide solenoids restore full screening ($d(q_{\min}) = 0.001 \pm 0.039$, matching the uniform liquid $-0.010 \pm 0.028$), whereas narrow solenoids remain locked at $0.719 \pm 0.009$ and the $a = 3$ square profile climbs to $0.850 \pm 0.008$.

Inserting a single quasihole zero at a lattice center (adding one uniform flux quantum at fixed area and lattice period) provides an independent real-space check [Fig.~\ref{fig:geom_screen}(e)]. Measuring the excess deficit inside a smooth Gaussian aperture $\exp[-r^2/(2R^2)]$ at $R = 5\ell$ ($N = 100$) relative to the symmetry-averaged equal-number background gives $0.317 \pm 0.040\,e$ for wide solenoids (consistent with $e/3$), plunging to $0.127 \pm 0.007\,e$ for narrow solenoids and $0.049 \pm 0.007\,e$ for the $a = 3$ square. (Evaluating $3\times 3$ to $7\times 7$ reciprocal sideband covariance blocks confirms tight intra-cell localization---sidebands capture $70\text{--}73\%$ of head variance in narrow solenoids and $97\%$ in the square versus $\approx 0\%$ in wide solenoids, while independent-position controls yield $97.2\%, 3.5\%$, and $>99.9\%$, confirming that $d(q_{\min})$ and the inserted-zero deficit supply the genuine many-body diagnostics.) Keep the finite-size scope explicit: finite-torus measurements at finite $q_{\min}$ and $R = 5\ell$ do not by themselves equate to the infinite-system plasma limit $Q_\infty/e = (1 - d_0)/3$ derived in Ref.~\cite{Moitra2026}, nor do they fit an asymptotic power-law exponent.

Exact diagonalization on a twelve-flux torus ($M = 12$, zero twist) at fixed unit physical contact strength completes the energetic contrast [Fig.~\ref{fig:geom_screen}(f)]. Every smooth positive weight preserves the exact threefold Laughlin zero manifold at $N = 4$ ($\nu = 1/3$). Narrowing the solenoids from $\sigma/b = 0.48$ to $0.18$, however, drives the four-electron neutral gap down by nearly two orders of magnitude, from $0.31085$ to $0.00463$ (and $0.00076$ on the $a = 3$ square), while simultaneously pushing the six-electron ($\nu = 1/2$) compression energy \emph{per flux} upward from $0.23292$ to $0.65133$ (and $3.44456$ on the square)! Independent fixed-period square-cell controls ($M = 48, 108, 192$, three fluxes per cell) reproduce the same split under separate boundary ensembles: at $M = 192$, a positive fixed-period Gaussian field gives $2S_{\mathrm{phys}}/(q\ell)^2 = 0.14543 \pm 0.00967$ (strong dielectric suppression, compared against $1.01238 \pm 0.04532$ for a growing-wavelength cosine control at $a = 2$), while on $M = 12$ ramping cosine amplitude $a = 0 \to 4$ crushes the $N = 4$ neutral gap ($0.36097 \to 0.00198$) even as $N = 5$ compression energy rises ($1.21851 \to 4.40250$).

Theorem~\ref{thm:weighted_bulk} and Fig.~\ref{fig:geom_screen} together establish our central structural separation: \emph{short-range holomorphic avoidance guarantees macroscopic bulk compression across arbitrary bounded periodic geometries, whereas equilibrium dielectric screening and neutral isolation respond independently to long-range correlations.} With the bulk compression mechanism firmly established, we next examine how an equilibrium fluid of correlation holes responds to realistic real-space fields and momentum-space bare band dispersion at fixed fractional filling.

\section{Equilibrium and Elasticity of the Correlated Fluid}
\label{sec:static_fluid}

While Secs.~\ref{sec:bulk} and~\ref{sec:weighted} focused on what happens when electron density is pushed above $\nu_0$, real moir\'e bands also stress the equilibrium liquid \emph{at} fixed fractional filling. Two static perturbations act concurrently on the correlation-hole fluid: spatially varying real-space magnetic fields reshape real-space charge density, $\delta B(\mathbf{r}) \to \delta n(\mathbf{r})$, while bare single-particle band dispersion $\varepsilon(\mathbf{k})$ tilts momentum-space occupations against interaction-induced potentials, $\delta\varepsilon(\mathbf{k}) \to \delta n(\mathbf{k})$ [Table~\ref{tab:static_channels} and Fig.~\ref{fig:eq_screen}(a)]. Both responses draw on the same short-range correlation hole, yet each operates through its own microscopic mechanism.

This section establishes four concrete equilibrium mechanisms linking real-space geometry, quantum-consistent static correlations, and momentum-space elasticity. Section~\ref{sec:fluid_screening} uses Laughlin's plasma mapping to derive weak-field geometric overscreening at $m_L = 3$ alongside a parameter-free nonlinear density-functional closure. Projecting classical screening back into an inhomogeneous Chern band breaks covariance positivity at strong modulation; Sec.~\ref{sec:fluid_quantum} proves that uniting pair avoidance and particle--hole positivity inside a common two-body fermionic cone restores nonperturbative positivity (Theorem~\ref{thm:PSD}) and reproduces static density-moment ratios in nonideal $2.4^\circ$ twisted $\mathrm{MoTe}_2$. Turning to momentum space, Secs.~\ref{sec:fluid_dispersion} and~\ref{sec:fluid_elasticity} unify first-order force balance and second-order restoring elasticity inside one tilted-energy picture: exact particle--hole covariance explains how correlation holes shield out spurious short-range Wick forces by $21.4\times$ and why optimal bare dispersion splits sharply between $\nu = 1/3$ and $2/3$, while variational tilting links short-range repulsion to correlation-hole stiffness $K_{\mathrm{hole}}$, accounting for a $3.90\times$ hardening that widens the neutral stability dome in lockstep.

\begin{table}[htbp]
\centering
\caption{Comparison of the two static equilibrium response channels acting on a fractional fluid at fixed filling $\nu = 1/3$ (Secs.~\ref{sec:fluid_screening}--\ref{sec:fluid_elasticity}).}
\label{tab:static_channels}
\footnotesize
\setlength{\tabcolsep}{2.6pt}
\begin{ruledtabular}
\renewcommand{\arraystretch}{1.16}
\begin{tabular}{p{0.23\columnwidth}p{0.35\columnwidth}p{0.35\columnwidth}}
\textbf{Attribute} & \textbf{Real-space screening} & \textbf{Momentum-space balance} \\
\colrule
\RaggedRight External drive & \RaggedRight Effective field $\delta B(\mathbf{r}) = \nabla^2\chi(\mathbf{r})$ & \RaggedRight Bare dispersion $h = u D_b$ in $\mathbf{k}$-space \\
\RaggedRight Linear observable & \RaggedRight Density $\delta n(\mathbf{r})$ via $R_{\mathrm{geom}}(q)$ & \RaggedRight Occupation tilt $\delta n(\mathbf{k})$ via $v_{\mathcal{C}}, K_{\mathrm{hole}}$ \\
\RaggedRight Key physics & \RaggedRight Overscreening ($m_L > 2$); quantum PSD via $G - \mu\mu^\dagger \succeq 0$ & \RaggedRight Self-shielded $v_{\mathcal{C}}$; PH split $v_h = K_{\mathrm{PH}}^T - v_e^T$; stiffness $K_{\mathrm{hole}}$ \\
\end{tabular}
\end{ruledtabular}
\end{table}

\subsection{Weak-field geometric overscreening and nonlinear closure}
\label{sec:fluid_screening}

For an ideal AC-Laughlin state $\Psi_w \propto \prod_i \sqrt{w(\mathbf{r}_i)}\,\Psi_L$ with probability weight $w(\mathbf{r}) = e^{-2\chi(\mathbf{r})}$, the squared modulus $|\Psi_w|^2$ maps identically onto a classical two-dimensional one-component plasma (2D OCP) at plasma parameter $\Gamma = 2m_L$ ($m_L = 3$ at $\nu = 1/3$) sitting in an external potential $V_{\mathrm{ext}}(\mathbf{r}) = 2\chi(\mathbf{r})$~\cite{Laughlin1983,Girvin1984,Girvin1986}. Here $\nabla^2\chi(\mathbf{r}) = \delta B(\mathbf{r})$ defines the real-space effective magnetic field modulation (around mean field $B_0 = \ell^{-2}$), a real-space quantity related to---yet distinct from---the momentum-space Bloch Berry curvature $\Omega(\mathbf{k})$.

At uniform density $n_0 = \nu/(2\pi\ell^2)$ ($\nu = 1/m_L$), the Stillinger--Lovett perfect-screening sum rule at $O(q^2)$~\cite{Stillinger1968} and the fourth-moment (Hall-viscosity) sum rule at $O(q^4)$ fix the small-wavevector expansion of the uniform plasma structure factor~\cite{Girvin1986,Haldane2011}:
\begin{equation}
S_0(q) = \frac{(q\ell)^2}{2} + \frac{m_L - 2}{8}(q\ell)^4 + O\bigl((q\ell)^6\bigr).
\label{eq:S0_smallq}
\end{equation}
In linear response, $\delta n_{\mathbf{q}} = -n_0 S_0(q)\,\delta V_{\mathrm{ext}}(\mathbf{q}) = -2n_0 S_0(q)\chi_{\mathbf{q}}$. Substituting Poisson's relation $-q^2\chi_{\mathbf{q}} = \delta B_{\mathbf{q}}$ yields the weak-field geometric screening susceptibility directly:
\begin{equation}
\begin{aligned}
R_{\mathrm{geom}}(q) \equiv \frac{\delta n_{\mathbf{q}}}{\delta B_{\mathbf{q}}}
 &= \frac{\nu}{2\pi}\,\frac{2S_0(q)}{(q\ell)^2}\\
 &= \frac{\nu}{2\pi}\left[1 + \frac{m_L - 2}{4}(q\ell)^2 + O\bigl((q\ell)^4\bigr)\right].
\end{aligned}
\label{eq:overscreening_linear}
\end{equation}
The sign of $m_L - 2$ separates three linear regimes. An integer quantum Hall state ($m_L = 1$) underscreens finite-wavelength field modulations, while a bosonic $\nu = 1/2$ state ($m_L = 2$) sits at the marginal $O(q^2)$ boundary. The fermionic $\nu = 1/3$ Laughlin liquid ($m_L = 3$) actively \emph{overscreens} weak field peaks, accumulating slightly more density in high-field regions than local Landau degeneracy $\nu B(\mathbf{r})/(2\pi)$ alone would supply.

To reach strongly modulated stripes ($F_\Omega \sim O(1)$) where linear response breaks down, we apply a Ramakrishnan--Yussouff density-functional closure~\cite{Ramakrishnan1979} to the 2D OCP. Putting $p(\mathbf{r}) = n(\mathbf{r})/n_0$, $\delta p = p - 1$, and introducing the Ornstein--Zernike direct correlation function $n_0 c_0(\mathbf{q}) = 1 - S_0(\mathbf{q})^{-1}$ from the four-term Girvin--MacDonald--Platzman (GMP4) structure factor~\cite{Girvin1984,Girvin1986}, minimizing the dimensionless free energy $\mathcal{F}[p]/n_0 = \int d^2r\,[p\ln p - p + 1 + 2\chi p] - \frac{n_0}{2}\int d^2r\,d^2r'\,\delta p(\mathbf{r}) c_0(\mathbf{r}-\mathbf{r}')\delta p(\mathbf{r}')$ at fixed electron count produces the parameter-free nonlinear screening equation
\begin{equation}
p(\mathbf{r}) = \frac{\exp\!\bigl[-2\chi(\mathbf{r}) + n_0 (c_0 * \delta p)(\mathbf{r})\bigr]}{\bigl\langle\exp\!\bigl[-2\chi + n_0 (c_0 * \delta p)\bigr]\bigr\rangle_{\mathrm{cell}}},
\label{eq:M1_screening}
\end{equation}
whose Hessian $n_0^{-1}\delta^2\mathcal{F}/(\delta p(\mathbf{r})\delta p(\mathbf{r}')) = p(\mathbf{r})^{-1}\delta(\mathbf{r}-\mathbf{r}') - n_0 c_0(\mathbf{r}-\mathbf{r}')$ on zero-mean fluctuations governs classical linear density response (Appendix~\ref{app:rdm}). Across strongly modulated AC stripes ($F_\Omega > 1$), Eq.~\eqref{eq:M1_screening} reproduces the leading real-space density harmonic to better than $1\%$ against ED (Table~\ref{tab:benchmarks}). Keep in mind that this weak-to-moderate screening closure assumes the fluid phase of the plasma, cleanly distinct from the narrow-solenoid dielectric transition analyzed in Sec.~\ref{sec:weighted_solenoid}.

\subsection{Quantum-consistent static correlations and covariance positivity}
\label{sec:fluid_quantum}

\begin{figure*}[tp]
\centering
\includegraphics[width=0.92\textwidth]{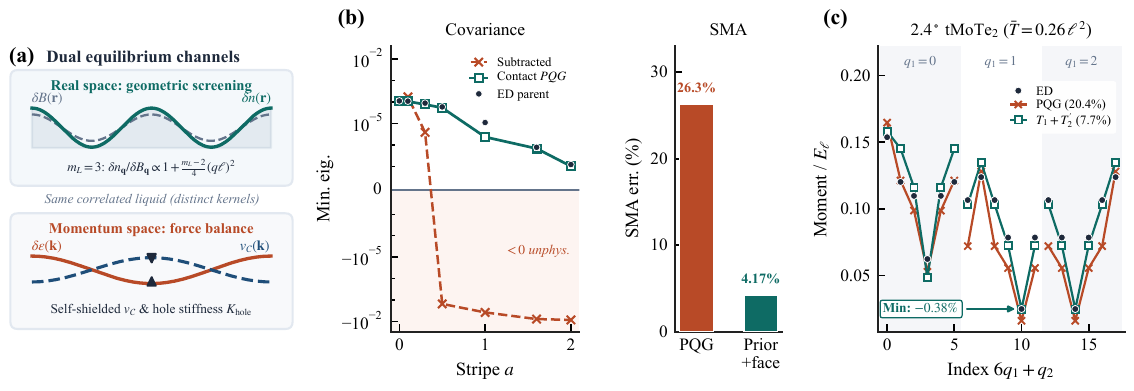}
\caption{Equilibrium static response channels and two-body quantum consistency (Secs.~\ref{sec:fluid_screening}--\ref{sec:fluid_quantum}). (a)~Schematic contrasting real-space geometric screening ($\delta B(\mathbf{r})\to\delta n(\mathbf{r})$, overscreened at $m_L=3$) against momentum-space dispersion balance ($\delta\varepsilon(\mathbf{k})\to\delta n(\mathbf{k})$, anchored by self-shielded $v_{\mathcal{C}}$ and stiffened by $K_{\mathrm{hole}}$). (b)~Left: on strongly modulated AC stripes ($N = 6, M = 18$), naive interband subtraction of the classical GMP4 closure violates quantum positivity (smallest covariance eigenvalue drops to $-0.007772$ at $a = 1.6$), whereas projecting onto the contact-null $PQG$ face restores strict positivity ($+6.83\times 10^{-7}$ vs.\ ED $+7.79\times 10^{-7}$). Right: pairing the plasma prior with the contact face reduces the uniform 12-momentum median SMA error from $26.3\%$ to $4.17\%$. (c)~On realistic nonideal $2.4^\circ$ twisted $\mathrm{MoTe}_2$ ($3\times 6$ cell, $\bar{T} = 0.257\,\ell^2$), adding $T_1 + T_2'$ lowers the 18-momentum mean relative error of the generalized SMA density-moment ratio from $20.4\%$ ($PQG$) to $7.7\%$ and matches its global minimum within $-0.38\%$ (vs.\ $-35.1\%$ for $PQG$).}
\label{fig:eq_screen}
\end{figure*}

Converting classical real-space density correlations $S_{\mathrm{pos}}(\mathbf{Q}, \mathbf{Q}')$ back into projected guiding-center fluctuations inside a single Chern band requires subtracting the exact single-particle interband piece:
\begin{equation}
\begin{aligned}
S_{\mathrm{proj}}(\mathbf{Q},\mathbf{Q}') &= S_{\mathrm{pos}}(\mathbf{Q},\mathbf{Q}')\\
 &\quad - \frac{1}{N}\mathrm{Tr}\!\left[\gamma\bigl(F_{\mathbf{Q}'-\mathbf{Q}} - F_{\mathbf{Q}}^\dagger F_{\mathbf{Q}'}\bigr)\right].
\end{aligned}
\label{eq:interband_sub}
\end{equation}
In a uniform LLL, the subtracted term equals $1 - e^{-(q\ell)^2/2}$, canceling the $O(q^2)$ cyclotron piece of Eq.~\eqref{eq:S0_smallq} to expose the quartic guiding-center law $S_{\mathrm{proj}}(q) = \frac{m_L-1}{8}(q\ell)^4 + O((q\ell)^6)$. Inside an inhomogeneous band, however, inserting an unrelated classical closure $S_{\mathrm{pos}}$ into Eq.~\eqref{eq:interband_sub} drives the smallest eigenvalue of the projected density covariance negative ($-0.007772$ at $a = 1.6$; Fig.~\ref{fig:eq_screen}(b)). The root cause is physical: for any one-body operator $\hat{O} = \sum_{ij} O_{ij} c_i^\dagger c_j$, quantum mechanics requires nonnegative fluctuation variance,
\begin{equation}
\bigl\langle(\hat{O} - \langle\hat{O}\rangle)^\dagger(\hat{O} - \langle\hat{O}\rangle)\bigr\rangle = \sum_{ij,kl} O_{ij}^* (G - \mu\mu^\dagger)_{(ij),(kl)} O_{kl} \;\ge\; 0,
\label{eq:fluct_var_phys}
\end{equation}
where $G_{(ij),(kl)} = \langle(c_i^\dagger c_j)^\dagger(c_k^\dagger c_l)\rangle = \delta_{ik}\gamma_{lj} + (\Gamma_2)_{il;jk}$ is the particle--hole Gram matrix and $\mu_{ij} = \langle c_j^\dagger c_i\rangle = \gamma_{ij}$. Pair exclusion and projected density fluctuations cannot be approximated separately; both must descend from a single common pair of fermionic marginals $(\gamma, \Gamma_2)$.

Restricting $(\gamma, \Gamma_2)$ to the \emph{common two-body fermionic moment cone} $\mathcal{C}_2^{(N)}$~\cite{Coleman1963,GarrodPercus1964,Erdahl1978,Zhao2004,Mazziotti2004,Gao2025}---enforcing canonical anticommutation relations (CAR), exact fixed-number contraction $\sum_j(\Gamma_2)_{ij;kj} = (N - 1)\gamma_{ik}$, and positive semidefiniteness of the particle-pair ($P$: $\Gamma_2 \succeq 0$), hole-pair ($Q \succeq 0$), and particle--hole ($G \succeq 0$) Gram matrices (hereafter the $PQG$ conditions)---automatically restores Eq.~\eqref{eq:fluct_var_phys} at arbitrary inhomogeneity.

\begin{theorem}[Nonperturbative covariance positivity]
\label{thm:PSD}
Let $(\gamma, \Gamma_2)$ obey fixed-$N$ contraction and $G \succeq 0$, with mean vector $\mu_{ij} = \langle B_{ij}^\dagger\rangle = \gamma_{ij}$ for $B_{ij} = c_i^\dagger c_j$. Because the number operator $\hat{N} = \sum_i c_i^\dagger c_i$ lies inside the span of $\{B_{ij}\}$ via $v_{ij} = \delta_{ij}/N$, contraction yields $Gv = \mu$ and $v^\dagger G v = 1$. Congruence and the Schur complement give
\begin{equation}
\begin{pmatrix} 1 & \mu^\dagger \\ \mu & G \end{pmatrix} = [v, I]^\dagger G [v, I] \succeq 0 \implies C = G - \mu\mu^\dagger \succeq 0.
\label{eq:PSD_pullback}
\end{equation}
Pulling $C$ back through any set of full-transfer form-factor matrices $\{F_{\mathbf{Q}}\}$ guarantees a positive semidefinite projected density covariance $S^+_{ab} = \frac{1}{2N}\langle\{\delta\bar{\rho}_a^\dagger, \delta\bar{\rho}_b\}\rangle_{\gamma,\Gamma_2} \succeq 0$ at arbitrary Berry-curvature variation, including all Umklapp mixings.
\end{theorem}

Projecting the GMP4 plasma prior $y_{\mathrm{pl}}$ onto the contact-null face $\Gamma_2 U_1 = 0$ of $\mathcal{C}_2^{(N)}$ ($x_{\mathrm{hole}} = \arg\min_{x\in\mathcal{C}_2^{(N)},\,\Gamma_2 U_1 = 0}\|Lx - y_{\mathrm{pl}}\|_2^2$, where $U_1$ spans the $V_1$ collision subspace) eliminates every negative covariance eigenvalue across all $28$ blocks from $F_\Omega = 0$ to $1.332$ (lifting $-0.007772$ to $+6.83\times 10^{-7}$ alongside ED $+7.79\times 10^{-7}$, median matrix error $8.45\%$). Feeding this consistent marginal into the generalized single-mode-approximation (SMA) eigenvalue equation $F\mathbf{v} = \omega_{\mathrm{SMA}}S^+\mathbf{v}$ (where $F_{ab} = \frac{1}{2N}\langle[\bar{\rho}_a^\dagger, [H, \bar{\rho}_b]]\rangle$) lowers the uniform 12-momentum median SMA error more than sixfold, from $26.3\%$ under $PQG$ alone down to $4.17\%$ [Fig.~\ref{fig:eq_screen}(b)].

Even inside realistic nonideal moir\'e bands where $T(\mathbf{k}) > 0$ removes any exact contact-null face, tightening $\mathcal{C}_2^{(N)}$ with the three-operator anticommutator constraints $T_1$ and generalized $T_2'$---whose six-fermion products cancel identically under CAR so they remain closed on $(\gamma, \Gamma_2)$ (Appendix~\ref{app:rdm})~\cite{Erdahl1978,Zhao2004,Mazziotti2012}---preserves high accuracy. On the continuum model of $2.4^\circ$ twisted $\mathrm{MoTe}_2$~\cite{Wu2019} ($3\times 6$ flat-band cell, $N = 6, M = 18$, $F_\Omega = 0.8488$, $\bar{T} = 0.2570\,\ell^2$), $PQG + T_1 + T_2'$ reduces the 18-momentum mean relative error of $\omega_{\mathrm{SMA}}(\mathbf{q})$ from $20.40\%$ ($PQG$) down to $7.74\%$ [Fig.~\ref{fig:eq_screen}(c)], hits the global minimum within $-0.378\%$ of posterior ED ($0.024889$ vs.\ $0.024984\,E_\ell$, compared against $-35.14\%$ for $PQG$), and reproduces the ground energy to $1.36\%$ ($-1.4171$ vs.\ $-1.3981\,E_\ell$).

\subsection{First-order dispersion self-shielding and particle--hole asymmetry}
\label{sec:fluid_dispersion}

Turning to momentum space, even a completely flat Chern band ($h = 0$) experiences an interaction-induced effective one-body potential whenever its Bloch form factors vary across the Brillouin zone. Exact canonical particle--hole (PH) conjugation $c_i = d_i^\dagger$ makes that induced field explicit (Appendix~\ref{app:micro}):
\begin{equation}
\begin{aligned}
h_{\mathrm{hole}} &= -(h + K_{\mathrm{PH}})^T,\\
(K_{\mathrm{PH}})_{ik} &= \sum_j W_{ij;kj} = (J - X)_{ik},
\end{aligned}
\label{eq:PH}
\end{equation}
with $W_{\mathrm{hole}} = W^T$ and filled-band energy $\mathrm{Tr}\,h + \mathrm{Tr}\,W$, where $J$ and $X$ denote the full-transfer direct and exchange contractions of a completely filled band.

\begin{figure*}[tp]
\centering
\includegraphics[width=0.86\textwidth]{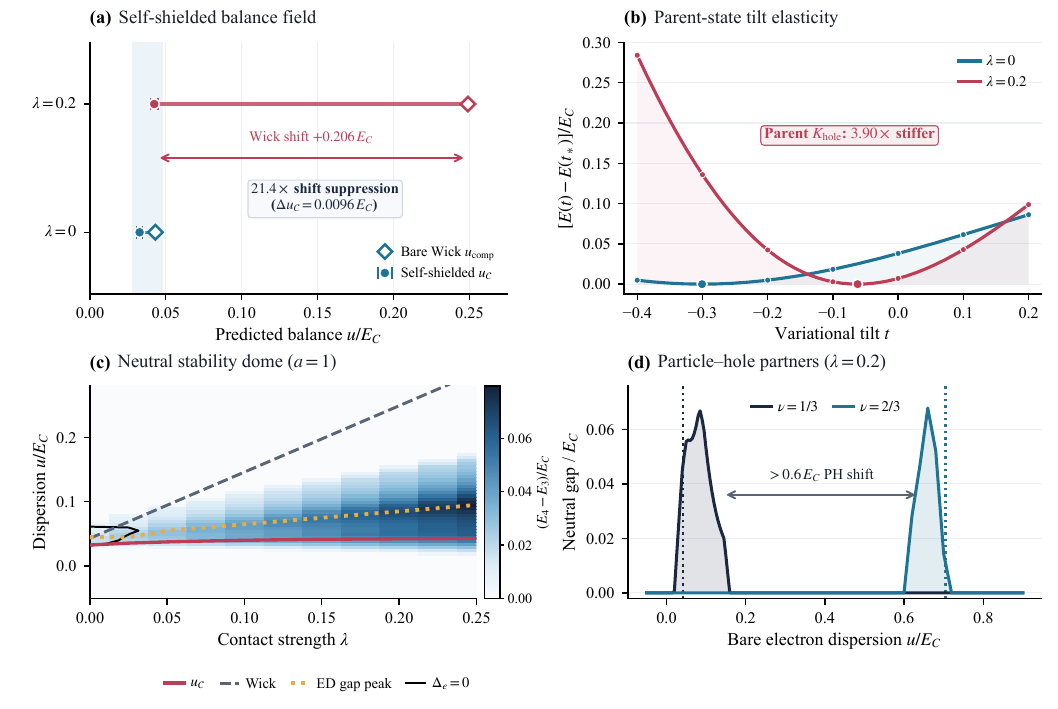}
\caption{Correlation-hole self-shielding, tilt stiffness, neutral stability dome, and particle--hole asymmetry on the $a = 1$ AC stripe ($M = 18$; Secs.~\ref{sec:fluid_dispersion}--\ref{sec:fluid_elasticity}). (a)~Predicted dispersion balance $u/E_C$ across $\lambda = 0 \to 0.2$: constrained-search $u_{\mathcal{C}}$ suppresses the spurious Wick $V_1$ shift by $21.4\times$ ($+0.0096$ vs.\ $+0.2059\,E_C$; bars show convex secant brackets). (b)~Parent-state variational tilt energy $[E(t)-E(t_*)]/E_C$ at $u_0 = 0.04\,E_C$: adding $0.2\,V_1$ hardens the correlation-hole stiffness $K_{\mathrm{hole}} = \partial_t^2 E(t_*, u_0)$ by $3.90\times$. (c)~Full $(u, \lambda)$ neutral stability dome ($E_4 - E_3$ in color, $\Delta_e = 0$ black contour): $u_{\mathcal{C}}$ (solid crimson) tracks the widening dome ($\resZeroWidth \to \resContactWidth\,E_C$) beside the ED gap peak (dotted amber), while bare Wick (dashed slate) exits into the gapless phase. (d)~Conjugate fillings $\nu = 1/3$ ($N = 6$) and $\nu = 2/3$ ($N = 12$) at $\lambda = 0.2$: exact PH covariance $v_h = K_{\mathrm{PH}}^T - v_e^T$ (vertical dotted lines: $\resLowerField$ and $\resUpperField\,E_C$) predicts a $0.66\,E_C$ shift closely matching the $0.58\,E_C$ split between ED gap peaks ($\resLowerPeak$ and $\resUpperPeak\,E_C$).}
\label{fig:disp_elast}
\end{figure*}

A naive Hartree--Fock estimate around uniform occupation $\gamma_* = \nu I$ yields the uncorrelated Wick field $\nu K_{\mathrm{PH}}$, whose projected compensation amplitude along bare dispersion $h = u D_b$ is $u_{\mathrm{comp}} = -\nu\,\mathrm{Tr}(\tilde{D}_b\tilde{K}_{\mathrm{PH}})/\mathrm{Tr}(\tilde{D}_b^2)$ (tildes marking traceless parts). Under pure Coulomb repulsion on the $a = 1$ AC stripe ($F_\Omega = 0.9138$, $D_b = \mathrm{diag}(\cos\theta_j)$), $u_{\mathrm{comp}} = +0.04313\,E_C$ sits within $2.2\%$ of the exact ED neutral-gap maximum ($+0.04411\,E_C$). Switching on short-range Haldane repulsion $\lambda V_1$ ($\lambda = 0.2$), however, breaks the uncorrelated estimate completely: $u_{\mathrm{comp}}$ jumps to $+0.24907\,E_C$---well inside the gapless region---whereas the true ED gap peak shifts only mildly to $+0.08350\,E_C$ [Fig.~\ref{fig:disp_elast}(a,c)].

Embedding pair avoidance directly inside the equilibrium energy resolves this failure. Define the constrained-search interaction functional over $\mathcal{C}_2^{(N)}$ at fixed one-body marginal $\gamma$,
\begin{equation}
\mathcal{F}_\lambda[\gamma] = \min_{\Gamma_2:\,(\gamma,\Gamma_2)\in\mathcal{C}_2^{(N)}} \mathrm{Tr}\bigl[(W_C + \lambda W_1)\Gamma_2\bigr].
\label{eq:F_constrained}
\end{equation}
Its traceless first derivative at $\gamma_*$ gives the \emph{correlation-shielded dispersion field} $v_{\mathcal{C}} \in \partial_\gamma \mathcal{F}_\lambda[\gamma_*]$ and balancing dispersion $u_{\mathcal{C}} = -\mathrm{Tr}(\tilde{D}_b\tilde{v}_{\mathcal{C}})/\mathrm{Tr}(\tilde{D}_b^2)$. Wherever $\mathcal{F}_\lambda[\gamma]$ is jointly smooth with optimal marginal $\Gamma_{2,\lambda}^*(\gamma)$, the envelope theorem ties the $\lambda$-sensitivity of $v_{\mathcal{C}}$ directly to the occupation gradient of the contact energy:
\begin{equation}
\frac{\partial v_{\mathcal{C}}}{\partial \lambda} = \Bigl[\nabla_\gamma \mathrm{Tr}\bigl(W_1 \Gamma_{2,\lambda}^*(\gamma)\bigr)\Bigr]_{\mathrm{traceless}}.
\label{eq:self_shield_envelope}
\end{equation}
Because the correlation hole keeps $\mathrm{Tr}[W_1\Gamma_{2,\lambda}^*(\gamma)]$ small and insensitive to mild occupation tilts around $\gamma_*$, ramping $\lambda$ from $0$ to $0.2$ shifts $u_{\mathcal{C}}$ only from $+0.03276$ to $+0.04239\,E_C$ (tightly enclosed by convex secants; Appendix~\ref{app:rdm})---a $21.4\times$ suppression of the spurious Wick drift ($+0.00963$ vs.\ $+0.20593\,E_C$; Fig.~\ref{fig:disp_elast}(a)).

Exact PH duality then produces a direct experimental signature. For any PH-closed cone $\mathcal{C}_2^{(N)}$, substituting $\gamma_h = I - \gamma^T$ and $(\Gamma_2)_h = Q^T$ into Eq.~\eqref{eq:F_constrained} yields exact \emph{PH covariance} of the self-shielded field (Appendix~\ref{app:rdm}):
\begin{equation}
h_{\mathrm{hole}} + v_h = -(h + v_e)^T, \qquad v_h = K_{\mathrm{PH}}^T - v_e^T.
\label{eq:PH_corr}
\end{equation}
Because the complementary force transforms to $K_{\mathrm{PH}}^T - v_e^T$ rather than $v_e^T$, a bare band dispersion balanced at $\nu = 1/3$ generally sits far out of equilibrium at $\nu = 2/3$. On the $a = 1$ stripe at $\lambda = 0.2$ ($M = 18$), Eq.~\eqref{eq:PH_corr} predicts a $0.66\,E_C$ shift from $u_{\mathcal{C}} = \resLowerField\,E_C$ ($\nu = 1/3$) to $\resUpperField\,E_C$ ($\nu = 2/3$), closely tracking the $0.58\,E_C$ separation between posterior ED gap peaks ($\resLowerPeak$ and $\resUpperPeak\,E_C$; Fig.~\ref{fig:disp_elast}(d)). Notice the physical distinction: $u_{\mathcal{C}}$ locates ground-state force balance, whereas the ED neutral-gap maximum also incorporates differential occupations of competing excited states.

\subsection{Second-order elastic stiffness and stability-dome widening}
\label{sec:fluid_elasticity}

While first-order self-shielding anchors the equilibrium center $u_{\mathcal{C}}$ across $\lambda = 0 \to 0.2$, Fig.~\ref{fig:disp_elast}(c) reveals an equally prominent second-order effect: adding $0.2\,V_1$ more than triples the tolerable bare bandwidth, expanding the width of the neutral stability dome from $\resZeroWidth\,E_C$ to $\resContactWidth\,E_C$.

Both first-order balance and second-order restoring stiffness sit inside a single variational tilted-parent energy $E(t; u, \lambda) = \langle\Psi_t|H_{\mathrm{int}}(\lambda) + u\hat{D}_b|\Psi_t\rangle$, formed by tilting the normalized parent Laughlin state $|L_\chi\rangle$ along the dispersion operator via $|\Psi_t\rangle = e^{t\hat{D}_b}|L_\chi\rangle / \sqrt{\langle L_\chi|e^{2t\hat{D}_b}|L_\chi\rangle}$ (with $d\langle\hat{D}_b\rangle_t/dt = 2\,\mathrm{Var}_t(\hat{D}_b) \equiv v_D(t) \ge 0$). Whereas vanishing first derivative fixes the equilibrium tilt $t_*$, expanding $E(t; u, \lambda)$ around $t_*$ at reference dispersion $u_0$ for small increments $\delta u = u - u_0$ (omitting $O(\delta u\,\delta t^2)$) produces the quadratic elastic restoring form
\begin{equation}
\begin{aligned}
E(t; u, \lambda) &\simeq E_* + \delta u\, d_0 + \frac{K_{\mathrm{hole}}}{2}(t - t_*)^2 + \delta u\, v_D (t - t_*),\\
K_{\mathrm{hole}}(\lambda) &\equiv \left.\frac{\partial^2 E(t; u_0, \lambda)}{\partial t^2}\right|_{t=t_*}, \qquad \chi_D = \frac{v_D^2}{K_{\mathrm{hole}}},
\end{aligned}
\label{eq:tilt_quad}
\end{equation}
defining the \emph{correlation-hole tilt stiffness} $K_{\mathrm{hole}}$ and polarization susceptibility $\chi_D = -\partial_u^2 E_{\mathrm{var},\min}$. On the $a = 1$ stripe ($u_0 = 0.04\,E_C$), pure Coulomb repulsion leaves a relatively soft correlation hole ($K_{\mathrm{hole}}/E_C = 1.00$), whereas adding $0.2\,V_1$ hardens $K_{\mathrm{hole}}$ by $3.90\times$ ($K_{\mathrm{hole}}/E_C = 3.90$; Fig.~\ref{fig:disp_elast}(b)). Suppressing $\chi_D$ keeps the ground triplet rigid against dispersion tilts and holds competing excitations higher across a wider span of $u$; across the contact sweep, dome width tracks $K_{\mathrm{hole}}(\lambda)$ with Pearson correlation $r = \resTiltPearson$. This stiffness diagnostic depends explicitly on the correlated parent state; a low-rank finite-step curvature extracted from the two-body RDM cone correlates far more weakly ($r = \resConePearson$; Appendix~\ref{app:rdm}).

\section{Operator-Resolved Quantum Consistency and Overlapping Clusters}
\label{sec:operator}

The bulk theorems of Secs.~\ref{sec:bulk} and~\ref{sec:weighted} established that complete local contact rows on a fixed finite disk enforce a strictly positive bulk energy per flux quantum, while Sec.~\ref{sec:static_fluid} showed how two-body fermionic cones stabilize static equilibrium correlations. Turning back to finite tori, multi-channel pseudopotentials, and localized defect measurements raises a sharper structural question: \emph{which specific particle marginals, spatial boundary constraints, and operator coherences actually resolve a given physical observable?} Answering this replaces any rigid ``one-more-particle'' rank dogma with a transparent, operator- and observable-resolved consistency framework.

This section constructs and audits that framework across five concrete investigations. Section~\ref{sec:op_framework} motivates $N$-representability relaxations geometrically, introduces the overlapping-cluster contraction bridge, and formalizes the four-parameter constraint family $\mathcal{C}_{k,K}^{\mathcal{O}}$. Section~\ref{sec:op_geometry} examines how torus geometry controls orbital packing, integrating the thin-torus onset law, square modular duality, the bounded-contrast 2D AC orbital-counter obstruction (Theorem~\ref{thm:square_ac}), and finite-cell Laughlin and Moore--Read controls. Section~\ref{sec:op_mixed} derives the exact fixed-$N$ lifting of ordered mixed-cubic Gram operators $B^\dagger B$ and constructs sparse certificates separating the $V_1 + V_3$ parent cleanly from augmented pair cones. Section~\ref{sec:op_boundary} isolates spatial resolution through an exact twelve-orbital boundary-completion ablation series. Finally, Sec.~\ref{sec:op_rr} tests four-body Read--Rezayi clustering on $(12,19)$, constructing an explicit diagonal-preserving coherent repair inside $\Gamma_5$ that demonstrates why positivity at a fixed particle order depends jointly on the chosen operator word family.

\subsection{Why $N$-representability matters: overlapping clusters and $\mathcal{C}_{k,K}^{\mathcal{O}}$}
\label{sec:op_framework}

\begin{table}[tbp]
\centering
\caption{Four structural dimensions defining an operator-resolved quantum consistency family $\mathcal{C}_{k,K}^{\mathcal{O}}$ (Sec.~\ref{sec:op_framework}).}
\label{tab:four_dims}
\footnotesize
\setlength{\tabcolsep}{2.2pt}
\begin{ruledtabular}
\renewcommand{\arraystretch}{1.15}
\begin{tabular}{llp{0.52\columnwidth}}
\textbf{Symbol} & \textbf{Dimension} & \textbf{Physical meaning \& examples} \\
\colrule
$p$ & Interaction order & Number of colliding electrons in $W_p$ ($p=2$ Laughlin, $p=3$ Moore--Read, $p=4$ Read--Rezayi). \\
$k$ & Marginal rank & Highest explicit particle RDM $\Gamma_k$ retained ($k = 2, 3, 4, 5$). \\
$K$ & Spatial window & Global $M$-orbital torus (fixed $N$) or local $K$-orbital full-Fock disk (fluctuating $n$, homogeneity). \\
$\mathcal{O}$ & Operator words & Declared Gram matrices $\langle O^\dagger O\rangle \ge 0$ ($PQG$, $T_1, T_2'$, ordered mixed-cubic $B^\dagger B$, quartic cuts, boundary pair equalities). \\
\end{tabular}
\end{ruledtabular}
\end{table}

To understand why reduced-density-matrix relaxations are both powerful and subtle, separate two different operations. \emph{Evaluating} the energy of a known $N$-electron wave function uses only its $p$-body reduced density matrix $\Gamma_p$, because $\langle H_p\rangle = \mathrm{Tr}(W_p\Gamma_p)$. \emph{Minimizing} $\mathrm{Tr}(W_p\Gamma_p)$ over candidate marginals $\Gamma_p$ without storing the exponentially large $N$-body wave function, however, requires enforcing \emph{$N$-representability conditions}---convex constraints guaranteeing that $\Gamma_p$ could actually arise from a physical $N$-fermion density matrix~\cite{Coleman1963,GarrodPercus1964,Mazziotti2012}. Every finite list of necessary positivity conditions defines an outer convex cone wrapping around the true physical set [Fig.~\ref{fig:consistency_geom}(a)]. If the cone is too loose, a spurious marginal can slip into the outer overhang and achieve artificially low (or even zero) contact energy $\mathrm{Tr}(W_p\Gamma_p) = 0$ even when no physical $N$-electron zero mode exists!

Define the unnormalized $k$-particle RDM on ordered antisymmetric tuples $I = (i_1 < \dots < i_k)$ and $J = (j_1 < \dots < j_k)$ by $(\Gamma_k)_{I;J} = \langle c_{j_1}^\dagger\cdots c_{j_k}^\dagger c_{i_k}\cdots c_{i_1}\rangle$, with $\mathrm{Tr}\,\Gamma_k = \binom{N}{k}$ (and trace-one marginal $R_k \equiv \Gamma_k/\binom{N}{k}$). Tracing out one electron ties adjacent ranks together via the fixed-$N$ contraction identity $\sum_a (\Gamma_{k+1})_{Ia;Ja} = (N - k)(\Gamma_k)_{I;J}$. Summing the $p$-body collision operator $W_p$ over every $p$-subset $\bar{a} = \{1, \dots, p+1\}\setminus\{a\}$ of a $(p+1)$-electron cluster defines the minimal overlapping-cluster lift $H_p^{[p+1]} \equiv \sum_{a=1}^{p+1} W_p^{(\bar{a})}$, satisfying the exact combinatorial bridge
\begin{equation}
\mathrm{Tr}\bigl(H_p^{[p+1]}\Gamma_{p+1}\bigr) = (N - p)\,\mathrm{Tr}(W_p\Gamma_p).
\label{eq:overlap_cluster}
\end{equation}
Any zero-energy marginal ($\mathrm{Tr}(W_p\Gamma_p) = 0$) must therefore live inside the simultaneous intersection of $p + 1$ overlapping collision kernels, $\operatorname{supp}\Gamma_{p+1} \subseteq \bigcap_{a=1}^{p+1}\ker W_p^{(\bar{a})}$. Because that local intersection generally remains nonempty, certifying a strictly positive compression energy depends on how global contractions, particle/hole positivity, spatial boundary homogeneity, and specific operator coherences interact with Eq.~\eqref{eq:overlap_cluster}.

To keep these ingredients cleanly separated, we denote by $\mathcal{C}_{k,K}^{\mathcal{O}}$ the feasible set of common moment functionals classified along the four dimensions listed in Table~\ref{tab:four_dims}. Extremizing any physical observable $A$ over $\mathcal{C}_{k,K}^{\mathcal{O}}$ returns a certified two-sided enclosure $[A^-, A^+]$ of resolution width $\mathcal{W}_A \equiv A^+ - A^-$. Keep four structural rules in mind: (i)~nested constraint inclusions shrink $\mathcal{W}_A$ only when contractions and normalizations match under restriction; (ii)~appending a higher-degree CAR word need not introduce a higher explicit particle marginal (as in $T_1$ and $T_2'$, where degree-six terms cancel identically); (iii)~widening the spatial window $K$ can tighten the same pair observable at fixed particle rank $k$; and (iv)~an interval width $\mathcal{W}_A$ or certified energy ratio $f_k = \mathcal{E}_k / E_{\mathrm{exact}}$ quantifies the resolving power of a relaxation cone, not an intrinsic decomposition of physical energy across entanglement orders.

\subsection{Torus geometry and the obstruction of 2D orbital counters}
\label{sec:op_geometry}

\begin{figure*}[tp]
\centering
\includegraphics[width=0.86\textwidth]{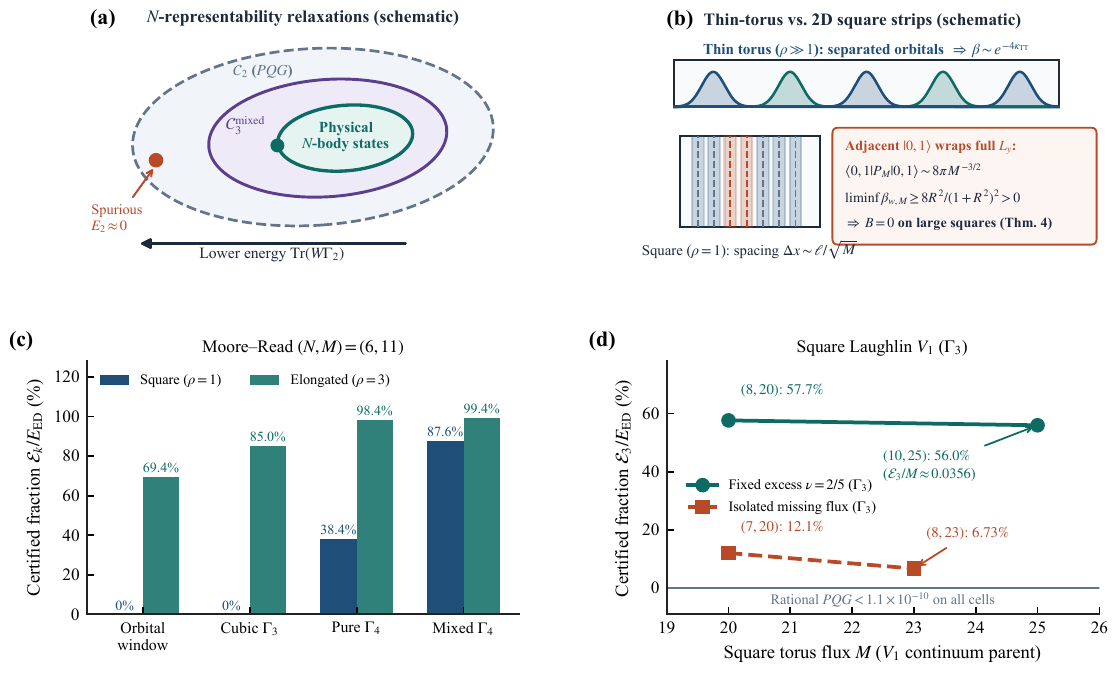}
\caption{Convex $N$-representability relaxations, square-torus orbital-counter obstruction, and finite-cell RDM benchmarks (Secs.~\ref{sec:op_framework}--\ref{sec:op_geometry}). (a)~Schematic nested outer convex cones wrapping the true set of physical $N$-body states: loose pair relaxations ($\mathcal{C}_2$) permit spurious $E_2 \approx 0$ marginals, whereas stronger operator-resolved constraints ($\mathcal{C}_3^{\mathrm{mixed}}$) trim away the unphysical overhang. (b)~Physical contrast between thin-torus strips ($\rho \gg 1$, separated orbitals yielding $\beta \sim e^{-4\kappa_{\mathrm{TT}}}$) and 2D square strips ($\rho = 1$, spacing $\Delta x \sim \ell/\sqrt{M}$ wrapping the full circumference $L_y$, forcing $\langle 0,1|P_M|0,1\rangle \sim 8\pi M^{-3/2}$ and $B = 0$ even under bounded AC modulation; Theorem~\ref{thm:square_ac}). (c)~Controlled geometric test on Moore--Read $(N,M) = (6,11)$: on the square ($\rho = 1$), orbital counters and cubic consistency ($\Gamma_3 < 3.73\times 10^{-9}$) vanish against ED ($0.60990$), whereas quartic consistency ($\Gamma_4$ with mixed blocks) certifies $87.6\%$; elongating the exact same cell to $\rho = 3$ restores $69.4\%$ to the orbital window, $85.0\%$ to $\Gamma_3$, and $99.4\%$ to $\Gamma_4$. (d)~Square Laughlin continuum $V_1$ parent: $\Gamma_3$ cleanly separates finite-density compression at $\nu = 2/5$ ($56.0\%$ at $(10,25)$, flat bound per orbital $\mathcal{E}_3/M \approx 0.0356$) from an isolated missing flux ($6.73\%$ at $(8,23)$), while rational $PQG$ stays below $1.1\times 10^{-10}$ across all cells.}
\label{fig:consistency_geom}
\end{figure*}

Torus aspect ratio strongly shapes which consistency constraints register a flux deficit [Fig.~\ref{fig:consistency_geom}(b--d)]. On a rectangular torus of aspect ratio $\rho = L_x/L_y$, Landau-gauge orbitals localize into strips along $x$ governed by the dimensionless inverse squared circumference $\kappa_{\mathrm{TT}} = (2\pi\ell/L_y)^2 = 2\pi\rho/M$. In the thin-torus limit ($\rho \gg 1$), zero modes freeze into classical Tao--Thouless root strings~\cite{Rezayi1994,Bergholtz2006,Bergholtz2008,Ardonne2008,Flavin2011,Voinea2024} ($100100\dots$ for Laughlin, $11001100\dots$ or $101010\dots$ for Moore--Read). Counting $p$-particle occupations inside cyclic blocks of $q = p + 1$ consecutive orbitals through $C = \sum_{j=0}^{M-1}\binom{t_j}{p}$ (with $p$-particle kernel $c$) imposes an exact classical violation floor $D_{\mathrm{pack}} = M[(1 - f)\binom{u}{p} + f\binom{u+1}{p}]$ ($u = \lfloor qN/M\rfloor, f = qN/M - u$, reducing near threshold to $D_{\mathrm{pack}} = 1$ for $M = 3N - 1$ and $2$ for $M = 2N - 1$). Optimizing $H_p = bC + \sum_{|I|=p}(W_p - bc)^{(I)}$ produces the exact $p$-body orbital-exclusion bound
\begin{equation}
E_0(H_p) \ge B = \sup_{b\ge 0}\left[b D_{\mathrm{pack}} + \binom{N}{p}\lambda_{\min}(W_p - bc)\right].
\label{eq:window_bound}
\end{equation}
Introducing the single-cluster orbital leakage $\beta \equiv \|P_0 c P_0\|_{\mathrm{op}}$ ($P_0$ projecting onto $\ker W_p$), concavity of the objective and first-order degenerate perturbation theory at $b = 0$ give a sharp positivity threshold:

\begin{proposition}[Microscopic leakage threshold]
\label{prop:slope}
Whenever $\ker W_p \neq \{0\}$, Eq.~\eqref{eq:window_bound} yields $B > 0$ if and only if $\binom{N}{p}\beta < D_{\mathrm{pack}}$.
\end{proposition}

Along the elongated thin branch ($M, \kappa_{\mathrm{TT}} \to \infty$), counting the leading center-of-mass-preserving hops gives $\beta = C_p e^{-4\kappa_{\mathrm{TT}}}[1 + O(e^{-2\kappa_{\mathrm{TT}}})] + \mathrm{poly}(M)e^{-a_p\kappa_{\mathrm{TT}} M^2}$ with $C_2 = 18$ and $C_3 = 4$ (and on the covering cylinder, higher-vanishing-order pair parents $V_1 + \dots + V_{2s-1}$ with $m_L = 2s + 1$ sharpen the decay to $\beta_{m_L} = 2m_L^2 e^{-2(m_L-1)\kappa_{\mathrm{TT}}}$, e.g.\ $50\,e^{-8\kappa_{\mathrm{TT}}}$ for $V_1 + V_3$, while minimal general-$p$ contacts keep exponent $4$ with $C_4^{\mathrm{thin}} = 50/9$; Appendix~\ref{app:torus_iso}). The thin-branch onset therefore scales logarithmically as $\kappa_* = \frac{1}{4}\log[C_p\binom{N}{p}/D_{\mathrm{pack}}] + o(1)$, i.e.\ critical circumference $L_{y,*}/\ell \sim (\log N)^{-1/2}$. At $\rho = 10$ ($N = 6$), Eq.~\eqref{eq:window_bound} certifies $99.98\%$ ($p = 2$) and $99.99\%$ ($p = 3$) of the exact single-flux-deficit energy.

Opening the torus into a 2D square ($\rho = 1$) destroys this orbital-counting picture completely [Fig.~\ref{fig:consistency_geom}(b)]. On an untwisted uniform square, quarter-turn $90^\circ$ Fourier $S$-duality $U$ leaves the rank-bounded collision projector invariant ($U P U^\dagger = P$, $\operatorname{rank} P \le pM$) while rotating compact vertical orbital blocks $X$ onto asymptotically orthogonal horizontal blocks $Y = UXU^\dagger$~\cite{Seidel2010}, forcing $\beta \ge \frac{1}{2}(1 - \|XY\|_{\mathrm{op}}) \to \frac{1}{2}$ (with sharp antisymmetric exterior-Fourier overlap $\|X_{p,q} U X_{p,q}\|_{\mathrm{op}} = \Theta(M^{-(p^2-1)/2})$ from the Harish-Chandra--Itzykson--Zuber integral~\cite{HarishChandra1957,ItzyksonZuber1980}; Appendix~\ref{app:torus_iso}). Could breaking quarter-turn symmetry with a periodic 2D AC weight repair Eq.~\eqref{eq:window_bound}? An all-winding localization proof establishes that it cannot:

\begin{theorem}[Square-torus and bounded-AC orbital-counter obstruction]
\label{thm:square_ac}
Let $P_M$ project onto the uniform $V_1$ collision support on an untwisted $M$-orbital square torus, and let $w_M(x,y)$ be any smooth, positive, periodic 2D AC probability weight of uniformly bounded amplitude contrast $R = \sup\sqrt{w_M}/\inf\sqrt{w_M} < \infty$ (even breaking quarter-turn symmetry). In the symmetric-Gram orthonormalized Landau-gauge basis, the adjacent-pair weight and deformed three-orbital leakage satisfy
\begin{align}
\langle 0, 1 | P_M | 0, 1\rangle &= 8\pi e^{-\pi/M} M^{-3/2} \nonumber\\
&\quad\times\bigl[1 + O(\mathrm{poly}(M)e^{-\pi M/4})\bigr], \label{eq:adj_weight}\\
\liminf_{M\to\infty}\beta_{w,M} &\ge \frac{8R^2}{(1 + R^2)^2} > 0, \label{eq:ac_leak_floor}
\end{align}
with $\lim_{M\to\infty}\beta_{1,M} = 2$ at $R = 1$. Hence Eq.~\eqref{eq:window_bound} vanishes identically ($B = 0$) for all sufficiently large squares at every fixed positive filling (including isolated flux deficits).
\end{theorem}

The physical picture behind Theorem~\ref{thm:square_ac} is immediate [Fig.~\ref{fig:consistency_geom}(b)]: on a large square torus, neighboring Landau-gauge strips sit only $\Delta x \sim \ell/\sqrt{M}$ apart along $x$ while wrapping around the entire transverse circumference $L_y \sim \sqrt{M}\ell$, so index adjacency no longer implies a short-range 2D collision. Equation~\eqref{eq:adj_weight} shows that $|0, 1\rangle$ lies almost entirely inside $\ker P_M$ despite carrying the counter's maximum weight $2$, and the classical positive-operator turning-angle inequality~\cite{Gustafson1968} guarantees that no bounded metric deformation $A_M^{\mathrm{AC}} = \bigwedge^2 S_w$ can rotate $\ker P_M$ far enough to erase that mismatch (Appendix~\ref{app:torus_iso}). Keep the scope sharp: Theorem~\ref{thm:square_ac} rules out the 1D orbital-counter ansatz Eq.~\eqref{eq:window_bound} on large squares, \emph{not} full RDM cones or the circular local-frame windows of Secs.~\ref{sec:bulk} and~\ref{sec:weighted}.

Moving past 1D orbital counters to explicit multi-particle RDM cones on square tori restores strong lower bounds [Fig.~\ref{fig:consistency_geom}(c,d)]. On square Laughlin continuum $V_1$ cells, rational $PQG$ witnesses keep contact energy below $1.1\times 10^{-10}$ (and $PQG + T_1 + T_2'$ reaches just $1.03\%$ at $(7,18)$). Introducing $\Gamma_3$ yields substantial positive floors across every cell, distinguishing fixed-excess compression at $\nu = 2/5$ ($f_3 = 56.00\%$ at $(10,25)$, $3{,}268{,}760$ determinants, nearly flat $\mathcal{E}_3/M = 0.03564 \to 0.03559$) from an isolated missing flux ($f_3 = 6.73\%$ at $(8,23)$, reflecting the $O(1/M)$ trace-distance dilution of normalized marginals under incoherent single-carrier addition; Appendix~\ref{app:rdm_certs}). On the non-Abelian Moore--Read $(6,11)$ cell (avoiding the three-hole $(4,7)$ cell where $\mathrm{Tr}\,Q_3 = 1$ forces exact cubic closure), a rational cubic witness satisfies every tested cubic constraint with $U_3 < 3.73\times 10^{-9}$ against ED $= 0.60990$, while ascending to $\Gamma_4$ certifies $D_4 > 0.23393$ ($38.4\%$, pure 4-particle/hole) and $> 0.53424$ ($87.6\%$, including mixed $\pm 2$-charge quartic blocks). Stretching that same $(6,11)$ cell to $\rho = 3$ shifts visibility back down to rank three ($69.4\%$ window, $85.0\%$ $\Gamma_3$, $99.4\%$ $\Gamma_4$; Fig.~\ref{fig:consistency_geom}(c)). On modulated AC round tori ($N = 6, M = 17$), adding four-site classical occupancy cuts ($\mathcal{C}_3 + \text{cuts}$) certifies $0.07487$ against ED $0.43017$ ($f_3 = 17.40\%$) at $a = 0$ and $0.04729$ against ED $0.13449$ ($f_3 = 35.16\%$) at $a = 1$: both energies drop with $a$, while relative visibility doubles because $E_{\mathrm{exact}}$ drops faster than $\mathcal{E}_3$. (And along the convex path $W(t) = (1 - t)W_p + tc$, orbital-bound return can grow strictly linearly across a gapped finite-size path without marking a bulk crystallization transition; Proposition~\ref{prop:backflow}, Appendix~\ref{app:rdm_certs}.)

\subsection{Sparse mixed-cubic Gram certificates beyond pair cones}
\label{sec:op_mixed}

Does breaking past augmented two-body relaxations ($PQG + T_1 + T_2'$) on 2D tori demand optimizing a giant dense three-particle SDP over the entire Hilbert space, or can a tiny, physically interpretable bank of mixed-cubic positivity constraints already separate the cones?

Consider a mixed cubic word $B = \sum_{ij;k} u_{ij;k} c_k^\dagger c_j c_i$. The standard $T_2$ anticommutator tests $\langle B^\dagger B + B B^\dagger\rangle \ge 0$, in which all explicit three-body products cancel identically under CAR so $T_2$ closes on $(\gamma, \Gamma_2)$. The two individual ordered products $C = B^\dagger B$ and $B B^\dagger$, however, each carry genuine three-particle correlations: a pair marginal $(\gamma, \Gamma_2)$ can satisfy $B^\dagger B + B B^\dagger \ge 0$ while admitting no single shared three-particle state making both ordered products nonnegative separately.

Writing out the exact CAR normal ordering of $C = B^\dagger B = \sum u_{ab;p}^* u_{ij;k} c_a^\dagger c_b^\dagger c_p c_k^\dagger c_j c_i$ separates two clean pieces via $c_p c_k^\dagger = \delta_{pk} - c_k^\dagger c_p$:
\begin{equation}
C = B^\dagger B = C^{(2)} + C^{(3)},
\label{eq:BdagB_car}
\end{equation}
where $C^{(2)} = \sum u_{ab;k}^* u_{ij;k} c_a^\dagger c_b^\dagger c_j c_i$ is a pure normal-ordered two-body operator and $C^{(3)} = -\sum u_{ab;p}^* u_{ij;k} c_a^\dagger c_b^\dagger c_k^\dagger c_p c_j c_i$ is a pure normal-ordered three-body operator. On any fixed-$N$ state, the contraction identity $\sum_a (\Gamma_3)_{Ia;Ja} = (N - 2)(\Gamma_2)_{I;J}$ converts $\mathrm{Tr}(C^{(2)}\Gamma_2)$ into $\frac{1}{N-2}\mathrm{Tr}[(\operatorname{Lift}_{2\to 3} C^{(2)})\Gamma_3]$, putting $\langle C\rangle = \mathrm{Tr}(A_3\Gamma_3)$ into exact three-body operator form:
\begin{equation}
\begin{aligned}
A_3 &= C^{(3)} + \frac{1}{N - 2}\operatorname{Lift}_{2\to 3} C^{(2)}\\
 &= C_3 - \frac{N - 3}{N - 2}\operatorname{Lift}_{2\to 3} C^{(2)},
\end{aligned}
\label{eq:mixed_lift}
\end{equation}
where the second equivalent expression uses the total lifted form $C_3 \equiv C^{(3)} + \operatorname{Lift}_{2\to 3} C^{(2)}$ (keeping both conventions completely transparent). Harvesting negative Gram directions at the minimizer of an outer relaxation, compressing them into a small translation-averaged set of positive operators $A_\alpha$, and proving the three-particle matrix inequality $H_2^{[3]} - \sum_\alpha A_\alpha \succeq a I$ yields the exact global lower bound $E_N \ge \binom{N}{3}a/(N - 2)$ immediately via Eq.~\eqref{eq:overlap_cluster}.

\begin{figure*}[tp]
\centering
\includegraphics[width=0.92\textwidth]{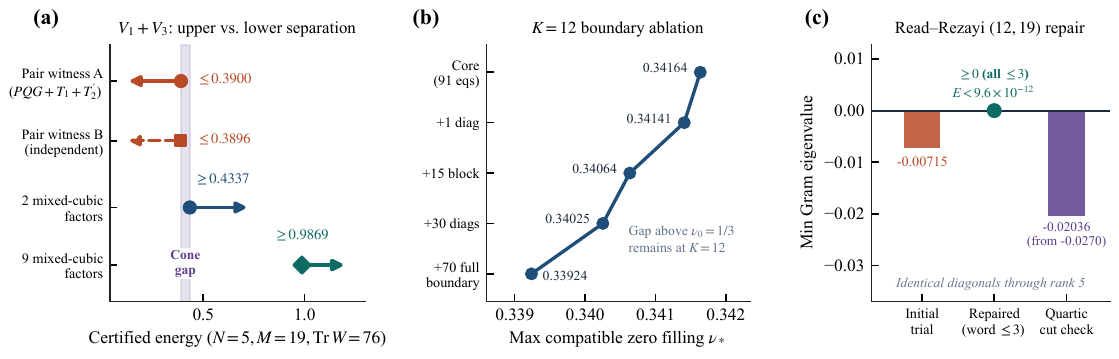}
\caption{Operator- and boundary-resolved quantum consistency across three finite benchmarks (Secs.~\ref{sec:op_mixed}--\ref{sec:op_rr}). (a)~Square two-channel parent $V_1 + V_3$ at $(N,M) = (5,19)$ ($\mathrm{Tr}\,W = 76$): directional arrows distinguish certified upper feasible energies under augmented pair constraints ($PQG + T_1 + T_2'$, $\le 0.3900$ and $\le 0.3896$) from rigorous mixed-cubic dual lower floors using just $2$ factors ($\ge 0.4337$) and $9$ factors ($\ge 0.9869$), revealing a wide certified cone gap. (b)~Exact twelve-orbital boundary-completion ablation series (Table~\ref{tab:ablate}): enforcing homogeneous boundary pair equalities steadily tightens the maximum compatible zero density $\nu_*$ from $0.34164$ down to $0.33924$, while leaving a strict finite-window gap above $\nu_0 = 1/3$. (c)~Coherent Read--Rezayi $(12,19)$ repair: an initial five-particle trial with canonical diagonals fails mixed cubic positivity ($-0.00715$), an explicit diagonal-preserving coherent repair eliminates every word-length-3 violation while keeping all-winding contact energy below $9.59\times 10^{-12}$, and stronger quartic four-hole cuts expose a distinct $-0.02036$ violation (improved from $-0.02698$).}
\label{fig:op_win}
\end{figure*}

Testing this sparse mixed-Gram construction on the square two-channel Laughlin parent $W = V_1 + V_3$ ($\nu = 1/5$ parent) at $(N,M) = (5,19)$ ($\mathrm{Tr}\,W = 4M = 76$) cleanly separates the cones [Fig.~\ref{fig:op_win}(a)]. Under augmented pair constraints ($PQG + T_1 + T_2'$), certified feasible marginals achieve energy at most $0.390049776$ (and $0.389596$ in an independent witness). Just \emph{two} optimized mixed-cubic factors break cleanly above the augmented pair face, certifying a rigorous rational floor of $1{,}301{,}033/3{,}000{,}000 \approx 0.433678$; expanding to \emph{nine} compressed factors raises the exact rational floor to $187{,}511{,}431/190{,}000{,}000 \approx 0.986902$ (halving uniformly at $\mathrm{Tr}\,W = 2M = 38$). A tiny, transparent collection of ordered mixed-cubic operators thus resolves compression frustration invisible to augmented pair cones---while remembering that a sparse-factor floor certifies what those operators capture rather than the full-cone optimum.

\subsection{Spatial resolution: twelve-orbital boundary-completion ablations}
\label{sec:op_boundary}

Holding the Hamiltonian and particle rank fixed while enriching \emph{spatial boundary homogeneity} isolates the third dimension $K$ of $\mathcal{C}_{k,K}^{\mathcal{O}}$. Return to the twelve-orbital circular symmetric-gauge disk ($0 \le i \le 11$) for pure $V_1$ from Sec.~\ref{sec:bulk}. Enforcing all complete relative-one collision rows ($1 \le t \le 11$), uniform orbital density $\langle n_i\rangle = \nu$, and the $91$ independent homogeneous \emph{core} pair equalities of total angular degree below $12$ defines the core zero-energy relaxation, whose maximum compatible zero filling sits inside $[0.34163882, 0.34163883]$.

Why does the core relaxation still overshoot $\nu_0 = 1/3$? Inspecting a pair of total degree $t = 12$ makes the boundary defect tangible. In a homogeneous planar fluid, translation invariance links the interior-to-rim diagonal occupancy $\langle n_1 n_{11}\rangle$ (both orbitals inside the $K = 12$ disk, total degree $12$) to pair correlations involving orbital $12$ just outside the window---specifically, the homogeneous relation linking $(1,11)$ to $(0,12)$ lies outside the $91$ core equations of degree $< 12$. Indeed, the core zero-energy witness violates the homogeneous boundary pair equality for $\langle n_1 n_{11}\rangle$ by $0.01228712$! Adding homogeneous boundary pair relations---without falsely zeroing out truncated boundary collision rows~\cite{Gao2026}---steadily compresses the maximum compatible zero density across five audited constraint families [Table~\ref{tab:ablate} and Fig.~\ref{fig:op_win}(b)]. Enforcing all $70$ boundary pair matrix equalities pins the outward-certified threshold inside $[0.33923895123362,\,0.33923898205430]$, where an explicitly verified positive density matrix realizes the lower endpoint (and mixing with vacuum realizes every lower filling). Even with full twelve-orbital pair homogeneity, a genuine finite-window gap above $\nu_0 = 1/3$ survives: boundary pair data meaningfully sharpens compatibility, while resolving the exact onset at $1/3$ demands larger spatial windows or higher-order homogeneous constraints.

\begin{table}[htbp]
\centering
\caption{Exact outward-certified brackets for the maximum compatible zero-energy filling $\nu_*$ in a twelve-orbital full-Fock window ($V_1$ parent, Sec.~\ref{sec:op_boundary}). Both endpoints are audited independently by rational feasible witnesses and dual bounds.}
\label{tab:ablate}
\footnotesize
\setlength{\tabcolsep}{2.0pt}
\begin{ruledtabular}
\renewcommand{\arraystretch}{1.14}
\begin{tabular}{lccc}
\textbf{Window family} & \textbf{Eqs.} & \textbf{Lower} & \textbf{Upper} \\
\colrule
Core (91 core pair eqs.) & 0 & $0.34163882$ & $0.34163883$ \\
One boundary diagonal & 1 & $0.34141012$ & $0.34141013$ \\
First boundary block & 15 & $0.34063644$ & $0.34063645$ \\
All boundary diagonals & 30 & $0.34025377$ & $0.34025378$ \\
All boundary matrices & 70 & $0.33923895$ & $0.33923898$ \\
\end{tabular}
\end{ruledtabular}
\end{table}

\subsection{Four-body contact and diagonal-preserving repair in Read--Rezayi states}
\label{sec:op_rr}

The four-body Read--Rezayi $\mathbb{Z}_3$ clustering parent ($p = 4$, $\nu_0 = 3/5$) provides the clearest proof that particle marginal rank $k = p + 1$ alone does not automatically certify positive compression energy without specifying the operator word family $\mathcal{O}$. On the compressed $(N,M) = (12,19)$ square torus (seven holes, avoiding trivial five-hole closure at $(9,14)$, trace calibration $\mathrm{Tr}\,W_4 = 76$), exact diagonalization places the ground compression energy at $0.902645$. Can an explicit five-particle marginal $\Gamma_5$ pass every quadratic and word-length-three positivity test while maintaining essentially zero contact energy?

An initial five-particle trial with canonical diagonal occupation probabilities exhibits a mixed cubic Gram violation below $-0.00714550$ [Fig.~\ref{fig:op_win}(c)]. Yet that violation can be repaired completely \emph{without modifying a single diagonal occupation probability through rank five}. Inside the representative $612$-dimensional five-particle momentum block, parameterizing $S = U F U$ ($U$ denoting the dyadic contact-kernel projector rescaled to unit diagonal) and projecting any rejected ray gradient $G = URU$ onto the diagonal-preserving subspace via $D = G - U\operatorname{diag}(\lambda)U$, where $(U^2 \circ U^2)\lambda = \operatorname{diag}(UGU)$ ($\circ$ marking the entrywise product), maintains $\operatorname{diag}(UDU) = 0$ identically while raising the violated ray at rate $\|D\|_F^2$ (Appendix~\ref{app:rdm_certs}). Rounding the repaired positive factor to exact rationals and restoring canonical diagonals builds a single positive five-particle marginal satisfying \emph{every} quadratic and word-length-three Gram test with a rigorously bounded all-winding contact energy below $9.585777429\times 10^{-12}$.

Alongside this repair, four-hole positivity imposes an exact analytical coherence requirement: every zero-energy candidate in $(12,19)$ must deviate in operator norm from uniform $\Gamma_3$ by at least $575/68{,}799$, and since the repaired marginal retains canonical diagonals, that entire departure resides in off-diagonal coherences. Stronger quartic four-hole cuts do detect individual repaired trials (uncovering negative minima near $-0.02698$, reduced to $-0.02036$ upon reoptimization with added cuts), though full quartic optimization over the entire five-particle cone remains open. Rather than treating $p \to p + 1$ as a universal jump across every $p$, the Read--Rezayi repair establishes a sharper constructive principle: \emph{quantum consistency depends jointly on particle marginal rank and the specific operator word family enforced on the shared state.}

\section{Microscopic Anatomy of Fractional Defects and Collective Dynamics}
\label{sec:defects}

Sections~\ref{sec:bulk} and~\ref{sec:weighted} proved how local wave-function zeros enforce a macroscopic bulk compression cost across bounded periodic geometries, while Sec.~\ref{sec:operator} mapped how particle rank, spatial window size, and operator word families sharpen finite-cell energy bounds. We now turn that same operator-resolved lens onto localized fractional defects and their dynamical excitations. Measuring the excess charge inside a polar cap around a pinned quasihole is a purely \emph{one-body} expectation value, $\langle Q_R\rangle = \mathrm{Tr}(Q_R\gamma)$---yet as we show below, one- and two-body consistency leaves its value nearly unconstrained, whereas enforcing shared three-body compatibility shrinks the allowed charge window by more than four orders of magnitude and directly certifies dynamical dipole oscillator strength.

This section unpacks defect structure and dynamics across five steps. Section~\ref{sec:def_refs} clarifies the pinning geometry, exact background charge references, and preparation-gap variance bounds on the sphere. Section~\ref{sec:def_cap} delivers outward-certified common-cubic cap-charge enclosures across $N = 5, 6, 7$ (alongside an honest residual control at $N = 8$), isolating the off-diagonal three-body coherences that pin down localized charge. Section~\ref{sec:def_core} separates the compact short-range collision core from the broader screening cloud through real-space quasielectron density and contact-energy profiles, an exact short-distance pair-density identity, $N = 96$ position-count cumulants, and compressed $2\times 2$ Moore--Read fusion-space matrices. Section~\ref{sec:def_dipole} bridges statics directly to dynamics, combining an exact four-body phase-interference theorem (Theorem~\ref{thm:fourbody}) with static-to-dynamic pinned-dipole spectral-weight certificates built from rational cubic polynomial minorants. Finally, Sec.~\ref{sec:def_moire} summarizes constructive Krylov quadrature, momentum-matched moir\'e spectroscopy, and conserving composite-fermion gauge constraints (with full technical controls collected in Appendix~\ref{app:dynamics_cf}).

\subsection{Pinning geometry, background charge references, and preparation stability}
\label{sec:def_refs}

On a $\nu = 1/m_L$ torus, defining the holomorphic flux deficit $d = m_L N - M$ distinguishes removing one flux quantum ($\Delta d = 1$) from inserting one electron at fixed $M$ ($\Delta d = m_L$). Inside an established Laughlin topological phase with quantized Hall conductance $\sigma_{xy} = \nu e^2/h$, adiabatic insertion of a single flux quantum $\Phi_0 = h/e$ binds net fractional charge $|Q_{\Phi_0}| = |\sigma_{xy}\Phi_0| = e/m_L$ and anyonic braiding statistics~\cite{Laughlin1983,Arovas1984,Nakamura2020,Bartolomei2020}, with lattice analogs characterized in FCI quasiholes~\cite{Liu2015}. Short-range avoidance zeros alone, however, do not derive fractional charge or anyonic braiding---and measuring regional charge in a finite geometry requires naming both the pinning potential and the background reference explicitly.

Consider a point-pinned Laughlin quasihole on a sphere of flux $m = N_\phi = 3N - 2$ ($M = m + 1$ orbitals) [Fig.~\ref{fig:cap_charge}(a)]. Notice an essential mathematical distinction between smooth and point pins: any smooth, nonnegative finite-width pinning potential strictly positive on an open patch projects onto a strictly positive-definite operator inside the finite holomorphic LLL (a nonzero holomorphic section cannot vanish on an open set), lifting $E_0 > 0$. By contrast, a rank-1 north-pole point-evaluation pin $g\,n_0$ ($g > 0$, penalizing only the north-pole orbital $j = 0$) leaves a unique, nondegenerate, strictly zero-energy quasihole ground state $|\psi\rangle$ obeying both $H_{V_1}|\psi\rangle = 0$ and $n_0|\psi\rangle = 0$. (Conversely, adding a weak attractive pin $-|g|\,n_0$ in the compressed missing-flux sector $m = 3N - 4$ pins a localized quasielectron with $E_0 > 0$.)

Inside an axial polar cap of fractional spherical area $x = (1 - \cos\theta)/2$, single-particle orbital $j$ carries integrated cap weight $w_j = \sum_{h=j+1}^M \binom{M}{h} x^h (1 - x)^{M-h}$. Referencing the cap occupation against the uniformly rotated (symmetry-averaged) pin defines the \emph{equal-number cap charge},
\begin{equation}
\frac{Q_N}{e} = N x - \sum_{j=0}^{m} w_j \langle n_j\rangle,
\label{eq:Q_N_def}
\end{equation}
which vanishes identically across the full sphere ($x = 1$). Matching instead to the spherical-shift bulk density adds the exact geometric offset $Q_b/e = Q_N/e + x/3$ ($+1/12$ at $x = 1/4$).

How tightly does a small energy error $\eta > 0$ during state preparation perturb any regional charge measurement when the ground subspace is isolated by a finite pin gap $\Delta_{\mathrm{pin}}$? Markov's inequality limits excited-state probability to $1 - \mathrm{Tr}(P_0\rho) \le \eta/\Delta_{\mathrm{pin}}$, bounding trace distance to the ground space by $\sqrt{\eta/\Delta_{\mathrm{pin}}}$ and widening any observable interval on either side by at most $\mathrm{osc}(Q)\sqrt{\eta/\Delta_{\mathrm{pin}}}$ ($\mathrm{osc}(Q)/e \le Mx$ for the cap). When the ground state is unique with exact projected variance $\sigma^2 = \langle(Q - q)^2\rangle_0$, Cauchy--Schwarz sharpens this tolerance substantially (Appendix~\ref{app:charge_sampling}):
\begin{equation}
\bigl|\langle Q\rangle_\rho - q\bigr| \;\le\; 2\sigma\sqrt{\frac{\eta}{\Delta_{\mathrm{pin}}}} + \frac{\eta}{\Delta_{\mathrm{pin}}}\,\|Q - qI\|_{\mathrm{op}}.
\label{eq:prep_error}
\end{equation}
Exact matrix-inertia audits across all spherical angular sectors certify $\Delta_{\mathrm{pin}} > 0.1751$ ($N = 4$) and $> 0.1656$ ($N = 5$) at unit pin $g = 1$ (and $> 0.0324, 0.0314$ at $g = 0.1$; numerical gaps $0.15937, 0.15487$ at $N = 6, 7$). At $N = 5, x = 1/5$, and $\eta = 10^{-6}$, the general trace-distance bound permits $0.00689\,e$, whereas Eq.~\eqref{eq:prep_error} with exact projected variance $\sigma^2 = 0.04804244\,e^2$ narrows the tolerance to $0.001090\,e$ (direct position counting adds single-particle detection shot noise $e^2\sum_j w_j(1 - w_j)\langle n_j\rangle$, giving a larger variance $0.35605167\,e^2$). Inside a degenerate manifold---such as six electrons with two weak antipodal quasielectron pins ($R = 2\ell$), where the compressed cap operator spans $[-0.27422, +0.11231]\,e$---physical preparation allows the entire compressed spectrum rather than any single arbitrary eigenstate.

\subsection{Common-cubic resolution of localized fractional charge}
\label{sec:def_cap}

Can few-body quantum consistency alone---supplied strictly with the $V_1$ contact kernel, the north-pole pin $n_0 = 0$, and electron number $N$, with zero knowledge of the $N$-body Laughlin polynomial---resolve the fractional cap charge Eq.~\eqref{eq:Q_N_def}?

\begin{figure*}[tp]
\centering
\includegraphics[width=0.88\textwidth]{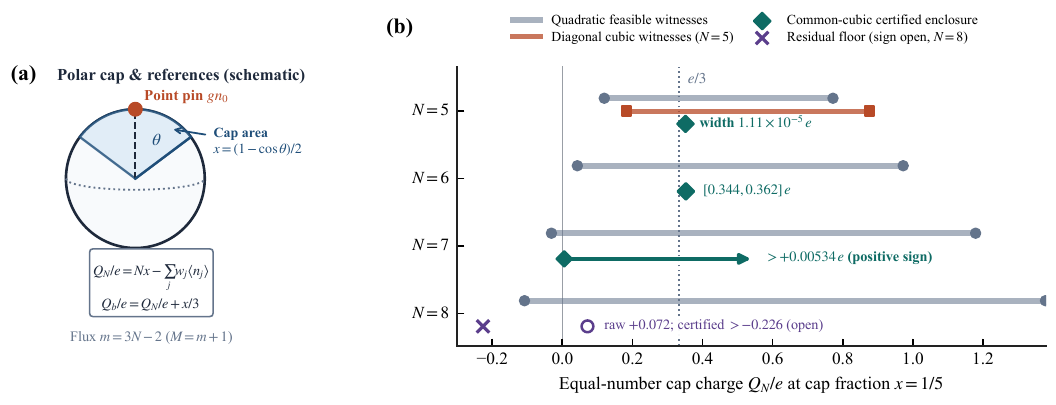}
\caption{Spherical pinning geometry and common-cubic fractional charge certification (Secs.~\ref{sec:def_refs}--\ref{sec:def_cap}). (a)~Schematic of the north-pole point pin $g\,n_0$ on a sphere of flux $m = 3N - 2$ ($M = m + 1$ orbitals), showing the axial polar cap of fractional area $x = (1 - \cos\theta)/2$, equal-number charge reference $Q_N/e$ [Eq.~\eqref{eq:Q_N_def}], and shift-matched bulk reference $Q_b/e = Q_N/e + x/3$. (b)~Certified equal-number cap charge $Q_N/e$ at $x = 1/5$ across $N = 5, 6, 7, 8$: gray bars span feasible quadratic witnesses, the ochre bar shows diagonal cubic witnesses at $N = 5$, and teal diamonds mark outward-certified common-cubic enclosures---collapsing the $N = 5$ ambiguity from $0.652\,e$ to $1.11\times 10^{-5}\,e$ [Eq.~\eqref{eq:ivcap}], tightening $N = 6$ over $51$-fold, and certifying a strictly positive sign at $N = 7$ ($> +0.00534\,e$). At $N = 8$, rigorous residual accounting pulls the raw $+0.072\,e$ solve down to $-0.226\,e$, leaving the certified sign open.}
\label{fig:cap_charge}
\end{figure*}

We extremize $Q_N/e$ over a single common moment functional enforcing positive CAR Gram matrices through word length three, exact fixed-$N$ contractions, and marginals supported strictly inside the contact and pin kernels (certifying dual multipliers by exact integer leading minors and dyadic rounding; Appendix~\ref{app:charge_sampling}). The contrast across operator families is sharp [Fig.~\ref{fig:cap_charge}(b)]:
\begin{itemize}
\item At $N = 5$ and one-fifth cap area ($x = 1/5$, exact physical value $0.35154857\,e$), two explicit feasible marginals inside the full quadratic cone realize $Q_N/e = 0.11980537$ and $0.77209247$ (outer quadratic enclosure $[0.10828, 0.80204]\,e$)---an ambiguity exceeding $0.652\,e$. Even enforcing \emph{diagonal} cubic consistency with angular-degree constraints leaves feasible witnesses at $0.18377\,e$ and $0.87594\,e$. Turning on \emph{off-diagonal common-cubic consistency} collapses the outward-certified interval by more than four orders of magnitude onto
\begin{equation}
0.35154259 \;<\; \frac{Q_N}{e} \;<\; 0.35155369,
\label{eq:ivcap}
\end{equation}
a width of just $1.11\times 10^{-5}\,e$! Full-state controls confirm both physical ingredients are essential: removing contact repulsion widens Slater charges to $[-0.82954, 0.99995]\,e$, while removing the pin permits north/south quasiholes spanning $[-0.06491, 0.35155]\,e$.
\item At $N = 6$ ($x = 1/5$, physical $0.34954988\,e$), quadratic witnesses span $[0.04297, 0.97234]\,e$, whereas full common-cubic consistency locks $Q_N/e \in (0.34370752,\,0.36160991)$---narrowing the realized quadratic ambiguity more than $51$-fold with three electrons still outside the marginal.
\item At $N = 7$ ($x = 1/5$), quadratic witnesses straddle both signs ($-0.03097\,e$ to $+1.17904\,e$), whereas retaining the global contact-supported $\Gamma_3$ alongside local common cubic Gram words on the first eight polar orbitals certifies a strictly positive charge floor $Q_N/e > 0.00533665$ with four electrons outside the marginal.
\item At $N = 8$, we record an explicit numerical boundary: although a 400-iteration twelve-orbital solve suggests $+0.07185\,e$, rigorous residual accounting lowers the verified floor to $-0.22628\,e$, leaving the charge sign undecided at this size.
\end{itemize}
An independent shift-matched quarter-cap audit ($x = 1/4, N = 5$) reinforces this picture: common-cubic consistency encloses $Q_N/e \in [0.33022642, 0.33023309]$ (and $[0.33021739, 0.33023422]$ in a separate rational check), adding $1/12$ to pin $Q_b/e \approx 0.41356\,e$ cleanly. (Earlier diagonal rank-four exactness $Q_b/e = 873{,}235/2{,}111{,}488$ at $N = 5$ reflects a kinematic last-spectator closure specific to five particles.) Keep the scope transparent: although $Q_N$ is a one-body operator, certifying its fractional value relies heavily on off-diagonal three-body consistency---and holding fixed cap fraction $x$ (whose physical radius grows with $\sqrt{m}$) remains distinct from certifying $e/3$ at a fixed physical radius $R/\ell$ as $N \to \infty$.

\subsection{Collision core, screening cloud, and fusion-space visibility}
\label{sec:def_core}

\begin{figure*}[tp]
\centering
\includegraphics[width=0.86\textwidth]{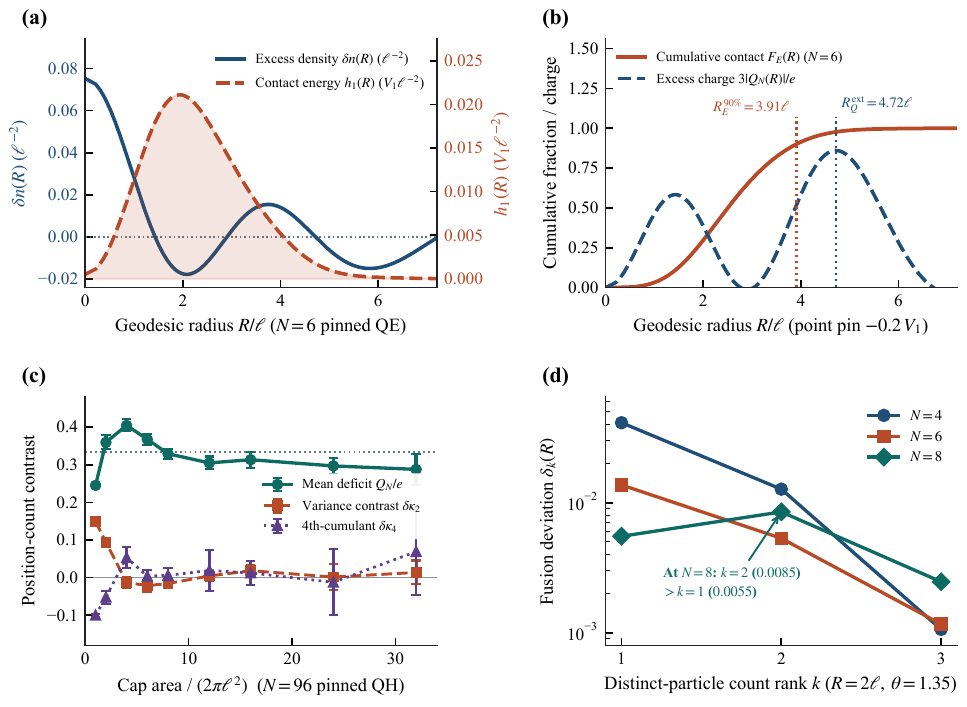}
\caption{Spatial anatomy of collision core versus screening cloud, position-count cumulants, and non-Abelian fusion visibility (Sec.~\ref{sec:def_core}). (a)~Real-space excess electron density $\delta n(R)$ (left axis) and local $V_1$ contact energy density $h_1(R)$ (right axis, [Eq.~\eqref{eq:pair_contact_id}]) for an $N = 6$ point-pinned missing-flux quasielectron ($-0.2\,V_1$): excess charge peaks at the pin while collision energy forms a tight ring near $R \approx 1.9\,\ell$. (b)~Cumulative contact-energy fraction $F_E(R)$ versus normalized excess charge $3|Q_N(R)|/e$ at $N = 6$: $90\%$ of contact energy lies inside $R_E^{90\%} = 3.91\,\ell$, well inside the outer charge extremum $R_Q^{\mathrm{ext}} = 4.72\,\ell$. (c)~Direct Monte Carlo position-count cumulant contrasts for an $N = 96$ pinned Laughlin quasihole versus cap area (error bars: approximate pointwise $95\%$ half-widths): while the mean deficit saturates near $e/3$ ($0.3291\pm 0.0130\,e$ at $8\times 2\pi\ell^2$) with near-zero outer variance and fourth-cumulant contrast, the tight core ($2\pi\ell^2$) exhibits strong fourth-cumulant reorganization ($\delta\kappa_4 = -0.100$). (d)~Compressed $2\times 2$ Moore--Read four-quasihole fusion deviation $\delta_k(R)$ [Eq.~\eqref{eq:fusion_dev}] at $R = 2\ell, \theta = 1.35$: at $N = 8$, the two-particle count ($k = 2$, $0.0085$) resolves the fusion subspace more strongly than the one-particle count ($k = 1$, $0.00552$).}
\label{fig:qe_core}
\end{figure*}

Examining the spatial profile around a pinned defect reveals two clearly separated length scales: a compact energetic \emph{collision core} nested inside a broader \emph{screening cloud} [Fig.~\ref{fig:qe_core}].

For a compressed missing-flux quasielectron ($m = 3N - 4$, attractive north-pole pin $-0.2\,V_1$), an exact short-distance operator identity ties the local relative-one contact energy density $h_1(\mathbf{r})$ (defined via the spherical coherent-state resolution of the $V_1$ projector) directly to the quadratic opening of the physical ordered pair density $n^{(2)}(\mathbf{r}_+, \mathbf{r}_-)$ at geodesic separation $s$ centered on $\mathbf{r}$. Expanding the antisymmetric two-electron LLL wave function to leading linear order in $s$ around $\mathbf{r}$ relates the pair-density curvature directly to the local $m = 1$ collision weight with an exact spherical geometric prefactor (Appendix~\ref{app:charge_sampling}):
\begin{equation}
\lim_{s\to 0}\frac{n^{(2)}(\mathbf{r}_+, \mathbf{r}_-)}{s^2} = \frac{(m + 1)^2}{4\pi m(2m - 1)}\,h_1(\mathbf{r}),
\label{eq:pair_contact_id}
\end{equation}
verified to $4.4\times 10^{-13}$ absolute discrepancy across $27$ finite-pin preparations. Figure~\ref{fig:qe_core}(a) plots the real-space excess density $\delta n(R)$ alongside the contact energy density $h_1(R)$ for a six-electron pinned quasielectron: while $\delta n(R)$ peaks directly on the attractive pin at $R = 0$ and oscillates outward through an extended Friedel-like screening halo, Pauli exclusion suppresses pair collisions at the pin center and concentrates $h_1(R)$ into a tight energetic ring peaking near $R \approx 1.9\,\ell$! Integrating both densities over concentric polar caps [Fig.~\ref{fig:qe_core}(b)] shows that $90\%$ of the total contact energy sits inside geodesic radii $R_E^{90\%} = 3.47, 3.72$, and $3.91\,\ell$ for $N = 4, 5, 6$, whereas the excess-charge extremum sits farther out at $R_Q^{\mathrm{ext}} = 4.37, 4.54$, and $4.72\,\ell$: the short-range collision core is systematically tighter than the surrounding screening cloud.

Direct Monte Carlo sampling of physical electron positions from the pinned Laughlin polynomial at $N = 12, 24, 48, 96$ (four independent chains of $32{,}000$ sweeps per size, referenced against a uniformly rotated sphere axis; Appendix~\ref{app:charge_sampling}) tracks exact position-count factorial moments $\langle\binom{N_R}{k}\rangle = \mathrm{Tr}[(F_R)^{\wedge k}\Gamma_k]$ without stripping away single-particle detection shot noise [Fig.~\ref{fig:qe_core}(c)]. At $N = 96$ and cap area $8(2\pi\ell^2)$, the equal-$N$ mean deficit settles at $0.3291 \pm 0.0130\,e$ with small variance contrast ($-0.0156 \pm 0.0114$) and near-zero fourth-cumulant contrast ($0.0061 \pm 0.0189$). Inside the tight core area $2\pi\ell^2$, however, the fourth-cumulant contrast drops to $-0.100$: a smooth integrated charge deficit conceals substantial multi-particle rearrangement deep inside the defect core.

In non-Abelian paired states, a second spatial question emerges: how invisible is the degenerate topological fusion space to local multi-particle probes? Intuitively, if two orthogonal states $|\Psi_1\rangle, |\Psi_2\rangle$ inside a topological fusion subspace $P_f$ are locally indistinguishable, then restricting any local $k$-particle probe $O_k$ to $P_f$ must produce a multiple of the identity ($P_f O_k P_f \approx c P_f$), with zero diagonal splitting \emph{and} zero off-diagonal transition matrix element $\langle\Psi_1|O_k|\Psi_2\rangle$. We test this directly across the full two-dimensional four-quasihole Moore--Read polynomial span $P_f$ on spheres of flux $2N - 1$ ($N = 4, 6, 8$, placing one quasihole at the north pole and three symmetrically at polar angle $\theta$ and azimuths $0, 2\pi/3, 4\pi/3$)~\cite{MooreRead1991,Nayak1996,ReadRezayi1996,Bonderson2011}. For the normalized $k$-particle distinct-position count $O_k$ inside the north-pole cap ($R = 2\ell$), the full compressed-matrix deviation
\begin{equation}
\delta_k(R) \equiv \inf_c \|P_f O_k P_f - c P_f\|_{\mathrm{op}} = \frac{1}{2}(\lambda_{\max} - \lambda_{\min})
\label{eq:fusion_dev}
\end{equation}
captures both diagonal splittings and off-diagonal fusion transitions [Fig.~\ref{fig:qe_core}(d)]. At $\theta = 1.35$, the one-particle deviation shrinks steadily with system size ($0.04118 \to 0.01368 \to 0.00552$ across $N = 4, 6, 8$), yet at $N = 8$ the two-particle count ($0.0085$) resolves the fusion subspace \emph{more strongly} than the one-particle count ($0.00552$) before the three-particle count drops to $0.0025$ (and $\theta = 1.9$ exhibits nonmonotonic size dependence). Increasing operator rank therefore does not monotonically rank individual local sensitivities; proving complete topological indistinguishability or non-Abelian braiding requires controlling all local operators and evaluating adiabatic Wilson loops.

\subsection{Four-body interference and static-to-dynamic dipole certificates}
\label{sec:def_dipole}

How much of a fractional fluid's neutral excitation spectrum can be certified solely from static ground-state reduced density matrices? For a centered one-body probe $A$, two-body Hamiltonian $H$, excitation operator $\mathcal{L} = H - E_0$, and commutator $B = [H, A]$, the symmetrized frequency moments $m_j = \int_0^\infty \omega^j S_A(\omega)\,d\omega$ read $m_0 = \langle\{A^\dagger, A\}\rangle/(2N)$, $m_1 = \langle[A^\dagger, B]\rangle/(2N)$, $m_2 = \langle\{B^\dagger, B\}\rangle/(2N)$, and $m_3 = \langle[B^\dagger, [H, B]]\rangle/(2N)$. Counting fermion operators shows that two-body marginals $(\gamma, \Gamma_2)$ determine the single-mode-approximation (SMA) centroid $\mu_1 = m_1/m_0$, whereas spectral variance $\sigma^2 = m_2/m_0 - \mu_1^2$ and third moment $m_3$ generically ascend to $\Gamma_4$.

\begin{figure*}[tp]
\centering
\includegraphics[width=0.92\textwidth]{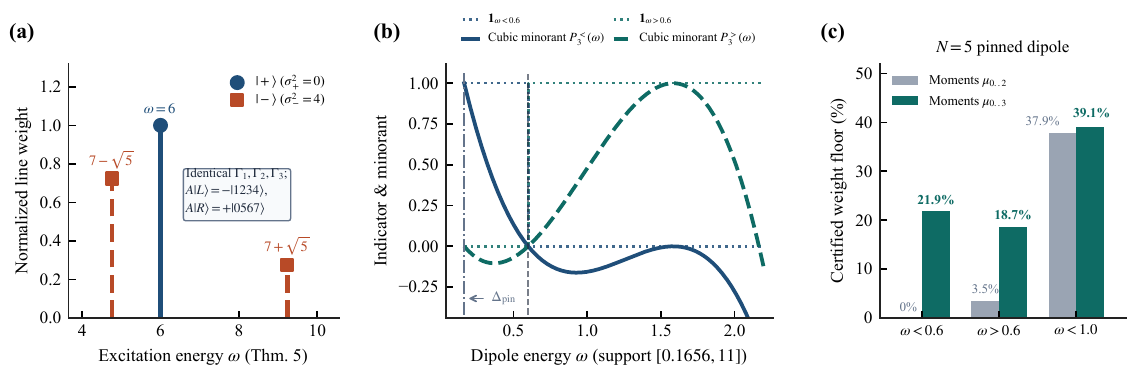}
\caption{Four-body phase interference and static-to-dynamic pinned-dipole spectral certificates (Sec.~\ref{sec:def_dipole}). (a)~Exact normalized absorption lines of $|\pm\rangle$ in Theorem~\ref{thm:fourbody}: identical $\Gamma_1, \Gamma_2, \Gamma_3$ yet zero variance ($\omega = 6$) versus $\sigma_-^2 = 4$ ($\omega_\pm = 7 \pm \sqrt{5}$). (b)~Exact rational cubic polynomial minorants $P_3^<(\omega) \le \mathbf{1}_{\omega < 0.6}$ and $P_3^>(\omega) \le \mathbf{1}_{\omega > 0.6}$ across the certified pinned-sector spectral support $[0.1656, 11]$ ($N = 5$ unit-pinned spherical quasihole): because every point of the spectrum satisfies $P_3(\omega) \le \mathbf{1}(\omega)$, integrating $P_3(\omega)$ against the static moments $\mu_0, \dots, \mu_3$ yields a rigorous lower bound on oscillator strength inside each window. (c)~Certified dipole spectral-weight floors comparing quadratic moments ($\mu_{0..2}$) against cubic moments ($\mu_{0..3}$): adding $\mu_3$ lifts the certified floor below $\omega = 0.6$ from $0\%$ to $21.9\%$ and above $\omega = 0.6$ from $3.5\%$ to $18.7\%$ (and reaches $39.1\%$ below $\omega = 1.0$).}
\label{fig:dipole}
\end{figure*}

An exact eight-orbital model proves that four-body relative phase genuinely alters spectral variance even when every static marginal through $\Gamma_3$ is held completely fixed [Fig.~\ref{fig:dipole}(a)].

\begin{theorem}[Four-body spectral-variance obstruction]
\label{thm:fourbody}
Label eight crystal-momentum orbitals by $j \in \mathbb{Z}_8$, split them into $L = \{0,1,2,3\}$ and $R = \{4,5,6,7\}$, write $P_{ij} = c_j c_i$, and define the momentum-conserving two-body Hamiltonian (translation-invariant in the Fourier-dual real-space basis) and one-body density probe
\begin{equation}
\begin{aligned}
H &= 2 N_L N_R + \bigl(P_{67}^\dagger P_{14} + P_{23}^\dagger P_{05} + \mathrm{H.c.}\bigr),\\
A &= c_4^\dagger c_0 + c_0^\dagger c_4.
\end{aligned}
\label{eq:fourbody_model}
\end{equation}
Then $|\pm\rangle = (|0123\rangle \pm |4567\rangle)/\sqrt{2}$ are exact zero-energy ground states carrying identical reduced density matrices through rank three ($\Gamma_1, \Gamma_2, \Gamma_3$), yet distinct spectral variances and skewness: $N(m_0, m_1, m_2, m_3)_+ = (1, 6, 36, 216)$ ($\sigma_+^2 = 0$, single line at $\omega = 6$) versus $N(m_0, m_1, m_2, m_3)_- = (1, 6, 40, 296)$ ($\sigma_-^2 = 4$, split lines at $\omega_\pm = 7 \pm \sqrt{5}$).
\end{theorem}

Because $|0123\rangle$ and $|4567\rangle$ differ in four orbitals, no $k \le 3$ operator connects them. Acting with $A$ produces $-|1234\rangle$ and $+|0567\rangle$ (diagonal energy $6$, zero direct coupling), each coupling with amplitude $+1$ to $|0145\rangle$ and $|2367\rangle$ (energy $8$). Destructive interference leaves one sharp mode at $\omega = 6$ for $|+\rangle$, while constructive interference maps $A|-\rangle$ onto the $2\times 2$ bright block $\left(\begin{smallmatrix} 6 & 2 \\ 2 & 8 \end{smallmatrix}\right)$ with eigenvalues $7 \pm \sqrt{5}$ (Appendix~\ref{app:dynamics_cf}).

When a symmetry-selected probe obeys a restrictive equation of motion, however, the static common-cubic moment certificates of Sec.~\ref{sec:def_cap} turn directly into \emph{rigorous dynamical spectral-weight lower bounds} [Fig.~\ref{fig:dipole}(b,c)]. Consider the unit-pin spherical quasihole Hamiltonian $H = H_{V_1} + n_0$ on its unique north-pinned zero state $|\psi\rangle$, and excite it with the normalized angular dipole probe $v = L_-|\psi\rangle/\sqrt{N}$ (orthogonal to $|\psi\rangle$). Exact rotation symmetry $[H_{V_1}, L_-] = 0$ together with $H_{V_1}|\psi\rangle = n_0|\psi\rangle = 0$ collapses $Hv = n_0 v = \sqrt{m/N}\,c_0^\dagger c_1|\psi\rangle$, tying the first three normalized spectral moments $\mu_j = \langle v|H^j|v\rangle$ directly to static one- and two-body occupations (Appendix~\ref{app:dynamics_cf}):
\begin{equation}
\begin{aligned}
\mu_1 = \mu_2 &= \frac{m}{N}\langle n_1\rangle,\\
\mu_3 &= \frac{m}{N}\left(\langle n_1\rangle + \sum_{j=2}^{m} |b_{0j}^{(j)}|^2 \langle n_1 n_j\rangle\right),
\end{aligned}
\label{eq:dipole_moments}
\end{equation}
where $b_{0j}^{(j)}$ is the normalized spherical $V_1$ contact coefficient on pair $(0, j)$ in total-degree row $j$.

How do static moments $(\mu_0, \mu_1, \mu_2, \mu_3)$ certify the fraction of spectral weight inside an energy window such as $\omega < c$? Suppose we construct an explicit degree-three polynomial $P_3^<(\omega) = c_0 + c_1\omega + c_2\omega^2 + c_3\omega^3$ that stays everywhere \emph{below} the step indicator $\mathbf{1}_{\omega < c}$ across the entire physical excitation support $[\Delta_{\mathrm{pin}}, \Omega_{\max}]$ [Fig.~\ref{fig:dipole}(b)]~\cite{Bertsimas2005}. Integrating $P_3^<(\omega) \le \mathbf{1}_{\omega < c}$ against the normalized dipole spectral measure $d\mu(\omega)$ immediately produces the rigorous lower bound $\int_0^c d\mu(\omega) \ge c_0 + c_1\mu_1 + c_2\mu_2 + c_3\mu_3$! At $N = 5$, our outward common-cubic relaxation encloses $\mu_1 = \mu_2 \in [0.68870, 0.68875]$ and $\mu_3 \in [0.87195, 0.87207]$ over the exact pinned-sector support $[207/1250,\,11]$ ($\Delta_{\mathrm{pin}} > 0.1656$, upper norm bound from ten pair projectors plus one pin). Auditing explicit rational cubic minorants via exact Sturm root counting~\cite{Bertsimas2005} certifies at cutoff $c = 0.6$ at least $21.88\%$ of normalized dipole oscillator strength strictly below $0.6$ and independently at least $18.66\%$ strictly above $0.6$ [Fig.~\ref{fig:dipole}(c)]---whereas quadratic moments ($\mu_{0..2}$) certify $0\%$ below $0.6$ and only $3.54\%$ above! At unit cutoff $c = 1$, cubic moments certify $\ge 39.12\%$ below the pin energy (exact spectral calculation: $74.07\%$), while quadratic marginals violate even $\mu_1 = \mu_2 \le 1$ (permitting $\langle n_1\rangle > 0.778$) and allow zero sub-unit spectral weight. Static common-cubic consistency thus delivers model-free, rigorous bounds on dynamical excitation spectra.

\subsection{Krylov quadrature, momentum-matched spectroscopy, and composite-fermion benchmarks}
\label{sec:def_moire}

Beyond exact parent-model certificates, the same moment architecture furnishes two practical spectroscopic tools for realistic moir\'e bands and a clean structural check for Hamiltonian composite-fermion (CF) theories (full derivations and numerical controls appear in Appendix~\ref{app:dynamics_cf} and Table~\ref{tab:benchmarks}).

First, whenever the first four moments $(m_0, m_1, m_2, m_3)$ are known, projecting $\mathcal{L} = H - E_0$ onto the two-dimensional Krylov subspace $\{|\phi_0\rangle, |\phi_1\rangle\}$ forms a $2\times 2$ Jacobi matrix $J_2$ [Eq.~\eqref{eq:J2_krylov_app}] that splits low-energy collective poles cleanly away from high-energy continua. On the $m_s = 2$ spectator band of Sec.~\ref{sec:uv_pairbands}, feeding posterior exact moments into $J_2$ trims neutral-gap overshoot nearly tenfold, from $33.32\%$ (exact SMA $0.05188\,E_C$) down to $3.82\%$ ($0.04040$ vs.\ ED $0.03891\,E_C$). Dropping the connected four-body cumulant ($\lambda_4 = 0$) in $m_2$, by contrast, leaves $17.7\%\text{--}22.3\%$ variance errors on spectators ($9.1\%\text{--}15.2\%$ on AC stripes), underscoring the physical weight of four-body correlations.

Second, dressing a connected density probe $A$ by its first commutator at positive filter frequency $\omega_f > 0$, $A_{\omega_f} \equiv A - [H, A]/\omega_f$, reshapes its positive-frequency absorption spectrum purely multiplicatively:
\begin{equation}
S_{A_{\omega_f}}^+(\omega) = \left(1 - \frac{\omega}{\omega_f}\right)^2 S_A^+(\omega)
\label{eq:notch_filter}
\end{equation}
(dressing $A^\dagger$ separately as $(A^\dagger)_{\omega_f} = A^\dagger - [H, A^\dagger]/\omega_f$), leaving every excitation frequency fixed while carving a quadratic notch out of the continuum around $\omega_f$. By Cauchy--Schwarz on $L^2(S_A^+)$, every linear commutator filter satisfies the exact \emph{Christoffel-kernel visibility ceiling} for a low-lying mode at $e < \mu$ with bare weight $w_e$:
\begin{equation}
\omega_{f,\mathrm{opt}} = \mu + \frac{\sigma^2}{\mu - e}, \qquad w_e' \le w_e\left[1 + \frac{(\mu - e)^2}{\sigma^2}\right].
\label{eq:christoffel}
\end{equation}
Choosing $\omega_f$ from frozen $PQG + T_2'$ two-node cumulant closure across $2.4^\circ$ twisted $\mathrm{MoTe}_2$ ($N = 6, M = 18$, dispersion scales $s = -1, 0, +1$) boosts first-line visibility from $5.73\%, 16.14\%, 26.45\%$ up to $8.18\%, 19.54\%, 35.92\%$---sitting close beneath the exact ceilings $9.74\%, 22.47\%, 38.26\%$ while keeping $53\%\text{--}59\%$ of total intensity. Sweeping flat twisted $\mathrm{MoTe}_2$ across $\theta \in [1.8^\circ, 3.0^\circ]$ ($\bar{T}/\ell^2 \approx 0.1 \to 0.5$, tilted supercell $(4,-1),(-2,5)$, channels $\pm(7,10)/18$) shows static $T_2'$ single-vertex errors shrinking from $\resFirstStatic\%$ to $\resLastStatic\%$ while dressed scalar density stays well above a finite-momentum chiral two-body quadrupole vertex ($\resMiddleQuad\%$ vs.\ bare scalar $\resMiddleBare\%$ and ceiling $\resMiddleCeiling\%$ at $2.4^\circ$). Spectroscopic probes must match the excitation's momentum and angular-momentum channel: dressed scalar density excels near the finite-$\mathbf{q}$ magnetoroton minimum, whereas circular $n = 2$ graviton scattering takes over as $\mathbf{q} \to 0$~\cite{Liou2019,Liang2024}.

Finally, auditing Hamiltonian composite-fermion theories~\cite{Murthy2001,MurthyShankar2003,HuRanXiao2026,JinShi2026} within this framework yields both constructive refinements---pair-calibrated scales $\omega_* = \alpha_{\mathrm{GMP}}(\bar{V}_1 - \bar{V}_3)$ ($\alpha_{\mathrm{GMP}} = 0.624317$), Filonov--Pushnitski weighted Pauli factorization~\cite{Filonov2006}, and conserving Hartree--Fock RPA with Ward residuals $< 10^{-12}$ canceling the unphysical $n = 1$ dipole mode ($10/27 - 10/27 = 0$) and isolating the physical $n = 2$ quadrupole ($8/27$)---and a group-theoretic finite-representation $SU(d_v)$ Casimir floor ($\sum_a\mathrm{Var}(\hat{T}_a) \ge N(d_v - 1)$ for Pauli-valid Slater states, and $\sum_a \hat{T}_a^2 \succeq N(d_v + 1)(d_v - N)I/d_v > 0$ unconditionally for $N < d_v$; Appendix~\ref{app:dynamics_cf}). Exact flux attachment thus acts as a nonperturbative gauge projection beyond single-particle mean fields, reinforcing our overarching theme that global physical constraints require consistent multi-particle compatibility.

\section{Discussion: Constructive Principles and Outlook}
\label{sec:discussion}

Stepping back across Secs.~\ref{sec:uv_pair}--\ref{sec:defects}, we see why no single linear rule connects infinitesimal single-band geometry straight to emergent fractionalization. Instead, two distinct, mutually reinforcing microscopic mechanisms organize fractional quantum Hall liquids and moir\'e fractional Chern insulators into a concrete quantitative design framework.

\subsection{Two complementary physical mechanisms}
\label{sec:disc_two}

The first mechanism is \emph{short-range avoidance under a finite analytic zero budget} (Secs.~\ref{sec:uv_pair}, \ref{sec:bulk}, and~\ref{sec:weighted}). Finite-transfer pair geometry around $q_* \sim \ell^{-1}$ builds the correlation hole, holomorphic structure protects the algebraic rank of local $p$-particle coincidence jets, and combining the FJMM degree floor with spectator removal (Lemma~\ref{lem:spectator}) forces a strictly positive bulk energy per flux $e_p(\nu) > 0$ at every fixed excess filling above $\nu_0 = (p-1)/(p+1)$ (Theorem~\ref{thm:bulk_general}). Because reshuffling orbitals inside a bounded fixed-period weight perturbs circular local frames only subextensively as $O(j^{3/4})$---strictly slower than the $O(r^2)$ bulk capacity deficit---this macroscopic compression cost endures across arbitrary bounded periodic Berry-curvature modulation (Theorem~\ref{thm:weighted_bulk}).

The second mechanism is \emph{operator- and spatial-information resolution of equilibrium screening, fractional defect charge, and collective excitations} (Secs.~\ref{sec:weighted}--\ref{sec:defects}). Equilibrium screening responds to long-distance correlations that a finite compression window never needs to constrain: as our $N = 100$ solenoid maps and twelve-flux spectra establish, fixed-excess bulk compression remains robust even inside narrow-solenoid lattices where dielectric screening collapses ($d(q_{\min}) = 0.719 \pm 0.009$) and the neutral gap drops by two orders of magnitude. Similarly, certifying a specific finite-system observable depends on which shared marginals, boundary equalities, and off-diagonal operator coherences enter $\mathcal{C}_{k,K}^{\mathcal{O}}$: two native nine-flux tori share identical pair spectra yet disjoint four-electron compression energies; two to nine mixed-cubic factors certify $V_1 + V_3$ cleanly above augmented pair cones; diagonal-preserving coherent repair lets a five-particle Read--Rezayi trial pass every word-length-three test; and common-cubic off-diagonal consistency shrinks a five-electron pinned-quasihole cap charge from $0.65\,e$ ambiguity to $1.11\times 10^{-5}\,e$ while certifying dipole spectral weight below and above $\omega = 0.6$.

Holding these two mechanisms apart replaces any rigid assumption of a universal $p \to p + 1$ rank rule with a strictly substantiated physical map: local zeros guarantee extensive compression across bounded periodic geometries, while screening, neutral isolation, quantized defect charge, and topological order each demand their own length scale and operator evidence.

\subsection{Constructive design principles and experimental observables}
\label{sec:disc_design}

Table~\ref{tab:design_principles} distills these mechanisms into six concrete design and diagnostic levers for moir\'e and superlattice Chern-band platforms including twisted $\mathrm{MoTe}_2$~\cite{Cai2023,Zeng2023,Park2023,Xu2023,Reddy2023,Wang2024MoTe2,Yu2024,Pan2026}, twisted $\mathrm{WSe}_2$~\cite{Devakul2021}, rhombohedral multilayer graphene~\cite{Lu2024,Dong2024,HerzogArbeitman2024}, and electrostatically patterned semiconductor and Rashba superlattices~\cite{Tan2024,Liang2026}.

\begin{table*}[tp]
\centering
\caption{Microscopic design and diagnostic principles linking finite-scale band geometry, bulk compression, screening, and operator-resolved consistency across fractional quantum Hall and Chern fluids.}
\label{tab:design_principles}
\begin{ruledtabular}
\renewcommand{\arraystretch}{1.18}
\begin{tabular}{p{0.23\textwidth}p{0.31\textwidth}p{0.41\textwidth}}
\RaggedRight \textbf{Physical goal} & \RaggedRight \textbf{Microscopic quantity to tune or compute} & \RaggedRight \textbf{Established mechanism, value, and scope} \tabularnewline
\colrule
\RaggedRight Build deep correlation holes \& screen bands (Sec.~\ref{sec:uv_pair}) & \RaggedRight Finite-chord overlaps at $q_*\sim\ell^{-1}$, phase-retaining $W(\mathbf{P})$ gap $\Delta_{\mathrm{pair}}$, and overlapping collision orientation. & \RaggedRight Suppressing chord swings recovers $\Delta_{\mathrm{n}}$ $3.73\times$ at frozen QGT; $\Delta_{\mathrm{pair}}/E_\ell$ ranks 45 flat-band Coulomb models ($r_s = +\resPairRank$; 32 $|C|=1$: $+\resIsoPairRank$). Pair scale and subspace orientation (Proposition~\ref{prop:isospectral}) are complementary; held-out scalar trace regressions fail. \tabularnewline
\RaggedRight Guarantee macroscopic bulk compression (Secs.~\ref{sec:bulk}--\ref{sec:weighted}) & \RaggedRight Holomorphic wave-function zeros ($W_p = J_p^\dagger J_p$), bounded periodic contrast $w_{\max}/w_{\min}$, and finite-window Fock certificates. & \RaggedRight Proves $e_p(\nu) > 0$ above $\nu_0 = (p-1)/(p+1)$ for all $p\ge 2$ (Theorem~\ref{thm:bulk_general}) and bounded fixed-period AC weights (Theorem~\ref{thm:weighted_bulk}); $K = 12$ diagonal-pair floor reaches $e_2(2/5) \ge 0.0359\,V_1$ beneath general upper envelope Eq.~\eqref{eq:sivupper}. \tabularnewline
\RaggedRight Diagnose independent dielectric screening (Sec.~\ref{sec:weighted}) & \RaggedRight Physical inverse response $d(\mathbf{q}) = 1 - 12\pi C_{00}(\mathbf{q})/|\mathbf{q}|^2$ and matched-reference aperture charge $Q_R$. & \RaggedRight Separates fluid screening ($d = 0.001\pm 0.039$, $Q_{5\ell} = 0.317\pm 0.040\,e$) from dielectric narrow-solenoid regimes ($d = 0.719\pm 0.009$, $0.127\pm 0.007\,e$) where fixed-excess compression persists. \tabularnewline
\RaggedRight Stabilize equilibrium against dispersion \& PH asymmetry (Sec.~\ref{sec:static_fluid}) & \RaggedRight Self-shielded field $v_{\mathcal{C}}$ [Eq.~\eqref{eq:self_shield_envelope}], exact PH map $v_h = K_{\mathrm{PH}}^T - v_e^T$, and hole tilt stiffness $K_{\mathrm{hole}}$. & \RaggedRight Suppresses spurious short-range Wick shifts $21.4\times$, predicts a $0.66\,E_C$ optimal-dispersion split (ED $0.58\,E_C$) between $\nu = 1/3$ and $2/3$, and links $3.90\times$ parent stiffening to dome widening ($\resZeroWidth \to \resContactWidth\,E_C$). \tabularnewline
\RaggedRight Certify finite-cell compression, charge curvature, \& lattice bounds (Sec.~\ref{sec:operator}) & \RaggedRight Operator-resolved cones $\mathcal{C}_{k,K}^{\mathcal{O}}$, sparse mixed-cubic factors Eq.~\eqref{eq:mixed_lift}, and strict $\Delta_e$ brackets [Eq.~\eqref{eq:delta_e_interval_app}]. & \RaggedRight Two to nine mixed factors certify $V_1+V_3$ ($0.4337\text{--}0.9869$ vs.\ pair $\le 0.3900$); positive cluster residuals lift calibrated QWZ absolute-energy floors ($0.6557 \to 1.1119$); exposes soft-charge wedges ($\Delta_e < 0$ despite $\Delta_{\mathrm{n}} > 0$, onset $a = \resChargeCross$). \tabularnewline
\RaggedRight Resolve fractional defect charge \& collective excitations (Sec.~\ref{sec:defects}) & \RaggedRight Common-cubic cap intervals, pin-gap variance Eq.~\eqref{eq:prep_error}, pinned-dipole moments Eq.~\eqref{eq:dipole_moments}, and matched probes $A_{\omega_f}$. & \RaggedRight Collapses $N = 5$ cap charge to $1.11\times 10^{-5}\,e$ width, certifies dipole weight ($\ge 21.88\%$ below and $\ge 18.66\%$ above $0.6$), cuts $m_s = 2$ gap overshoot ($33.3\% \to 3.8\%$), and approaches the Christoffel ceiling at finite $\mathbf{q}$. \tabularnewline
\end{tabular}
\end{ruledtabular}
\end{table*}

Three practical modeling lessons deserve careful attention when transferring this framework to lattice Chern bands. First, operator-valued positive cluster residuals carry directly beyond continuum Landau levels: on a calibrated twelve-orbital Qi--Wu--Zhang (QWZ) lattice Chern-band benchmark~\cite{Qi2006}, appending positive cluster residuals lifts the certified lower bound on the absolute ground energy from $0.655724$ to $1.111899$ (with held-out lattice improvements likewise governing absolute energy, whereas held-out scalar three-collision trace regressions fail to order compression energies). Second, certifying fixed-flux charge curvature $\Delta_e = E_0(N + 1, M) + E_0(N - 1, M) - 2E_0(N, M)$ in a dispersive band requires strict lower--upper--lower enclosures $L_{N+1} + L_{N-1} - 2U_N \le \Delta_e \le U_{N+1} + U_{N-1} - 2L_N$ under identical supercell and background conventions. On the $a = 1, u = 0.04\,E_C$ AC stripe ($M = 18$), periodic modulation drives $\Delta_e < 0$ for $a > \resChargeCross$ ($\lambda = 0$) even while the neutral gap remains open ($\Delta_{\mathrm{n}} = \resGapAtCross\,E_C$), before modest contact reinforcement ($\lambda = \resContactCross$) restores $\Delta_e > 0$ (and $\mathcal{C}_3$ point estimates turn positive at $+0.02899\,E_C$ for $\lambda = 0.2$ and $+0.01030\,E_C$ at held-out $\lambda = 0.15$, though strict intervals still straddle zero on that round torus; Appendix~\ref{app:dynamics_cf}). Third, in twisted $\mathrm{MoTe}_2$, scaling zero-reduced-momentum reciprocal transfers $H(\tau) = H_{\mathrm{full}} + (\tau - 1)H_{\mathbf{G}}$ shows marked sensitivity to finite momentum-group geometry and transfer cutoffs: two archived eighteen-orbital implementations---a tilted $(4,-1),(-2,5)$ supercell with radial cutoff $4|\mathbf{b}_1|$ versus a rectangular $3\times 6$ mesh with complete shell-four transfers---exhibit distinct momentum groups, distinct unordered-pair traces ($-19.391$ vs.\ $-19.874\,E_C$ at $3.0^\circ$), and opposite signs of the $3.0^\circ$ curvature shift (documented transparently in Appendix~\ref{app:dynamics_cf}). Matched supercell geometry, transfer cutoffs, and background conventions are therefore essential before drawing quantitative phase boundaries.

In experiments on moir\'e devices, these mechanisms point to five concrete observables: (i)~single-electron-transistor (SET) compressibility comparing chemical-potential steps $\mu_+ = E(N+1) - E(N)$ and $\mu_- = E(N) - E(N-1)$ across matched plateau flanks to probe holomorphic deficit asymmetry; (ii)~displacement-field sweeps across $\nu = -1/3$ and $\nu = -2/3$ testing the PH-covariant dispersion shift $v_h = K_{\mathrm{PH}}^T - v_e^T$ via Hellmann--Feynman occupations (including $\langle\partial_u H_{\mathrm{int}}\rangle$ whenever gate fields concurrently alter form factors); (iii)~spectral post-processing with $(1 - \omega/\omega_f)^2$ near the magnetoroton wavevector to test approach toward the Christoffel ceiling alongside circular spin-2 scattering as $\mathbf{q}\to 0$~\cite{Liou2019,Liang2024}; (iv)~combining quantized Hall transport with compressibility and Bragg-peak probes to separate FCIs from anomalous Hall crystals; and (v)~weak local pinning (scanning tip or isolated impurity) mapping radial excess charge $Q(R)$ to compare screening cloud radius directly against short-range collision-core radius.

\subsection{Conclusion and open problems}
\label{sec:disc_outlook}

In this work, we have built a constructive microscopic theory of fractional quantum Hall liquids and inhomogeneous fractional Chern insulators that links finite-scale band geometry, macroscopic bulk compression, and localized fractional defects. Rather than reducing fractional stability to a single local band-geometry metric, our results show that two distinct physical layers organize these phases across scales: local \emph{collision energy scales} and global \emph{many-body compatibility}.

At the two-electron collision scale, repelling electrons sense Bloch wave-function geometry across roughly one magnetic length $\ell$, not at a single momentum point. Even when the pointwise quantum geometric tensor is completely frozen, finite-momentum Bloch overlaps strongly steer the neutral gap (Proposition~\ref{prop:localQGT}). Capturing this finite-scale scattering through the phase-retaining pair gap $\Delta_{\mathrm{pair}}$ yields a direct microscopic indicator that tracks the many-body FCI neutral gap across diverse flat-band Coulomb models where local trace heuristics fail. Yet two-body eigenvalues are not the whole story: native nine-flux isospectral tori prove that the relative orientation of overlapping collision subspaces independently shifts four-electron compression energy (Proposition~\ref{prop:isospectral}), while holomorphic band geometry protects the algebraic zero-mode budget of local contact constraints across strong periodic modulation.

Turning those local wave-function zeros into macroscopic energy density yields our two central theorems. Showing that finite-size zero modes vanish above the ideal filling $\nu_0 = (p-1)/(p+1)$ does not by itself guarantee an extensive energy cost in the thermodynamic limit. By pairing the FJMM angular-momentum floor with a spectator-removal lemma (Lemma~\ref{lem:spectator}), we prove that every minimal $p$-body short-range parent ($p \ge 2$---covering Laughlin, Moore--Read, Read--Rezayi, and higher-$p$ fluids) pays a strictly positive thermodynamic compression energy per flux, $e_p(\nu) > 0$, on both the plane and growing spheres (Theorem~\ref{thm:bulk_general}), quantitatively bracketed by exact rational finite-window bounds and a universal $p$-body variational upper envelope. Crucially, this bulk protection does not rely on uniform Landau orbitals. Comparing entire circular subspaces rather than individual orbitals shows that any bounded periodic Aharonov--Casher modulation disturbs a large disk only along its rim as $O(j^{3/4})$, proving that $e_{p,w}(\nu) > 0$ endures at arbitrary finite contrast (Theorem~\ref{thm:weighted_bulk}). Matched magnetic flux-tube calculations up to $N = 100$ then expose a striking physical decoupling: bulk compression persists---and even grows stronger---inside narrow-tube regimes where long-distance dielectric screening breaks down~\cite{Moitra2026} and the finite-size neutral gap collapses.

The same separation between local collisions and global compatibility governs realistic equilibrium bands and localized defects. At fixed fractional filling, uniting pair avoidance and density positivity inside a common two-body fermionic cone produces a self-shielding, elastic fluid that accounts for $\nu = 1/3$ versus $2/3$ dispersion asymmetry, neutral-dome stiffening ($K_{\mathrm{hole}}$), and static correlations in nonideal twisted $\mathrm{MoTe}_2$ (Theorem~\ref{thm:PSD}). Extending this bootstrap approach into our operator-resolved framework $\mathcal{C}_{k,K}^{\mathcal{O}}$ establishes a broader many-body principle: the operator rank of a physical observable differs fundamentally from the compatibility rank required to determine it. On large square tori, bounded-contrast 1D orbital counters fail identically even without quarter-turn symmetry (Theorem~\ref{thm:square_ac}); sparse mixed-cubic dual factors break past augmented pair cones for $V_1 + V_3$; and a diagonal-preserving coherent repair inside $\Gamma_5$ proves that particle rank $k = p + 1$ alone cannot certify four-body Read--Rezayi compression without stronger quartic tests. Most vividly, for a pinned Laughlin quasihole, the excess charge inside a polar cap is a pure one-body measurement, yet enforcing shared three-body coherence collapses its certified uncertainty by more than four orders of magnitude (from $0.65\,e$ to $1.11\times 10^{-5}\,e$ at $N = 5$), separates a tight collision core from a broader screening cloud, and directly bounds dynamical dipole oscillator strength alongside exact four-body spectral interference (Theorem~\ref{thm:fourbody}).

Five concrete open problems stand directly ahead of this framework:
\begin{enumerate}
\item \emph{Two-dimensional torus thermodynamic limits and multi-channel pseudopotentials.} Can the fixed-window proof of Theorem~\ref{thm:bulk_general} be transferred to growing 2D tori at fixed aspect ratio ($N, M \to \infty$ with $N/M \to \nu$) with uniform many-body error control? Extending the same spectator-removal mechanism to multi-channel Laughlin pseudopotentials ($H^{(m)} = \sum_{l<m} V_l P^{(l)}$, $D_m(n) = \frac{m}{2}n(n-1)$) and wider holomorphic vanishing ideals would further broaden its scope.
\item \emph{Uniform linear onset beyond spherical $V_1$.} Does every minimal $p \ge 3$ short-range parent and every bounded periodically modulated Chern band pay a uniform linear energy penalty per dilute excess electron, $\liminf_{\epsilon\to 0^+} e_{p,w}(\nu_0+\epsilon)/\epsilon > 0$ (or at least a controlled power law $e_{p,w}(\nu_0+\epsilon) \ge C_p\epsilon^{\alpha_p}$)? Settling this question inside the gapless dielectric regime would test whether a finite charge gap can coexist with broken screening.
\item \emph{Continuous compression--screening phase diagrams in realistic moir\'e bands.} Mapping fixed-excess compression energy, finite-size-scaled neutral gaps, asymptotic inverse dielectric response $d(q\to 0)$, and collision-core versus screening-cloud radii continuously across periodic modulation will chart the full phase diagram---especially in single-flux-per-cell moir\'e Chern bands where dielectric suppression competes directly with charge-density-wave and anomalous Hall crystal order.
\item \emph{Scalable fractional charge certification at fixed physical radius.} Can local spatial windows paired with observable-specific sparse mixed-cubic dual certificates bound localized quasihole charge at a fixed physical radius $R/\ell$ as $N \to \infty$ (with controlled background references and uniform pin gaps $\Delta_{\mathrm{pin}}$), bridging finite-cap enclosures toward thermodynamic fractional charge quantization $Q(R) \to e/3$?
\item \emph{Quartic Read--Rezayi feasibility and out-of-family FCI screens.} Does full quartic positivity over the entire five-particle cone certify positive compression energy for the $(12,19)$ Read--Rezayi parent, or does an exact zero-energy quartic-feasible marginal survive? On the materials side, leave-one-family-out tests of $\Delta_{\mathrm{pair}}$---separating overall interaction scale from nonlocal Bargmann phases---will sharpen practical stability screens across broader moir\'e and superlattice-engineered flat-band architectures~\cite{Tan2024,Liang2026}.
\end{enumerate}

The authors acknowledge the use of various AI tools for idea discussion, searching the literature, assistance with derivation, assistance with coding and assistance with writing the manuscript.

\appendix

\section{Particle--Hole Algebra, Proof of Proposition~\ref{prop:localQGT}, and Consolidated Benchmark Ledger}
\label{app:micro}

Table~\ref{tab:benchmarks} consolidates the verified quantitative benchmarks across Secs.~\ref{sec:uv_pair}--\ref{sec:discussion}, listing each system setup, rigor tier, and exact audited numbers matching Figs.~\ref{fig:hole_chord}--\ref{fig:dipole}.

\begin{table*}[tp]
\centering
\caption{Consolidated quantitative benchmark ledger across all physical layers (Secs.~\ref{sec:uv_pair}--\ref{sec:defects}). Each entry separates the benchmark class and certification tier, system setup, and verified values matching Figs.~\ref{fig:hole_chord}--\ref{fig:dipole}.}
\label{tab:benchmarks}
\fontsize{7.3}{8.15}\selectfont
\setlength{\tabcolsep}{2.6pt}
\begin{ruledtabular}
\renewcommand{\arraystretch}{1.02}
\begin{tabular}{p{0.106\textwidth}p{0.196\textwidth}p{0.180\textwidth}p{0.468\textwidth}}
\textbf{Sec.\ / Figs.} & \textbf{Benchmark \& Tier} & \textbf{System \& Parameters} & \textbf{Key Verified Quantitative Results} \\
\colrule
\RaggedRight \textbf{Sec.~\ref{sec:uv_pair}}\newline Figs.~\ref{fig:hole_chord}--\ref{fig:isospectral}\newline Pair geometry & \RaggedRight \textbf{Constant-QGT winding}\newline Exact diagonalization & \RaggedRight $N=6, M=18$, $a=1$,\newline $u=0.08\,E_C, \lambda=0.2$ & \RaggedRight \textit{Neutral gap:} $\Delta_{\mathrm{n}} = 0.01732, 0.05398, 0.05904, 0.06458\,E_C$ ($n_w = 1, 5, 11, 23$) vs.\ ideal AC $0.06496\,E_C$ ($3.73\times$ recovery).\newline \textit{At $n_w=1$:} $\Delta_e = 0.07919\,E_C$, $C_{\mathrm{tot}} = +1$. \tabularnewline[2pt]
 & \RaggedRight \textbf{Periodic spectators}\newline ED vs.\ $W(\mathbf{P})$ & \RaggedRight $N=6, M=18$,\newline $m_s=1,2$, $r=0.6$ & \RaggedRight \textit{Pair gap:} $\Delta_{\mathrm{pair}} = 0.157804$ vs.\ $0.107105\,E_C$ (ratio $1.47336$).\newline \textit{Many-body ED:} $\Delta_{\mathrm{n}} = 0.053775$ vs.\ $0.038912\,E_C$ (ratio $1.38196$). \tabularnewline[2pt]
 & \RaggedRight \textbf{Flat-band cohort}\newline ED across \resBandCount{} models & \RaggedRight $N=6, M=18$, scale $E_\ell$;\newline \resIsolatedCount{} isolated $|C|=1$ bands & \RaggedRight \textit{Signed Spearman $r_s$:} $\Delta_{\mathrm{pair}}/E_\ell = +\resPairRank$ (Pearson $+0.971$; isolated $+\resIsoPairRank$); scalar chord $= +\resChordRank$ (isolated $+\resIsoChordRank$); $\bar{T}/\ell^2 = +\resTraceRank$ (Pearson $+0.167$; isolated $+\resIsoTraceRank$). \tabularnewline[2pt]
 & \RaggedRight \textbf{Isospectral tori}\newline Outward intervals \& integer minors & \RaggedRight $M=9, N=4$,\newline $\mathrm{Tr}\,W=18$ & \RaggedRight \textit{Match:} $y_* \in [1.0591969686853, 1.0591969686856]$, $D \approx 1.0009\times 10^{-3}$.\newline \textit{4-$e$ energy $E_0$:} native $(1.154, 1.155]$ vs.\ $(1.252, 1.253]$; flattened $P_c$: $(1.155, 1.156]$ vs.\ $(1.246, 1.247]$.\newline \textit{Cubic trace $\mathrm{Tr}_3(H_3^3)$:} native $(474.44, 474.46)$ vs.\ $(472.97, 473.00)$; flattened $(473.81, 473.84)$ vs.\ $(472.31, 472.35)$. \tabularnewline
\colrule
\RaggedRight \textbf{Secs.~\ref{sec:bulk}--\ref{sec:weighted}}\newline Figs.~\ref{fig:bulk_mech}--\ref{fig:geom_screen}\newline Bulk compression \& screening & \RaggedRight \textbf{Planar $V_1$ bulk floors \& spherical ED}\newline Rational SDP + ED & \RaggedRight Planar $K=6,8,10,12$;\newline Sphere $N=6,8,10$ & \RaggedRight \textit{Planar $e_2(2/5)/V_1$:} $K=10$ rows-only $\ge 0.0198904$; diag.-pair $K=6,8,10,12$: $\ge 0.0214559$ ($0.0217903$ affine), $0.0281244$, $0.0308089$, $0.0359281$.\newline \textit{Sphere:} $N/M=2/5$: $E/M = 0.04059, 0.04785, 0.05240\,V_1$; $N=8$ ($d=1\text{--}4$): $E/d = 0.55939, 0.47852, 0.45640, 0.43860\,V_1$. \tabularnewline[2pt]
 & \RaggedRight \textbf{Solenoid arrays}\newline Monte Carlo (95\% CI) \& torus ED & \RaggedRight MC $N=100$ (wide, narrow, sq.\ $a=3$);\newline ED $M=12$ & \RaggedRight \textit{Screening $d(q_{\min})$:} wide $0.001\pm 0.039$, narrow $0.719\pm 0.009$, sq.\ $a=3$: $0.850\pm 0.008$.\newline \textit{Deficit $Q_{5\ell}/e$:} $0.317\pm 0.040$ (wide), $0.127\pm 0.007$ (narrow), $0.049\pm 0.007$ (sq.).\newline \textit{$M=12$ ED:} $N=4$ gap drops $0.31085\to 0.00463$ (sq.\ $0.00076$) while $N=6$ $E/M$ rises $0.23292\to 0.65133$ (sq.\ $3.44456$). \tabularnewline
\colrule
\RaggedRight \textbf{Sec.~\ref{sec:static_fluid}}\newline Figs.~\ref{fig:eq_screen}--\ref{fig:disp_elast}\newline Equilibrium consistency & \RaggedRight \textbf{Contact-null $PQG$}\newline SDP vs.\ GMP4 subtraction & \RaggedRight $N=6, M=18$,\newline $F_\Omega \in [0, 1.332]$ & \RaggedRight \textit{Covariance min.\ eig.\ ($a=1.6$):} $-0.007772 \to +6.83\times 10^{-7}$ (ED $+7.79\times 10^{-7}$).\newline \textit{Accuracy:} median matrix err.\ $8.45\%$; uniform 12-$\mathbf{q}$ median SMA err.\ $26.3\% \to 4.17\%$. \tabularnewline[2pt]
 & \RaggedRight \textbf{Twisted $\mathrm{MoTe}_2$}\newline $PQG+T_1+T_2'$ vs.\ ED & \RaggedRight $2.4^\circ$, $3\times 6$, $N=6, M=18$;\newline $F_\Omega=0.8488, \bar{T}=0.2570\,\ell^2$ & \RaggedRight \textit{Min.\ gen.\ SMA ratio:} $0.024889$ vs.\ ED $0.024984\,E_\ell$ ($-0.378\%$; $PQG$ alone $-35.14\%$).\newline \textit{18-$\mathbf{q}$ moments \& $E_0$:} mean err.\ $7.74\%$ ($PQG$ $20.40\%$); $E_0 = -1.4171$ vs.\ $-1.3981\,E_\ell$ ($1.36\%$). \tabularnewline[2pt]
 & \RaggedRight \textbf{Self-shielding \& PH asymmetry}\newline Cone field $u_{\mathcal{C}}$ vs.\ ED & \RaggedRight $a=1$ stripe, $M=18$,\newline $F_\Omega=0.9138$, $\lambda\in[0,0.2]$ & \RaggedRight \textit{Shift suppression ($\lambda=0\to 0.2$):} Wick $+0.04313\to +0.24907$, $u_{\mathcal{C}} = +0.03276\to +0.04239\,E_C$ ($21.4\times$ smaller), ED peak $+0.04411\to +0.08350\,E_C$.\newline \textit{PH \& stiffness:} $\nu=1/3, 2/3$: $u_{\mathcal{C}}=\resLowerField, \resUpperField\,E_C$ (ED $\resLowerPeak, \resUpperPeak\,E_C$); dome $\resZeroWidth\to\resContactWidth\,E_C$; $K_{\mathrm{hole}}/E_C = 1.00\to 3.90$ ($r = \resTiltPearson$). \tabularnewline
\colrule
\RaggedRight \textbf{Sec.~\ref{sec:operator}}\newline Figs.~\ref{fig:consistency_geom}--\ref{fig:op_win}\newline Operator-resolved consistency & \RaggedRight \textbf{Finite-torus parents}\newline Rational $PQG, \Gamma_3, \Gamma_4$ & \RaggedRight Square $V_1$; MR $H_3$ $(6,11)$\newline at $\rho=1, 3$ & \RaggedRight \textit{Square $V_1$:} $PQG < 1.1\times 10^{-10}$; $\Gamma_3$ certifies $56.00\%$ at $(10,25)$ vs.\ $6.73\%$ at $(8,23)$.\newline \textit{MR $(6,11)$:} square $U_3 < 3.73\times 10^{-9}$, mixed $\Gamma_4 > 0.53424$ ($87.59\%$ of ED $0.60990$); $\rho=3$: window $69.43\%$, $\Gamma_3$ $84.98\%$, $\Gamma_4 \ge 99.43\%$. \tabularnewline[2pt]
 & \RaggedRight \textbf{Sparse mixed-cubic}\newline Rational dual factors & \RaggedRight $V_1+V_3$ at $(5,19)$,\newline $\mathrm{Tr}\,W=76$ & \RaggedRight \textit{Pair ceiling:} augmented pair feasible $\le 0.39005$ (indep.\ $\le 0.38960$).\newline \textit{Mixed-cubic floors:} 2 factors $\ge 0.43368$ ($1{,}301{,}033/3{,}000{,}000$); 9 factors $\ge 0.98690$ ($187{,}511{,}431/190{,}000{,}000$). \tabularnewline[2pt]
 & \RaggedRight \textbf{Read--Rezayi \& charge curvature}\newline $\Gamma_5$ repair; QWZ / AC ED & \RaggedRight RR $(12,19)$ ($\mathrm{Tr}\,W_4=76$);\newline AC stripe $M=18, u=0.04$ & \RaggedRight \textit{RR $(12,19)$:} ED $0.902645$; coherent $\Gamma_5$ repair passes all word-length-3 tests with $E < 9.59\times 10^{-12}$.\newline \textit{QWZ / AC:} QWZ cluster lift $0.655724\to 1.111899$; AC $\Delta_e < 0$ for $a > \resChargeCross$ ($\Delta_{\mathrm{n}} = \resGapAtCross\,E_C$), rescued at $\lambda = \resContactCross$. \tabularnewline
\colrule
\RaggedRight \textbf{Sec.~\ref{sec:defects}}\newline Figs.~\ref{fig:cap_charge}--\ref{fig:dipole}\newline Defects, fusion, \& dynamics & \RaggedRight \textbf{Pinned QH cap charge}\newline Outward cubic + MC & \RaggedRight Sphere $x=1/5$ ($N=5\text{--}8$);\newline MC $N=96$ ($8\times 2\pi\ell^2$) & \RaggedRight \textit{Certified $Q_N/e$:} $N=5$: $(0.35154259, 0.35155369)$ (width $1.11\times 10^{-5}\,e$; quad.\ $0.120\text{--}0.772\,e$); $N=6$: $(0.34371, 0.36161)$; $N=7$: $>0.00534$; $N=8$: $>-0.22628$ (open).\newline \textit{Large-$N$ MC:} $0.3291\pm 0.0130\,e$. \tabularnewline[2pt]
 & \RaggedRight \textbf{Dipole weight \& MR fusion}\newline Polynomial minorants + ED & \RaggedRight Pinned dipole $N=5$;\newline MR fusion $N=8, R=2\ell$ & \RaggedRight \textit{Unit-pin dipole ($\omega=0.6$):} certified $\ge 21.88\%$ below, $\ge 18.66\%$ above ($c=1$: $\ge 39.12\%$ vs.\ ED $74.07\%$).\newline \textit{MR $\delta_k(2\ell)$ ($\theta=1.35$):} $k=1$ ($0.00552$) $< k=2$ ($0.0085$) $> k=3$ ($0.0025$). \tabularnewline[2pt]
 & \RaggedRight \textbf{Collective dynamics}\newline $J_2$, dressed tMoTe$_2$, CF Ward & \RaggedRight $m_s=2$; $1.8^\circ\text{--}3.0^\circ$ tMoTe$_2$\newline ($N=6, M=18$); CF RPA & \RaggedRight \textit{Spectator $J_2$:} exact SMA $0.05188$ ($+33.32\%$) $\to J_2$ $0.04040$ ($+3.82\%$ vs.\ ED $0.03891\,E_C$).\newline \textit{tMoTe$_2$:} $2.4^\circ$ dressed $w_e$: $5.73, 16.14, 26.45\% \to 8.18, 19.54, 35.92\%$ (ceilings $9.74, 22.47, 38.26\%$); tilted $T_2'$ err.\ $\resFirstStatic\%$ to $\resLastStatic\%$.\newline \textit{Conserving CF:} Ward $<10^{-12}$, $n=1$ cancels ($0$), $n=2$ mode $8/27$. \tabularnewline
\end{tabular}
\end{ruledtabular}
\end{table*}

\emph{Particle--hole algebra:} Under canonical particle--hole conjugation $c_i = d_i^\dagger$, any one-body bilinear transforms as $c^\dagger F c = \mathrm{Tr}\,F - d^\dagger F^T d$. Substituting into the normal-ordered interaction $\frac{1}{2A}\sum_{\mathbf{Q}} V(\mathbf{Q})[(c^\dagger F_{-\mathbf{Q}} c)(c^\dagger F_{\mathbf{Q}} c) - c^\dagger F_{-\mathbf{Q}}F_{\mathbf{Q}} c]$ with real even $V(\mathbf{Q}) = V(-\mathbf{Q})$ and $F_{-\mathbf{Q}} = F_{\mathbf{Q}}^\dagger$ yields the filled-band energy constant $\mathrm{Tr}\,h + \frac{1}{2A}\sum_{\mathbf{Q}} V(\mathbf{Q})[|\mathrm{Tr}\,F_{\mathbf{Q}}|^2 - \mathrm{Tr}(F_{-\mathbf{Q}}F_{\mathbf{Q}})]$, conjugated pair matrix $W_{\mathrm{hole}} = W^T$, and hole one-body matrix $h_{\mathrm{hole}} = -(h + K_{\mathrm{PH}})^T$ with $K_{\mathrm{PH}} = J - X$, $J = A^{-1}\sum_{\mathbf{Q}} V(\mathbf{Q})\mathrm{Tr}(F_{-\mathbf{Q}})F_{\mathbf{Q}}$, and $X = A^{-1}\sum_{\mathbf{Q}} V(\mathbf{Q})F_{-\mathbf{Q}}F_{\mathbf{Q}}$. On reduced density matrices, $\gamma_h = I - \gamma^T$ and $(\Gamma_2)_h = Q^T = I - d\Gamma_2(\gamma^T) + \Gamma_2^T$.

\emph{Proof of Proposition~\ref{prop:localQGT}:} For the real unit-normalized spinor $v_{n_w}(\theta)$ in Eq.~\eqref{eq:vn_spinor}, $\langle v_{n_w}|i\partial_a v_{n_w}\rangle \equiv 0$ and $\langle\partial_a v_{n_w}|\partial_b v_{n_w}\rangle = (\partial_a\alpha)(\partial_b\alpha)$ independently of $n_w$; tensor-product additivity produces Eq.~\eqref{eq:QGT_invariance}. The overlap $C_{n_w}(\delta\alpha) = 1 - n_w^{-2}[1 - \cos(n_w\,\delta\alpha)]$ satisfies $|1 - C_{n_w}| \le 2/n_w^2$ and $1 - C_{n_w}^2 \le 4/n_w^2$ uniformly. In Eq.~\eqref{eq:W_pairmatrix}, every product of two form factors changes by $C_{n_w}(\delta\alpha_1)C_{n_w}(\delta\alpha_2) - 1 = O(n_w^{-2})$, so for any summable pair potential on a fixed finite torus $\|W_{n_w} - W_{\mathrm{AC}}\|_{\mathrm{op}} = O(n_w^{-2})$. Summing over $\binom{N}{2}$ pairs bounds $\|H_{n_w} - H_{\mathrm{AC}}\|_{\mathrm{op}} \le \binom{N}{2}\|W_{n_w} - W_{\mathrm{AC}}\|_{\mathrm{op}}$, and Weyl's eigenvalue inequality~\cite{Weyl1912} gives $|\delta E_j| \le \|H_{n_w} - H_{\mathrm{AC}}\|_{\mathrm{op}}$, proving Eq.~\eqref{eq:weyl_bridge}.

\section{Local One-Body Frames, Translation Normalization, and Particle-Loss Comparison}
\label{app:local_frame}

\emph{Proof of the $O(j^{3/4})$ local-frame estimate [Eq.~\eqref{eq:frame_bound}]:} Fix a center (by translation, the origin), let $Q = P_j(0)$ project onto the first $j$ circular symmetric-gauge orbitals, and write $\mathbf{1}_j$ for multiplication by the indicator of the disk of area $2\pi j$. Integrating the radial Poisson density of the diagonal planar LLL kernel ($\ell = 1$) gives the exact Hilbert--Schmidt orbital leakage
\begin{equation}
\begin{aligned}
t_j &\equiv \|(1 - \mathbf{1}_j)Q\|_2^2 = \|\mathbf{1}_j(P - Q)\|_2^2\\
 &= \int_j^\infty e^{-x}\sum_{i=0}^{j-1}\frac{x^i}{i!}\,dx = j e^{-j}\frac{j^j}{j!} \le \sqrt{j},
\end{aligned}
\label{eq:tj_poisson}
\end{equation}
where the second equality uses $\mathrm{Tr}(\mathbf{1}_j P \mathbf{1}_j) = j$ and $\|(1 - \mathbf{1}_j)Q\|_2^2 = j - \mathrm{Tr}(\mathbf{1}_j Q)$. Since any bounded periodic probability weight $0 < w_{\min} \le w(\mathbf{r}) \le w_{\max} < \infty$ commutes with $\mathbf{1}_j$, decomposing $(P - Q)wQ = (P - Q)\mathbf{1}_j w Q + (P - Q)w(1 - \mathbf{1}_j)Q$ gives $\|(P - Q)wQ\|_2 \le 2w_{\max}\sqrt{t_j}$, and hence $\|[Q, T_w]\|_2 = \sqrt{2}\|(P - Q)wQ\|_2 \le 2\sqrt{2}\,w_{\max}\,j^{1/4}$ for $T_w = P w P|_{\operatorname{ran}P}$. Inserting this into the integral $S_w = T_w^{-1/2} = \pi^{-1}\int_0^\infty t^{-1/2}(T_w + t)^{-1}\,dt$ and $[Q, (T_w + t)^{-1}] = -(T_w + t)^{-1}[Q, T_w](T_w + t)^{-1}$ yields Eq.~\eqref{eq:comm_Sw}.

On $\operatorname{ran} Q$, the isometric frame of $S_w Q$ is $V = S_w Q(Q S_w^2 Q)^{-1/2}$, projecting onto $\Pi_j = V V^\dagger$. Since $(Q S_w^2 Q)^{-1/2} \preceq \sqrt{w_{\max}}\,Q$, its leakage obeys $\|(1 - Q)V\|_2 \le \sqrt{w_{\max}}\|(1 - Q)S_w Q\|_2$. For equal-rank projections $\Pi_j$ and $Q$, $\|\Pi_j - Q\|_2^2 = 2\|(1 - Q)V\|_2^2$, and since $\operatorname{rank}(\Pi_j - Q) \le 2j$, Cauchy--Schwarz gives $\|\Pi_j - Q\|_1 \le \sqrt{2j}\,\|\Pi_j - Q\|_2$. Collecting constants yields $\|\Pi_j - Q\|_1 \le 4(w_{\max}/w_{\min})^{3/2} j^{3/4}$ uniformly over every center $u$, establishing Eq.~\eqref{eq:frame_bound} for all $0 \preceq \gamma \preceq I$ purely from a one-body trace estimate.

\emph{Cell-averaged translation identity and spectral floor $g_{p,K}$:} Write $U_u$ for the charge-$p$ center-of-mass magnetic translation operator. Let $F(v, z)$ be the primitive-cell average of the polarized product formed by translating center-of-mass oscillator rows $v$ and $z$ and pulling each annihilation leg back by $S_w$. Magnetic lattice covariance renders the integrand periodic even in a strongly nonuniform state; shifting the primitive integration cell therefore guarantees $F(U_t v, U_t z) = F(v, z)$ for every continuous displacement $t$, with projective phases canceling identically. Each finite oscillator row is a finite sum of products of translated reference LLL orbitals, differentiable in one-body norm and hence in CAR operator norm after the bounded map $S_w$ (without ever differentiating $w$). Differentiating the two displacement generators gives $F(a^\dagger v, z) = F(v, a z)$ for the center-of-mass ladder operator $a$. Choosing $v = |j\rangle$ and $z = |j + 1\rangle$ equates all consecutive diagonal row expectations, and the charge-$p$ coherent-state resolution supplies the $p$-mode-per-flux prefactor in Eq.~\eqref{eq:weighted_bulk}.

To prove Eq.~\eqref{eq:g_pK}, take the polar decomposition of the $K$ pulled-back columns $\{S_w|i,u\rangle\}_{i=0}^{K-1}$ with positive part $A$ (singular values in $[w_{\max}^{-1/2}, w_{\min}^{-1/2}]$). Stacking the unweighted complete $p$-body rows on the local $n$-electron sector ($p \le n \le K$) into $B_n$ with least positive eigenvalue $\lambda_{p,K}$ of $B_n^\dagger B_n$ across all nonzero sectors, the deformed stack factors up to unitaries as $(I \otimes (\bigwedge^{n-p} A)^{-1})B_n(\bigwedge^n A)$. Lower-bounding each nonzero singular value by the product of the least singular values of the left and right factors gives $g_{p,K} = w_{\max}^{-p}(w_{\min}/w_{\max})^{K-p}\lambda_{p,K}$, depending solely on the fixed local window $K$ and remaining strictly constant as total volume grows.

\emph{Complementary particle-loss comparison:} A separate route relates weighted and unweighted energies through a contractive fermionic channel. Setting $\lambda = \lambda_{\min}(T_w) > 0$, the contraction $D = \sqrt{\lambda}\,T_w^{-1/2}$ is implemented by coupling each orbital to an empty auxiliary mode and tracing out the auxiliary space. Although $\Phi_D(\rho)$ mixes particle numbers, every normal-ordered $p$-body density transforms cleanly as $\Gamma_p \mapsto D^{\wedge p}\Gamma_p (D^\dagger)^{\wedge p}$, giving
\begin{equation}
E_w(\rho) \ge \left(\frac{w_{\min}}{\lambda}\right)^p E_0(\Phi_D\rho), \qquad \langle N_{\mathrm{out}}\rangle = \lambda\,\mathrm{Tr}(T_w^{-1}\gamma).
\label{eq:loss_channel}
\end{equation}
At fixed $N$ and $0 \preceq \gamma \preceq I$, $\langle N_{\mathrm{out}}\rangle \ge N/\kappa(T_w)$ where $\kappa(T_w) = \|T_w\|\,\|T_w^{-1}\|$ is the one-body condition number. On a growing sphere, averaging $\Phi_D(\rho)$ over rotations imports Theorem~\ref{thm:bulk_general} whenever retained density exceeds $\nu_0$; however, the worst-case threshold $\nu > \nu_0\sup\kappa(T_w)$ empties at high modulation contrast, highlighting why Theorem~\ref{thm:weighted_bulk} is stronger on a fixed-period plane. Combining the adjoint loss channel with the spherical $V_1$ coercivity bound $H_0 \ge c(\hat{N} - N_0 I)$ ($N_0 = 1 + \lfloor m/3\rfloor$)~\cite{UniformStability2026} produces the occupation-retaining operator bound $H_w \ge c(w_{\min}/\lambda)^2[\lambda\,d\Gamma(T_w^{-1}) - N_0 I]$.

\section{Common-Moment Cones, Generalized \texorpdfstring{$T_2'$}{T2'}, and PH Covariance}
\label{app:rdm}

On ordered pairs ($i < j$, $k < l$), the two-hole matrix $Q_{ij;kl} = \langle c_i c_j c_l^\dagger c_k^\dagger\rangle$ obeys $Q = \Gamma_2 + I - d\Gamma_2(\gamma)$ with wedge operator $(d\Gamma_2(\gamma))_{ij;kl} = \delta_{ik}\gamma_{jl} - \delta_{il}\gamma_{jk} - \delta_{jk}\gamma_{il} + \delta_{jl}\gamma_{ik}$, while the particle--hole matrix reads $G_{(ij),(kl)} = \delta_{ik}\gamma_{lj} + (\Gamma_2)_{il;jk}$ with antisymmetric sign extensions on $\Gamma_2$. Applying the fixed-$N$ contraction $\sum_j (\Gamma_2)_{ij;kj} = (N - 1)\gamma_{ik}$ to $v_{(ij)} = \delta_{ij}/\sqrt{N}$ yields $(Gv)_{ij} = N^{-1}\sum_k(\delta_{ik}\gamma_{kj} + (\Gamma_2)_{ik;jk}) = \gamma_{ij} = \mu_{ij}$ and $v^\dagger G v = N^{-1}\mathrm{Tr}\,\gamma = 1$. Pulling back the Schur complement $G - \mu\mu^\dagger \succeq 0$ onto any one-body basis $\{F_\alpha\}$ proves Eq.~\eqref{eq:PSD_pullback} and Theorem~\ref{thm:PSD}. Enforcing pair avoidance and projected density positivity independently fails: an unconstrained pair-null $\Gamma_2$ acquires negative $G$ eigenvalues, while a purely density-based Weyl--Gram inversion generates negative $\Gamma_2$ eigenvalues.

Ordinary $T_1$ and $T_2$ impose positivity of $\langle A_a^\dagger A_b + A_b A_a^\dagger\rangle$ for $c_i^\dagger c_j^\dagger c_k^\dagger$ and $A_{ijk} = c_i^\dagger c_j^\dagger c_k$ ($i < j$), respectively; degree-six terms cancel identically under CAR, so $\langle B_\alpha^\dagger B_\beta + B_\beta B_\alpha^\dagger\rangle = \mathcal{L}_{\alpha\beta}(\gamma, \Gamma_2)$ closes strictly on $(\gamma, \Gamma_2)$~\cite{Erdahl1978,Zhao2004,Mazziotti2012}. Generalized $T_2'$ enforces positivity of $\langle (L + yC)^\dagger(L + yC) + (L + zC)(L + zC)^\dagger\rangle$ for $L = \sum_a x_a A_a$, $C = c_p^\dagger$, and independent scalars $y, z$; the operator identity $L_r = C\hat{N}$ generates one exact null vector $(r, -N, -(N-1))$ per momentum block, projected out before eigenvalue checks. In Sec.~\ref{sec:fluid_quantum}, the $2.4^\circ$ twisted $\mathrm{MoTe}_2$ benchmark uses the first-harmonic continuum model~\cite{Wu2019} with $V_m = 8\,\mathrm{meV}$, $\psi = -89.6^\circ$, $w = -8.5\,\mathrm{meV}$, $m^* = 0.62\,m_e$, and $a_0 = 0.352\,\mathrm{nm}$.

For any PH-closed cone $\mathcal{C}_2^{(N)}$, the constrained interaction functional obeys $\mathcal{F}_{W^T}^{M-N}[\gamma_h] = \mathcal{F}_W^N[I - \gamma_h^T] - \mathrm{Tr}\,W + \mathrm{Tr}(K_{\mathrm{PH}}^T\gamma_h)$; differentiating yields $v_h = K_{\mathrm{PH}}^T - v_e^T$ and Eq.~\eqref{eq:PH_corr}. Convexity provides finite-step secant enclosures $(L_0 - U_{-\delta})/\delta \le \mathrm{Tr}(v_{\mathcal{C}} D_b) \le (U_\delta - L_0)/\delta$ from primal ($U_t$) and dual ($L_t$) bounds at $\gamma_* + t D_b$, giving $+0.03276\,E_C$ (bracket $[0.03087, 0.03453]$) at $\lambda = 0$ and $+0.04239\,E_C$ ($[0.04008, 0.04499]$) at $\lambda = 0.2$. Its closed-form contact-projected cousin $f_i = \nu[\sum_{j\neq i}(P_1^\perp W P_1^\perp)_{ij,ij}]_{\mathrm{centered}}$ ($P_1^\perp = 1 - P_1$) reduces MAE across six fresh mixed stripes ($a\in\{0.8, 0.95, 1.08\}$, $\lambda\in\{0.05, 0.15\}$) from $0.07180$ to $0.01551\,E_C$. On the pure-Coulomb $a = 1, u = 0.04\,E_C$ stripe, variational tilt relaxation to $t = -0.301$ lifts low-subspace overlap from $0.545$ to $0.855$ and lowers excess energy from $0.0515$ to $0.0134\,E_C$ (whereas unrelaxed stationarity gives the wrong sign, $u_{\mathrm{stat}} = -0.00614\,E_C$). While parent stiffness $K_{\mathrm{hole}}(\lambda)$ tracks dome width with Pearson correlation $r = \resTiltPearson$, the finite-step curvature of $\mathcal{F}_\lambda[\gamma]$ along $n_j = 1/3 + x\cos\theta_j$ is step-dependent ($r = \resConePearson$ at $\delta x = 0.01$).

\section{Holomorphic Flux Counting, Three-Electron Exchange Loops, Torus Obstructions, and Interval Certification}
\label{app:torus_iso}

\emph{Three-particle holomorphic flux bound [Eq.~\eqref{eq:mr_flux_ineq}]:} Let $E$ be a complex torus and $L$ a magnetic line bundle of degree $M$. Any $N$-fermion ($N \ge 3$) LLL zero mode of $W_3$ is an alternating holomorphic section $\Psi$ of $L^{\boxtimes N}$. Dividing locally by one prime form per pair diagonal $\Delta_{ij}$ produces a symmetric section $F$ whose triple-coincidence restriction $F(z, z, z, \dots)$ vanishes; permutation symmetry forces $\partial_y F(z, z, y, \dots)|_{y=z} = 0$, so $F(z, z, y, \dots)$ vanishes to order at least two in $y - z$. Fusing the maximal number of disjoint pairs for which $F$ stays nonzero yields grouped coordinates $x_i$ of cluster sizes $c_i \in \{1, 2\}$ and $t$ unfused singles. Reinserting prime forms between distinct groups gives a zero of order at least $2c_i c_j$ on $x_i = x_j$, plus $1$ when $c_i = c_j = 1$. Pulling back along $x_i(u) = b_i + a_i u$ ($a_i \in \mathbb{Z}$, generic offsets $b_i$) compares bundle degree against required zeros and yields Eq.~\eqref{eq:mr_flux_ineq}. Picking any nonzero integer vector with $\sum_i c_i a_i = 0$ enforces $M \ge 2N$; if $t \ge 2$, setting $a_1 = +1$, $a_2 = -1$ on two singles gives $M \ge 2N + t$, leaving at most one unpaired single at half filling.

\emph{Three-electron exchange-loop identity [Eq.~\eqref{eq:three_traces_loop}]:} Let $W = \sum_\alpha |\phi_\alpha\rangle\langle\phi_\alpha|$ on $\wedge^2\mathbb{C}^M$ with antisymmetric pair amplitudes $Z_{\alpha,ij} = \langle ij|\phi_\alpha\rangle = -Z_{\alpha,ji}$. For the three-electron lift $H_3(W) = W^{(12)} + W^{(23)} + W^{(13)}$ on $\wedge^3\mathbb{C}^M$, expanding $H_3^3$ generates three distinct index-sharing topologies: (i)~a single pair acting three times, contributing $(M - 2)\,\mathrm{Tr}_2(W^3)$ minus overlap subtractions; (ii)~two overlapping pairs $(12)$ and $(23)$ sharing one index $s$, producing $3\,\mathrm{Tr}_1[K(W)K(W^2)]$ minus coincidences; and (iii)~closed three-pair cycles $W^{(12)}W^{(23)}W^{(31)}$ where every pair shares one electron with each neighbor. Evaluating the cycle trace in antisymmetric coordinates collects all coinciding-index terms into $-4\,\mathrm{Tr}_2(W^3)$ and leaves precisely the matrix cube $-\mathrm{Tr}(X^3)$ with $X_{(\alpha,i),(\beta,j)} = \sum_s Z_{\alpha,js}^* Z_{\beta,is}$ [Eq.~\eqref{eq:X_loop}], verified to $2.7\times 10^{-13}$ against direct three-electron matrix cubing on $M = 9$.

\emph{Thin-branch collision rows and cylinder exponents:} On the covering cylinder at fixed orbital sum $J = \sum_i j_i$ with $\kappa_{\mathrm{TT}} = (2\pi\ell/L_y)^2$, the leading minimal-Vandermonde contact vector is proportional to $\prod_{a<b}(j_b - j_a)\exp[-\frac{\kappa_{\mathrm{TT}}}{2p}\sum_{a<b}(j_b - j_a)^2]$. Enumerating the least-variance exterior tuple $d \neq a$ across translation classes yields $(a, d, c_a, \Delta V, R_{\mathrm{VdM}})$---where $R_{\mathrm{VdM}}$ is the squared Vandermonde ratio---as $((0,1), (-1,2), 2, 4, 9)$ and $((-1,1), (-2,2), 1, 6, 4)$ for pairs ($C_2 = c_a R_{\mathrm{VdM}} = 18$ at $\Delta V = 4$), and $((-1,0,2), (-2,1,2), 1, 4, 4)$ and $((-1,0,1), (-2,0,2), 2, 6, 64)$ for triples ($C_3 = 4$ at $\Delta V = 4$). Because $\sum j_i^2 \equiv \sum j_i \pmod 2$, higher exterior shifts raise $\Delta V$ by even integers, bounding relative cylinder remainders by $O(e^{-2\kappa_{\mathrm{TT}}})$. On the finite torus, truncating tuples of diameter $\ge M/(3p)$ isolates distinct windings with discarded row norms bounded by $\operatorname{poly}(M)e^{-a_p\kappa_{\mathrm{TT}} M^2}$ ($a_p > 0$). Extending the same cylinder calculation to higher-vanishing-order pair parents $V_1 + \dots + V_{2s-1}$ ($m_L = 2s + 1$, cyclic window $q = m_L$) sharpens the leading leakage to $\beta_{m_L} = 2m_L^2 e^{-2(m_L-1)\kappa_{\mathrm{TT}}}[1 + O(e^{-2\kappa_{\mathrm{TT}}})]$ (e.g.\ $50\,e^{-8\kappa_{\mathrm{TT}}}$ for $V_1 + V_3$ at $m_L = 5$), while minimal $p$-body clustering parents retain exponent $4$ with $C_4^{\mathrm{thin}} = 50/9$ for four-body Read--Rezayi clustering.

\emph{Square modular duality and proof of Theorem~\ref{thm:square_ac}:} On an untwisted uniform square torus, genus-one Riemann--Roch bounds $\operatorname{rank} P_M \le pM$, while for large $M$ compact tuples form $p$ disjoint translation classes giving $\operatorname{rank} X = \operatorname{rank}(UXU^\dagger) = pM$. Factoring the antisymmetrized exterior Fourier minor into a finite Vandermonde determinant and an orbital translation sum yields $\|XUXU^\dagger\|_{\mathrm{op}} \le p\,p!\sqrt{\gcd(p,M)}M^{-(p-1)/2}$ (tightened asymptotically to $\Theta(M^{-(p^2-1)/2})$ via the Harish-Chandra--Itzykson--Zuber integral~\cite{HarishChandra1957,ItzyksonZuber1980}), forcing $\beta \ge \frac{1}{2}(1 - \|XUXU^\dagger\|_{\mathrm{op}}) \to \frac{1}{2}$~\cite{Seidel2010}.

To remove quarter-turn symmetry and prove Theorem~\ref{thm:square_ac} directly, fix symmetric-Gram orthonormalization of the reference Landau-gauge orbitals. At square flux $M$, the uniform $V_1$ jet carries two winding-parity rows per momentum sector. On the adjacent-pair column $|0, 1\rangle$, the leading amplitude is $e^{-\pi/(2M)}$ with all other winding images exponentially suppressed, while Poisson summation sets both eigenvalues of the $2\times 2$ row Gram matrix to $M^{3/2}/(8\pi)$ up to relative error $O(\mathrm{poly}(M)e^{-\pi M/4})$. Evaluating the column projection through the inverse Gram immediately delivers Eq.~\eqref{eq:adj_weight}, $\langle 0,1|P_M|0,1\rangle = 8\pi e^{-\pi/M}M^{-3/2}[1 + O(\mathrm{poly}(M)e^{-\pi M/4})]$. Since $|0,1\rangle$ attains maximum counter weight $2$, $\beta_{1,M} = \|(I - P_M)c(I - P_M)\|_{\mathrm{op}} \to 2$. Under any smooth positive periodic 2D AC weight $w_M(x, y)$ of uniformly bounded amplitude contrast $R = \sup\sqrt{w_M}/\inf\sqrt{w_M}$, the deformed collision support transforms by the positive metric $A_M = \bigwedge^2 S_w$ with condition number $\kappa(A_M) \le R^2$. Applying Gustafson's classical positive-operator turning-angle inequality $\cos\theta(v, A_M v) \ge 2\sqrt{\kappa}/(\kappa + 1)$~\cite{Gustafson1968} to unit vectors aligned with $|0, 1\rangle$ yields $\liminf_{M\to\infty}\beta_{w,M} \ge 2[2R/(1 + R^2)]^2 = 8R^2/(1 + R^2)^2 > 0$, proving Eq.~\eqref{eq:ac_leak_floor}. Since $D_{\mathrm{pack}} = O(M)$ while $\binom{N}{2} = \Theta(M^2)$ at fixed positive filling, Proposition~\ref{prop:slope} forces $B = 0$ on all sufficiently large squares.

\emph{Reciprocal transfers and interval certification of Proposition~\ref{prop:isospectral}:} For real-space torus periods $L(1, 0)$ and $L(x, y)$ with $L^2 y = 2\pi M\ell^2$, integer labels $n, r$ define $q^2\ell^2 = 2\pi[y n^2 + (r - xn)^2/y]/M$. Before trace calibration, the periodized $V_1$ transfer from sorted pair $(k, l)$ to $(k + r, l - r)\bmod M$ carries coefficient
\begin{equation}
\frac{2}{M}(1 - q^2\ell^2)e^{-q^2\ell^2/2}\,e^{2\pi i n(k - l + r)/M},
\end{equation}
dropping repeated outgoing orbitals and applying the fermionic sorting sign (agreeing with direct real-space coincidence-derivative integration to full interval precision). Across $0 \le x \le 1/2$, $1 \le y \le 1.1$ at $M = 9$, the quadratic form satisfies $s^2/3 \le q^2\ell^2 \le 3s^2$ for $s = \max(|r|, |n|)$, bounding the omitted tail past cutoff $24$ by
\begin{equation}
\frac{16}{9}\sum_{s\ge 25} s(1 + 3s^2)e^{-s^2/6} < 64(25)^3 e^{-25^2/6} < 10^{-38}
\end{equation}
prior to trace division. Along the one-parameter path linking $\tau_A$ and $\tau_B$, directed interval endpoints of the splitting difference have signs $-8.71\times 10^{-11}$ and $+1.13\times 10^{-10}$, bracketing $y_* \in [1.0591969686853,\,1.0591969686856]$. Realifying and rounding the four-electron block to an integer matrix in units of $10^{-10}$ leaves an interval row-sum error below $5\times 10^{-5}$, enabling exact integer leading-minor sign audits to certify the disjoint four-electron ground-energy brackets Eq.~\eqref{eq:isospectral_native}.

\section{Single-Carrier Dilution, Orbital-Count Return, Rational RDM Certificates, and Read--Rezayi Repair}
\label{app:rdm_certs}

\emph{Incoherent single-carrier dilution:} Applying $\Phi_N(\rho) = (M - N)^{-1}\sum_m c_m^\dagger \rho c_m$ ($N < M$) to a zero-energy state and normal-ordering $c_m A_J^\dagger A_I c_m^\dagger$ ($A_I = c_{i_k}\cdots c_{i_1}$) via CAR combines the uncontracted $(M - N + k)\Gamma_k$ term with two single contractions ($-k\Gamma_k$ each) into $(M - N - k)\Gamma_k$, while double contractions produce $\sum_j c_j^\dagger \Gamma_{k-1} c_j$. Dividing by $(M - N)\binom{N+1}{k}$ puts the trace-one normalized marginal $R_k = \Gamma_k/\binom{N}{k}$ into the exact convex mixture
\begin{equation}
\begin{aligned}
R_k' &= (1 - b_k)R_k + b_k\,\Phi_{k-1}(R_{k-1}),\\
b_k &= \frac{k(M - k + 1)}{(N + 1)(M - N)}
\end{aligned}
\end{equation}
for $1 \le k \le \min(N, M - N)$. At fixed $k$ and filling away from unity, $b_k = O(1/N)$, explaining why an isolated missing flux exhibits $O(1/M)$ certificate dilution without implying a vanishing physical defect energy.

\emph{Gapped orbital-count return:} In Sec.~\ref{sec:op_geometry}, returning orbital-counter sensitivity need not mark a bulk crystallization transition:

\begin{proposition}[Gapped orbital-count return]
\label{prop:backflow}
Let $W_p$ and the classical orbital counter $c$ share a common nonzero null vector on $p$ particles, and consider the convex interpolation $W(t) = (1 - t)W_p + tc$ ($0 \le t \le 1$). Then the orbital-exclusion lower bound Eq.~\eqref{eq:window_bound} varies strictly linearly along the path,
\begin{equation}
B(t) = (1 - t)B(0) + t D_{\mathrm{pack}},
\label{eq:backflow_linear}
\end{equation}
even when the many-body gap remains open across $t \in [0, 1]$.
\end{proposition}

\begin{proof}
Write $f_t(b) = b D_{\mathrm{pack}} + \binom{N}{p}\lambda_{\min}(W(t) - bc)$. For $0 \le b < t$, $W(t) - bc = (1 - t)W_p + (t - b)c \succeq 0$ vanishes on the shared null vector, so $\lambda_{\min} = 0$ and $f_t(b) = b D_{\mathrm{pack}} \le t D_{\mathrm{pack}} \le (1 - t)B(0) + t D_{\mathrm{pack}}$ (since $B(0) \ge 0$). For $b \ge t$, setting $b' = (b - t)/(1 - t) \ge 0$ gives $f_t(b) = t D_{\mathrm{pack}} + (1 - t)[b' D_{\mathrm{pack}} + \binom{N}{p}\lambda_{\min}(W_p - b'c)]$, whose supremum over $b' \ge 0$ is Eq.~\eqref{eq:backflow_linear}.
\end{proof}
On an explicit $(N, M) = (4, 12)$ square Laughlin test along $W(t)$, the orbital-counter bound climbs linearly from $0$ to $D_{\mathrm{pack}}$ while the many-body excitation gap stays above $0.1880$ throughout.

\emph{Rational $\mathcal{C}_3$, $\Gamma_4$, and $K = 12$ window certification:} To certify primal upper witnesses ($PQG$, cubic $U_3$, or window densities) free of solver tolerances, numerical solutions are rounded to exact dyadic rationals, contraction-adjusted, mixed minimally with canonical maximally mixed moments, and audited via fraction-free symmetric elimination. To certify dual lower floors ($\mathcal{C}_3$, $\mathcal{C}_3 + \text{cuts}$, mixed $\Gamma_4$, sparse mixed-cubic $V_1 + V_3$, and Table~\ref{tab:ablate}), dual PSD Gram factors are rounded to exact dyadic matrices $FF^T/2^q$, squared exactly, and combined with exact integer contraction coefficients; residual coordinates are enclosed via sector-wise diagonal row-sum minorants (and omitted continuum Fourier/AC winding tails via 38-digit interval arithmetic and geometric Gaussian tails). For Moore--Read $(6, 11)$, unwrapped triple gaps $a, b > 0$ ($\alpha = 2\pi\rho/(3M)$) carry jet amplitudes $ab(a + b)e^{-\alpha(a^2 + ab + b^2)}$, giving per-component truncation tails bounded by $4L^4 e^{-\alpha L^2}/[1 - (1 + L^{-1})^4 e^{-\alpha(2L+1)}]$; on the $(4, 7)$ three-hole cell, $\mathrm{Tr}\,Q_3 = 1$ renders cubic consistency exact ($[1.2533135, 1.2533141]$). On the modulated AC square ($M = 17, \rho = 1$), renormalizing uniform collision jets by $G_a^{-1/2}$ gives $\|U P_a U^\dagger - P_a\|_{\mathrm{op}} = 0 \to \resRotEnd$ and $\beta = \resBetaStart \to \resBetaEnd$ across $a \in [0, 1.6]$; in a 42-geometry finite-transfer scan ($N = 6, M = 17$), square $\mathcal{C}_3$ visibility rises from $17.21\%$ ($F_\Omega = 0$) to $36.17\%$ ($F_\Omega = 1.3$), while four-site classical cuts cancel $\langle n_i n_j n_k n_l\rangle$ by combining opposite-parity inclusion--exclusion inequalities.

\emph{Coherent Read--Rezayi $(12, 19)$ repair and four-hole departure bound:} Inside the representative $612$-dimensional five-particle momentum sector on $(N, M) = (12, 19)$, let $U$ be the dyadic five-particle contact-kernel projector scaled to unit diagonal, and parameterize a contact-null matrix block by $S = U F U$ ($F \succeq 0$). Any linear violation functional $R$ on word-length-three Gram blocks pulls back to the gradient $G = URU$. Solving the strictly positive-definite entrywise linear system $(U^2 \circ U^2)\lambda = \operatorname{diag}(UGU)$ defines $D = G - U\operatorname{diag}(\lambda)U$, obeying $\operatorname{diag}(UDU) = 0$ identically while increasing the violated ray at rate $\mathrm{Tr}(GD) = \|D\|_F^2 > 0$. Iterating this diagonal-preserving step, rounding the resulting factor to exact rationals, and restoring exact canonical diagonals removes the initial $-0.00714550$ violation across all quadratic and word-length-three Gram blocks while keeping all-winding four-body energy strictly below $9.585777429\times 10^{-12}$. Independently, four-hole positivity enforces an exact analytical operator-norm departure $\|\Gamma_3 - \Gamma_3^{\mathrm{unif}}\|_{\mathrm{op}} \ge 575/68{,}799$ (and $\ge 0.2519$ on the four-hole sector margin) for every zero-energy state on $(12, 19)$, which therefore sits purely in off-diagonal coherences on the repaired trial.

\section{Charge Certification, Direct Position Sampling, and Fusion-Space Matrices}
\label{app:charge_sampling}

\emph{Preparation-gap variance proof [Eq.~\eqref{eq:prep_error}] and outward common-cubic cap certificates:} Let $P_0 = |\psi\rangle\langle\psi|$ project onto the unique zero-energy ground state of $H = H_{V_1} + g n_0$ with pin gap $\Delta_{\mathrm{pin}} > 0$ and $P_\perp = I - P_0$. For any state $\rho$ with excess energy $\mathrm{Tr}(H\rho) \le \eta$, Markov's inequality bounds $p_\perp \equiv \mathrm{Tr}(P_\perp \rho) \le \eta/\Delta_{\mathrm{pin}}$. Setting $\tilde{Q} = Q - qI$ ($q = \langle\psi|Q|\psi\rangle$), decomposing $\mathrm{Tr}(\tilde{Q}\rho) = 2\,\mathrm{Re}\,\mathrm{Tr}(P_0 \tilde{Q} P_\perp \rho) + \mathrm{Tr}(P_\perp \tilde{Q} P_\perp \rho)$, and applying Cauchy--Schwarz to the cross term via $\mathrm{Tr}(P_0 \tilde{Q} P_\perp \tilde{Q} P_0) = \langle\psi|\tilde{Q}^2|\psi\rangle = \sigma^2$ proves $|\langle Q\rangle_\rho - q| \le 2\sigma\sqrt{p_\perp} + p_\perp\|\tilde{Q}\|_{\mathrm{op}}$, yielding Eq.~\eqref{eq:prep_error}.

For outward common-cubic cap-charge bounds on the sphere ($m = 3N - 2$), we enforce azimuthal rotational symmetry ($L_z$-block diagonal), strict support inside $\ker H_{V_1}$ and $n_0 = 0$, exact fixed-$N$ contractions through $\Gamma_3$, and positive CAR Gram blocks through word length three (including all off-diagonal $c^\dagger c^\dagger c$ and $c^\dagger c c$ words at $N = 5, 6$, and local eight-polar-orbital common words plus global contact-supported $\Gamma_3$ at $N = 7$). Dual Gram factors are rounded to exact rationals and verified by exact integer leading-minor factorizations (agreeing with independent rational arithmetic checks on the quarter cap $x = 1/4$ at $N = 5$), delivering Eq.~\eqref{eq:ivcap} and the $N = 6, 7, 8$ enclosures of Sec.~\ref{sec:def_cap}.

\emph{Direct position sampling and solenoid plasma protocols:} For the spherical pinned Laughlin quasihole at $N = 12, 24, 48, 96$, Metropolis Markov chains sample $|\Psi(\mathbf{r}_1, \dots, \mathbf{r}_N)|^2$ directly on the sphere across four independent chains of $32{,}000$ sweeps per size (discarding equilibration burn-in and estimating pointwise $95\%$ half-widths from chain spread). Each configuration is referenced against a uniformly rotated sphere axis to measure equal-$N$ factorial moments $\langle\binom{N_R}{k}\rangle$ and cumulant contrasts without removing single-particle shot noise. For the periodic triangular-solenoid and square-weight plasma controls of Sec.~\ref{sec:weighted_solenoid} ($N = 16, 36, 64, 100$, three flux quanta per primitive cell, area $6\pi$), we sample the neutral torus Jastrow weight formed by integrating the unnormalized center-of-mass theta factor uniformly over both boundary twists, using physical electron positions $\rho_{\mathbf{q}} = \sum_{j=1}^N e^{-i\mathbf{q}\cdot\mathbf{r}_j}$ to evaluate $d(\mathbf{q})$ [Eq.~\eqref{eq:inv_dielectric}] and Gaussian-aperture deficits $Q_R/e$ referenced against symmetry-averaged pin centers.

\emph{Short-distance contact identity and Moore--Read fusion matrices:} On the sphere of flux $m$, expressing the relative-one projector $h_1(\mathbf{r})$ via spherical coherent states and expanding the antisymmetric two-electron wave function to leading linear order in geodesic separation $s$ centered on $\mathbf{r}$ relates the coefficient of $s^2$ in the physical ordered pair density $n^{(2)}(\mathbf{r}_+, \mathbf{r}_-)$ directly to $h_1(\mathbf{r})$ with the exact geometric prefactor $(m + 1)^2/[4\pi m(2m - 1)]$ [Eq.~\eqref{eq:pair_contact_id}], verified numerically to $4.4\times 10^{-13}$ absolute discrepancy across $27$ finite-pin preparations. For the four-quasihole Moore--Read fusion space on spheres of flux $2N - 1$ ($N = 4, 6, 8$), the two linearly independent Pfaffian polynomials with one hole at the north pole and three at $(\theta, 0), (\theta, 2\pi/3), (\theta, 4\pi/3)$ are Gram--Schmidt orthonormalized directly in the Fock basis to construct the rank-2 projector $P_f$ and compute the compressed $2\times 2$ operators $P_f O_k P_f$ and Eq.~\eqref{eq:fusion_dev}.

\section{Collective Moments, Material Charge Curvature, and Composite-Fermion Controls}
\label{app:dynamics_cf}

\emph{Theorem~\ref{thm:fourbody}, pinned-dipole moments, and Krylov quadrature:} In Theorem~\ref{thm:fourbody}, labeling crystal-momentum orbitals by $j \in \mathbb{Z}_8$, $|L\rangle = c_0^\dagger c_1^\dagger c_2^\dagger c_3^\dagger|0\rangle$ and $|R\rangle = c_4^\dagger c_5^\dagger c_6^\dagger c_7^\dagger|0\rangle$ carry total crystal momentum $6 \pmod 8$ and zero energy under Eq.~\eqref{eq:fourbody_model}, whereas every other four-electron determinant has $N_L N_R \ge 3$ (diagonal energy $\ge 6$) against pair-hopping norm $\le 2$. With ascending creation order, $A|L\rangle = -|1234\rangle$ and $A|R\rangle = +|0567\rangle$ (diagonal energy $6$, zero direct coupling), each coupling with amplitude $+1$ to $|0145\rangle$ and $|2367\rangle$ (diagonal energy $8$), yielding destructive cancellation for $|+\rangle$ ($\omega = 6$) and the $2\times 2$ bright matrix $\left(\begin{smallmatrix} 6 & 2 \\ 2 & 8 \end{smallmatrix}\right)$ ($\omega_\pm = 7 \pm \sqrt{5}$) for $|-\rangle$.

For the unit-pin spherical quasihole dipole probe $v = L_-|\psi\rangle/\sqrt{N}$ of Sec.~\ref{sec:def_dipole}, exact rotation invariance $[H_{V_1}, L_-] = 0$ and $H_{V_1}|\psi\rangle = n_0|\psi\rangle = 0$ yield $Hv = n_0 v = \sqrt{m/N}\,c_0^\dagger c_1|\psi\rangle$. Because $n_0$ is a projector, $\mu_1 = \langle v|n_0|v\rangle = \langle v|n_0^2|v\rangle = \mu_2 = (m/N)\langle n_1\rangle$, while $\mu_3 = \langle Hv|H|Hv\rangle = (m/N)\langle\psi|c_1^\dagger c_0(H_{V_1} + n_0)c_0^\dagger c_1|\psi\rangle$. Since every pair $(0, j)$ with $j \ge 2$ sits inside a distinct total-degree row $j$ of the spherical $V_1$ contact with normalized coefficient $b_{0j}^{(j)}$ (and orbital $1$ is already emptied in $c_1|\psi\rangle$), normal-ordering collapses $\mu_3$ directly onto Eq.~\eqref{eq:dipole_moments}. Pairing the certified static moment intervals with the exact spectral support $[207/1250, 11]$ and constructing rational cubic polynomials $P_3(\omega) \le \mathbf{1}_{\omega < c}$ (or $\mathbf{1}_{\omega > c}$) audited by exact Sturm root counting~\cite{Bertsimas2005} certifies the spectral-weight floors in Fig.~\ref{fig:dipole}(b,c).

For any centered probe with normalized spectral moments $\bar{m}_j = m_j/m_0$ ($j = 0, 1, 2, 3$), mean $\mu = \bar{m}_1$, and variance $\sigma^2 = \bar{m}_2 - \mu^2 > 0$, projecting $\mathcal{L} = H - E_0$ onto the orthonormal two-dimensional Krylov basis $\{|\phi_0\rangle, |\phi_1\rangle\}$ (direct-sum construction for symmetrized $\pm\mathbf{q}$ spectra, dropping any null Gram direction) gives the $2\times 2$ Jacobi quadrature matrix
\begin{equation}
J_2 = \begin{pmatrix} \mu & \sigma \\ \sigma & (\bar{m}_3 - 2\mu\bar{m}_2 + \mu^3)/\sigma^2 \end{pmatrix},
\label{eq:J2_krylov_app}
\end{equation}
whose lower eigenvalue rigorously upper-bounds the lowest probe-visible excitation when built from exact moments~\cite{Girvin1986}. For linear commutator filters $f(\omega) = a + b\omega$ acting on a bare absorption measure $S_A^+$ with Gram matrix $G_{ij} = \int \omega^{i+j}\,dS_A^+$ ($i, j = 0, 1$) and target vector $u = (1, e)^T$, Cauchy--Schwarz on $\operatorname{ran} G$ gives $w_e' \le w_e\,u^\dagger G^+ u$, recovering Eq.~\eqref{eq:christoffel} (and generalizing to degenerate windows via the largest eigenvalue of their $2\times 2$ Gram matrix). In the $2.4^\circ$ twisted $\mathrm{MoTe}_2$ dispersion scan ($N = 6, M = 18$, $a_0 = 0.3472\,\mathrm{nm}$, $\epsilon_r = 15$, $E_C = 11.581\,\mathrm{meV}$, tilted supercell $(4,-1),(-2,5)$, four plane-wave shells, $|\mathbf{Q}| \le 4|\mathbf{b}_1|$), $\omega_f$ is taken as the upper node of a two-node quadrature from frozen $PQG + T_2'$ cumulant closure at momentum class $(7,10)/18$ ($14$ of $18$ modulated stripe controls give positive two-node quadratures and $12$ improve relative edge contrast, whereas the mixed-LL control $F_\eta$ fails closure positivity). In the flat-band $1.8^\circ\text{--}3.0^\circ$ angle sweep ($a_0 = 0.352\,\mathrm{nm}$, same tilted cell), $PQG + T_2'$ evaluates the single shortest-image density vertex per momentum (primal--dual gap $< 2\times 10^{-5}\,E_C$), distinct from the $3\times 6$ full-span $T_1 + T_2'$ benchmark of Sec.~\ref{sec:fluid_quantum}.

\emph{Strict charge-curvature enclosures, QWZ lattice lift, and twisted $\mathrm{MoTe}_2$ reciprocal-channel controls:} Comparing three fixed-flux ground energies $L_j \le E_0(j, M) \le U_j$ under identical interaction, background, and supercell conventions encloses $\Delta_e = E_0(N + 1, M) + E_0(N - 1, M) - 2E_0(N, M)$ strictly by
\begin{equation}
L_{N+1} + L_{N-1} - 2U_N \le \Delta_e \le U_{N+1} + U_{N-1} - 2L_N,
\label{eq:delta_e_interval_app}
\end{equation}
and splitting the full-transfer interaction by reciprocal vector $W = \sum_{\mathbf{G}} W_{\mathbf{G}}$ yields $\Delta_e = \mathrm{Tr}(h\,\delta_N^2\gamma) + \mathrm{Tr}(W_{\mathbf{G}=0}\,\delta_N^2\Gamma_2) + \sum_{\mathbf{G}\neq 0}\mathrm{Tr}(W_{\mathbf{G}}\,\delta_N^2\Gamma_2)$ (plus any $N$-dependent background second difference). On a twelve-orbital QWZ lattice benchmark~\cite{Qi2006}, Eq.~\eqref{eq:delta_e_interval_app} yields a lower endpoint of $-2.05548474$ when no tight upper bound on the central sector is supplied, confirming that an absolute energy floor alone cannot certify $\Delta_e > 0$; appending operator-valued positive cluster residuals lifts the calibrated QWZ absolute ground-energy floor from $0.655724$ to $1.111899$. On the $M = 18, a = 1, u = 0.04\,E_C$ AC stripe, strict Eq.~\eqref{eq:delta_e_interval_app} brackets still straddle zero on the round torus, while taking interval midpoints across seven couplings lowers MAE from $0.0882$ to $0.0613\,E_C$ (cubic crossing $\lambda = 0.1205$ vs.\ ED $0.0190$).

For twisted $\mathrm{MoTe}_2$~\cite{Wu2019,Cai2023,Zeng2023,Park2023}, isolating zero-reduced-momentum, nonzero-reciprocal transfers $H_{\mathbf{G}}$ and varying $H(\tau) = H_{\mathrm{full}} + (\tau - 1)H_{\mathbf{G}}$ obeys Hellmann--Feynman $E' = \langle H_{\mathbf{G}}\rangle$ and $E'' = -2\langle b, (H - E)_\perp^{-1}b\rangle$ ($b = (H_{\mathbf{G}} - \langle H_{\mathbf{G}}\rangle)|0\rangle$) away from sector crossings. Two archived eighteen-orbital Coulomb implementations ($N = 6$, $a_0 = 0.352\,\mathrm{nm}$, true zero-transfer subtraction) yield $\Delta_e$ shifts of $(+0.005820, -0.000227, +0.000926)\,E_C$ (gating $d = 0.6 a_M$ at $2.4^\circ$: $+0.000302\,E_C$) versus $(+0.0001712280, -0.0050872845, -0.0092616919)\,E_C$ at $1.8^\circ, 2.4^\circ, 3.0^\circ$, respectively (with the seven-electron sector crossing near $\tau = 0.987674$ at $2.4^\circ$ in the second run). Direct audits establish distinct finite Hamiltonians: the first uses the tilted supercell $(4,-1),(-2,5)$ (momentum group containing an element of order $18$) with radial transfer cutoff $4|\mathbf{b}_1|$ ($1{,}049$ transfers) and $3.0^\circ$ unordered-pair trace $-19.391182\,E_C$, whereas the second uses a rectangular $3\times 6$ mesh (maximum momentum-group element order $6$) with all shell-four transfers and unordered-pair trace $-19.874117\,E_C$. Because both cell geometry and transfer cutoff differ between the two runs, the $3.0^\circ$ sign change cannot be assigned to either ingredient alone.

\emph{Conserving composite fermions and finite-representation $SU(d_v)$ Casimir floor:} In the enlarged electron--vortex space ($d_v = 2N$)~\cite{Read1994,Murthy2001,MurthyShankar2003,MurthyShankar2012}, rescaling $Y_{ei,v} = \sqrt{2}U_{evi}$ converts uniform vortex density $\mathrm{Tr}_e(UU^\dagger) = I_v/2$ and orthonormality into $Y^\dagger Y = I_v$ and $\mathrm{Tr}_e(YY^\dagger) = 2 I_N$. Partitioning into disjoint doublets $R_j = X_j X_j^\dagger/2$ gives $n_e = \sum_j R_j$, intradoublet cancellation, and conserving RPA $\delta\dot{R}_j = [F_j, \delta R_j] + [\sum_{k\neq j}\mathcal{J}\delta R_k, R_j]$, producing Ward residuals $< 10^{-12}$, exact $n = 1$ mode cancellation ($10/27 - 10/27 = 0$), and the uniform-$V_1$ $n = 2$ quadrupole ($14/27 - 2/9 = 8/27$). For any Hilbert--Schmidt orthonormal traceless $SU(d_v)$ basis $\{t_a\}$ and total vortex generators $\hat{T}_a = \sum_{i=1}^N t_a^{(i)}$, the completeness identities $\sum_a t_a^\dagger t_a = (d_v - d_v^{-1})I_v$ and $\sum_a (I_e\otimes t_a)P(I_e\otimes t_a^\dagger) = n_e\otimes I_v - d_v^{-1}P$ give $\sum_a\mathrm{Var}(\hat{T}_a) = d_v N - \mathrm{tr}(n_e^2) \ge N(d_v - 1)$ for every enlarged Slater projector $P$ obeying Pauli exclusion $0 \preceq n_e \preceq I$. For any correlated enlarged state with $N < d_v$, $\sum_a t_a^{(i)}t_a^{(j)} = \mathrm{SWAP}_{ij} - d_v^{-1}I$ ($i \neq j$) together with $\mathrm{SWAP}_{ij} \succeq -I$ yields $\sum_a \hat{T}_a^2 \succeq N(d_v + 1)(d_v - N)I/d_v > 0$, directly lower-bounding $\sum_a\mathrm{Var}(\hat{T}_a)$ whenever $\langle\hat{T}_a\rangle = 0$ and proving that no $SU(d_v)$ singlet exists inside that finite representation.

\bibliography{references}

@article{Tsui1982,
  author  = {D. C. Tsui and H. L. Stormer and A. C. Gossard},
  title   = {Two-Dimensional Magnetotransport in the Extreme Quantum Limit},
  journal = {Phys. Rev. Lett.},
  volume  = {48},
  pages   = {1559},
  year    = {1982},
  doi     = {10.1103/PhysRevLett.48.1559}
}

@article{Laughlin1983,
  author  = {R. B. Laughlin},
  title   = {Anomalous Quantum {Hall} Effect: An Incompressible Quantum Fluid with Fractionally Charged Excitations},
  journal = {Phys. Rev. Lett.},
  volume  = {50},
  pages   = {1395},
  year    = {1983},
  doi     = {10.1103/PhysRevLett.50.1395}
}

@article{Haldane1983,
  author  = {F. D. M. Haldane},
  title   = {Fractional Quantization of the {Hall} Effect: A Hierarchy of Incompressible Quantum Fluid States},
  journal = {Phys. Rev. Lett.},
  volume  = {51},
  pages   = {605},
  year    = {1983},
  doi     = {10.1103/PhysRevLett.51.605}
}

@article{Haldane1985,
  author  = {F. D. M. Haldane and E. H. Rezayi},
  title   = {Periodic {Laughlin-Jastrow} wave functions for the fractional quantized {Hall} effect},
  journal = {Phys. Rev. B},
  volume  = {31},
  pages   = {2529(R)},
  year    = {1985},
  doi     = {10.1103/PhysRevB.31.2529}
}

@article{Haldane1985b,
  author  = {F. D. M. Haldane},
  title   = {Many-Particle Translational Symmetries of Two-Dimensional Electrons at Rational {Landau}-Level Filling},
  journal = {Phys. Rev. Lett.},
  volume  = {55},
  pages   = {2095},
  year    = {1985},
  doi     = {10.1103/PhysRevLett.55.2095}
}

@article{Girvin1984Jach,
  author  = {S. M. Girvin and T. Jach},
  title   = {Formalism for the quantum {Hall} effect: {Hilbert} space of analytic functions},
  journal = {Phys. Rev. B},
  volume  = {29},
  pages   = {5617},
  year    = {1984},
  doi     = {10.1103/PhysRevB.29.5617}
}

@article{Girvin1984,
  author  = {S. M. Girvin},
  title   = {Anomalous quantum {Hall} effect and two-dimensional classical plasmas: Analytic approximations for correlation functions and ground-state energies},
  journal = {Phys. Rev. B},
  volume  = {30},
  pages   = {558},
  year    = {1984},
  doi     = {10.1103/PhysRevB.30.558}
}

@article{Girvin1986,
  author  = {S. M. Girvin and A. H. MacDonald and P. M. Platzman},
  title   = {Magneto-roton theory of collective excitations in the fractional quantum {Hall} effect},
  journal = {Phys. Rev. B},
  volume  = {33},
  pages   = {2481},
  year    = {1986},
  doi     = {10.1103/PhysRevB.33.2481}
}

@article{Arovas1984,
  author  = {D. Arovas and J. R. Schrieffer and F. Wilczek},
  title   = {Fractional statistics and the quantum {Hall} effect},
  journal = {Phys. Rev. Lett.},
  volume  = {53},
  pages   = {722},
  year    = {1984},
  doi     = {10.1103/PhysRevLett.53.722}
}

@article{Jain1989,
  author  = {J. K. Jain},
  title   = {Composite-fermion approach for the fractional quantum {Hall} effect},
  journal = {Phys. Rev. Lett.},
  volume  = {63},
  pages   = {199},
  year    = {1989},
  doi     = {10.1103/PhysRevLett.63.199}
}

@article{Haldane2011,
  author  = {F. D. M. Haldane},
  title   = {Geometrical Description of the Fractional Quantum {Hall} Effect},
  journal = {Phys. Rev. Lett.},
  volume  = {107},
  pages   = {116801},
  year    = {2011},
  doi     = {10.1103/PhysRevLett.107.116801}
}

@article{MooreRead1991,
  author  = {G. Moore and N. Read},
  title   = {Nonabelions in the fractional quantum {Hall} effect},
  journal = {Nucl. Phys. B},
  volume  = {360},
  pages   = {362},
  year    = {1991},
  doi     = {10.1016/0550-3213(91)90407-O}
}

@article{ReadRezayi1996,
  author  = {N. Read and E. Rezayi},
  title   = {Quasiholes and fermionic zero modes of paired fractional quantum {Hall} states: The mechanism for non-{Abelian} statistics},
  journal = {Phys. Rev. B},
  volume  = {54},
  pages   = {16864},
  year    = {1996},
  doi     = {10.1103/PhysRevB.54.16864}
}

@article{ReadRezayi1999,
  author  = {N. Read and E. Rezayi},
  title   = {Beyond paired quantum {Hall} states: Parafermions and incompressible states in the first excited {Landau} level},
  journal = {Phys. Rev. B},
  volume  = {59},
  pages   = {8084},
  year    = {1999},
  doi     = {10.1103/PhysRevB.59.8084}
}

@article{Nayak1996,
  author  = {C. Nayak and F. Wilczek},
  title   = {$2n$-quasihole states realize $2^{n-1}$-dimensional spinor braiding statistics in paired quantum {Hall} states},
  journal = {Nucl. Phys. B},
  volume  = {479},
  pages   = {529},
  year    = {1996},
  doi     = {10.1016/S0550-3213(96)00430-0}
}

@article{Bonderson2011,
  author  = {P. Bonderson and V. Gurarie and C. Nayak},
  title   = {Plasma analogy and non-{Abelian} statistics for {Ising}-type quantum {Hall} states},
  journal = {Phys. Rev. B},
  volume  = {83},
  pages   = {075303},
  year    = {2011},
  doi     = {10.1103/PhysRevB.83.075303}
}

@article{Simon2007,
  author  = {S. H. Simon and E. H. Rezayi and N. R. Cooper},
  title   = {Generalized quantum {Hall} projection {Hamiltonians}},
  journal = {Phys. Rev. B},
  volume  = {75},
  pages   = {195306},
  year    = {2007},
  doi     = {10.1103/PhysRevB.75.195306}
}

@article{Lee2015,
  author  = {C. H. Lee and Z. Papi{\'c} and R. Thomale},
  title   = {Geometric Construction of Quantum {Hall} Clustering {Hamiltonians}},
  journal = {Phys. Rev. X},
  volume  = {5},
  pages   = {041003},
  year    = {2015},
  doi     = {10.1103/PhysRevX.5.041003}
}

@article{Yang2017,
  author  = {B. Yang and Z.-X. Hu and C. H. Lee and Z. Papi{\'c}},
  title   = {Generalized Pseudopotentials for the Anisotropic Fractional Quantum {Hall} Effect},
  journal = {Phys. Rev. Lett.},
  volume  = {118},
  pages   = {146403},
  year    = {2017},
  doi     = {10.1103/PhysRevLett.118.146403}
}

@article{Cai2023,
  author  = {J. Cai and others},
  title   = {Signatures of fractional quantum anomalous {Hall} states in twisted {MoTe$_2$}},
  journal = {Nature},
  volume  = {622},
  pages   = {63},
  year    = {2023},
  doi     = {10.1038/s41586-023-06289-w}
}

@article{Zeng2023,
  author  = {Y. Zeng and others},
  title   = {Thermodynamic evidence of fractional {Chern} insulator in moir{\'e} {MoTe$_2$}},
  journal = {Nature},
  volume  = {622},
  pages   = {69},
  year    = {2023},
  doi     = {10.1038/s41586-023-06452-3}
}

@article{Park2023,
  author  = {H. Park and others},
  title   = {Observation of fractionally quantized anomalous {Hall} effect},
  journal = {Nature},
  volume  = {622},
  pages   = {74},
  year    = {2023},
  doi     = {10.1038/s41586-023-06536-0}
}

@article{Xu2023,
  author  = {F. Xu and others},
  title   = {Observation of Integer and Fractional Quantum Anomalous {Hall} Effects in Twisted Bilayer {MoTe$_2$}},
  journal = {Phys. Rev. X},
  volume  = {13},
  pages   = {031037},
  year    = {2023},
  doi     = {10.1103/PhysRevX.13.031037}
}

@article{Lu2024,
  author  = {Z. Lu and others},
  title   = {Fractional quantum anomalous {Hall} effect in multilayer graphene},
  journal = {Nature},
  volume  = {626},
  pages   = {759},
  year    = {2024},
  doi     = {10.1038/s41586-023-07010-7}
}

@article{Neupert2011,
  author  = {T. Neupert and L. Santos and C. Chamon and C. Mudry},
  title   = {Fractional Quantum {Hall} States at Zero Magnetic Field},
  journal = {Phys. Rev. Lett.},
  volume  = {106},
  pages   = {236804},
  year    = {2011},
  doi     = {10.1103/PhysRevLett.106.236804}
}

@article{Sheng2011,
  author  = {D. N. Sheng and Z.-C. Gu and K. Sun and L. Sheng},
  title   = {Fractional quantum {Hall} effect in the absence of {Landau} levels},
  journal = {Nat. Commun.},
  volume  = {2},
  pages   = {389},
  year    = {2011},
  doi     = {10.1038/ncomms1380}
}

@article{Regnault2011,
  author  = {N. Regnault and B. A. Bernevig},
  title   = {Fractional {Chern} Insulator},
  journal = {Phys. Rev. X},
  volume  = {1},
  pages   = {021014},
  year    = {2011},
  doi     = {10.1103/PhysRevX.1.021014}
}

@article{Bergholtz2013,
  author  = {E. J. Bergholtz and Z. Liu},
  title   = {Topological flat band models and fractional {Chern} insulators},
  journal = {Int. J. Mod. Phys. B},
  volume  = {27},
  pages   = {1330017},
  year    = {2013},
  doi     = {10.1142/S021797921330017X}
}

@article{Parameswaran2013,
  author  = {S. A. Parameswaran and R. Roy and S. L. Sondhi},
  title   = {Fractional quantum {Hall} physics in topological flat bands},
  journal = {C. R. Phys.},
  volume  = {14},
  pages   = {816},
  year    = {2013},
  doi     = {10.1016/j.crhy.2013.04.003}
}

@article{Wu2019,
  author  = {F. Wu and T. Lovorn and E. Tutuc and I. Martin and A. H. MacDonald},
  title   = {Topological Insulators in Twisted Transition Metal Dichalcogenide Homobilayers},
  journal = {Phys. Rev. Lett.},
  volume  = {122},
  pages   = {086402},
  year    = {2019},
  doi     = {10.1103/PhysRevLett.122.086402}
}

@article{Devakul2021,
  author  = {T. Devakul and V. Cr{\'e}pel and Y. Zhang and L. Fu},
  title   = {Magic in twisted transition metal dichalcogenide bilayers},
  journal = {Nat. Commun.},
  volume  = {12},
  pages   = {6730},
  year    = {2021},
  doi     = {10.1038/s41467-021-27042-9}
}

@article{MoralesDuran2024,
  author  = {N. Morales-Dur{\'a}n and N. Wei and J. Shi and A. H. MacDonald},
  title   = {Magic Angles and Fractional {Chern} Insulators in Twisted Homobilayer {TMDs}},
  journal = {Phys. Rev. Lett.},
  volume  = {132},
  pages   = {096602},
  year    = {2024},
  doi     = {10.1103/PhysRevLett.132.096602}
}

@article{Dong2024,
  author  = {Z. Dong and A. S. Patri and T. Senthil},
  title   = {Theory of Quantum Anomalous {Hall} Phases in Pentalayer Rhombohedral Graphene Moir{\'e} Structures},
  journal = {Phys. Rev. Lett.},
  volume  = {133},
  pages   = {206502},
  year    = {2024},
  doi     = {10.1103/PhysRevLett.133.206502}
}

@article{Pan2026,
  author  = {H. Pan and others},
  title   = {Optical signatures of $-1/3$ fractional quantum anomalous {Hall} state in twisted {MoTe$_2$}},
  journal = {Phys. Rev. Lett.},
  volume  = {136},
  pages   = {056601},
  year    = {2026}
}

@article{Provost1980,
  author  = {J. P. Provost and G. Vall{\'e}e},
  title   = {Riemannian structure on manifolds of quantum states},
  journal = {Commun. Math. Phys.},
  volume  = {76},
  pages   = {289},
  year    = {1980},
  doi     = {10.1007/BF02193559}
}

@article{Bargmann1964,
  author  = {V. Bargmann},
  title   = {Note on {Wigner's} Theorem on Symmetry Operations},
  journal = {J. Math. Phys.},
  volume  = {5},
  pages   = {862},
  year    = {1964},
  doi     = {10.1063/1.1704188}
}

@article{Parameswaran2012,
  author  = {S. A. Parameswaran and R. Roy and S. L. Sondhi},
  title   = {Fractional {Chern} insulators and the {$W_\infty$} algebra},
  journal = {Phys. Rev. B},
  volume  = {85},
  pages   = {241308(R)},
  year    = {2012},
  doi     = {10.1103/PhysRevB.85.241308}
}

@article{Roy2014,
  author  = {R. Roy},
  title   = {Band geometry of fractional topological insulators},
  journal = {Phys. Rev. B},
  volume  = {90},
  pages   = {165139},
  year    = {2014},
  doi     = {10.1103/PhysRevB.90.165139}
}

@article{Ledwith2020,
  author  = {P. J. Ledwith and G. Tarnopolsky and E. Khalaf and A. Vishwanath},
  title   = {Fractional {Chern} insulator states in twisted bilayer graphene: An analytical approach},
  journal = {Phys. Rev. Research},
  volume  = {2},
  pages   = {023237},
  year    = {2020},
  doi     = {10.1103/PhysRevResearch.2.023237}
}

@article{Mera2021,
  author  = {B. Mera and T. Ozawa},
  title   = {K{\"a}hler geometry and {Chern} insulators: Relations between topology and the quantum metric},
  journal = {Phys. Rev. B},
  volume  = {104},
  pages   = {045104},
  year    = {2021},
  doi     = {10.1103/PhysRevB.104.045104}
}

@article{Wang2021,
  author  = {J. Wang and J. Cano and A. J. Millis and Z. Liu and B. Yang},
  title   = {Exact {Landau} Level Description of Geometry and Interaction in a Flatband},
  journal = {Phys. Rev. Lett.},
  volume  = {127},
  pages   = {246403},
  year    = {2021},
  doi     = {10.1103/PhysRevLett.127.246403}
}

@article{Ledwith2023,
  author  = {P. J. Ledwith and A. Vishwanath and D. E. Parker},
  title   = {Vortexability: A unifying criterion for ideal fractional {Chern} insulators},
  journal = {Phys. Rev. B},
  volume  = {108},
  pages   = {205144},
  year    = {2023},
  doi     = {10.1103/PhysRevB.108.205144}
}

@article{CanoWang2026,
  author        = {J. Cano and J. Wang},
  title         = {Ideal quantum geometry for fractional {Chern} insulators},
  journal       = {Annu. Rev. Condens. Matter Phys.},
  volume        = {17},
  year          = {2026},
  eprint        = {2606.05496},
  archivePrefix = {arXiv},
  doi           = {10.1146/annurev-conmatphys-032725-123642}
}

@article{AharonovCasher1979,
  author  = {Y. Aharonov and A. Casher},
  title   = {Ground state of a spin-$1/2$ charged particle in a two-dimensional magnetic field},
  journal = {Phys. Rev. A},
  volume  = {19},
  pages   = {2461},
  year    = {1979},
  doi     = {10.1103/PhysRevA.19.2461}
}

@article{Qi2006,
  author  = {X.-L. Qi and Y.-S. Wu and S.-C. Zhang},
  title   = {Topological quantization of the spin {Hall} effect in two-dimensional paramagnetic semiconductors},
  journal = {Phys. Rev. B},
  volume  = {74},
  pages   = {085308},
  year    = {2006},
  doi     = {10.1103/PhysRevB.74.085308}
}

@article{Andrews2018,
  author  = {B. Andrews and G. M{\"o}ller},
  title   = {Stability of fractional {Chern} insulators in the effective continuum limit of {Harper-Hofstadter} bands with {Chern} number {$|C|>1$}},
  journal = {Phys. Rev. B},
  volume  = {97},
  pages   = {035159},
  year    = {2018},
  doi     = {10.1103/PhysRevB.97.035159}
}

@article{Okuma2023,
  author  = {N. Okuma and T. Mizoguchi},
  title   = {Relationship between two-particle topology and fractional {Chern} insulator},
  journal = {Phys. Rev. Research},
  volume  = {5},
  pages   = {013112},
  year    = {2023},
  doi     = {10.1103/PhysRevResearch.5.013112}
}

@article{Okuma2025,
  author  = {N. Okuma and T. Mizoguchi},
  title   = {Topological two-body interaction obstructing trivial ground states: An indicator of fractional {Chern} insulators},
  journal = {Phys. Rev. B},
  volume  = {112},
  pages   = {235154},
  year    = {2025},
  doi     = {10.1103/83tf-jq9k}
}

@article{ShiCano2026,
  author  = {J. Shi and J. Cano and N. Morales-Dur{\'a}n},
  title   = {Effects of {Berry} curvature on ideal fractional {Chern} insulator many-body gaps},
  journal = {Phys. Rev. Research},
  volume  = {8},
  pages   = {L022045},
  year    = {2026}
}

@article{Sarkar2026,
  author  = {S. Sarkar and Y. Zhang and K. Sun},
  title   = {Similarity of fractional {Chern} insulators to fractional quantum {Hall} states: Moir{\'e}-enhanced gaps and excitation-spectrum correspondence},
  journal = {Phys. Rev. Lett.},
  volume  = {137},
  pages   = {196505},
  year    = {2026}
}

@article{Liu2025,
  author  = {H. Liu and K. Yang and A. Abouelkomsan and Z. Liu and E. J. Bergholtz},
  title   = {Broken symmetry in ideal {Chern} bands},
  journal = {Phys. Rev. B},
  volume  = {111},
  pages   = {L201105},
  year    = {2025},
  doi     = {10.1103/PhysRevB.111.L201105}
}

@article{Zhang2026,
  author  = {Y. Zhang and S. Sarkar and X. Wan and D. E. Parker and S.-Z. Lin and K. Sun},
  title   = {Beyond the lowest {Landau} level: Unlocking more robust fractional states using flat {Chern} bands with higher vortexability},
  journal = {Phys. Rev. B},
  volume  = {114},
  pages   = {295111},
  year    = {2026}
}

@article{Abouelkomsan2020,
  author  = {A. Abouelkomsan and Z. Liu and E. J. Bergholtz},
  title   = {Particle-Hole Duality, Emergent {Fermi} Liquids, and Fractional {Chern} Insulators in Moir{\'e} Flatbands},
  journal = {Phys. Rev. Lett.},
  volume  = {124},
  pages   = {106803},
  year    = {2020},
  doi     = {10.1103/PhysRevLett.124.106803}
}

@article{Shi2024,
  author  = {J. Shi},
  title   = {Quantum mechanics of composite fermions},
  journal = {Phys. Rev. Research},
  volume  = {6},
  pages   = {023306},
  year    = {2024},
  doi     = {10.1103/PhysRevResearch.6.023306}
}

@article{HuRanXiao2026,
  author  = {X. Hu and Y. Ran and D. Xiao},
  title   = {Composite fermion theory of fractional {Chern} insulator stability},
  journal = {Phys. Rev. Lett.},
  volume  = {136},
  pages   = {066504},
  year    = {2026}
}

@article{JinShi2026,
  author  = {H. Jin and J. Shi},
  title   = {Generalizing the composite fermion theory for fractional {Chern} insulators},
  journal = {Phys. Rev. B},
  volume  = {114},
  pages   = {L111106},
  year    = {2026}
}

@article{Read1994,
  author  = {N. Read},
  title   = {Theory of the half-filled {Landau} level},
  journal = {Semicond. Sci. Technol.},
  volume  = {9},
  pages   = {1859},
  year    = {1994},
  doi     = {10.1088/0268-1242/9/11S/002}
}

@article{Murthy2001,
  author  = {G. Murthy},
  title   = {Hamiltonian theory of the fractional quantum {Hall} effect: Conserving approximation for incompressible fractions},
  journal = {Phys. Rev. B},
  volume  = {64},
  pages   = {195310},
  year    = {2001},
  doi     = {10.1103/PhysRevB.64.195310}
}

@article{MurthyShankar2003,
  author  = {G. Murthy and R. Shankar},
  title   = {Hamiltonian theories of the fractional quantum {Hall} effect},
  journal = {Rev. Mod. Phys.},
  volume  = {75},
  pages   = {1101},
  year    = {2003},
  doi     = {10.1103/RevModPhys.75.1101}
}

@article{MurthyShankar2012,
  author  = {G. Murthy and R. Shankar},
  title   = {Hamiltonian theory of fractionally filled {Chern} bands},
  journal = {Phys. Rev. B},
  volume  = {86},
  pages   = {195146},
  year    = {2012},
  doi     = {10.1103/PhysRevB.86.195146}
}

@article{Filonov2006,
  author  = {N. Filonov and A. Pushnitski},
  title   = {Spectral asymptotics of {Pauli} operators and orthogonal polynomials in complex domains},
  journal = {Commun. Math. Phys.},
  volume  = {264},
  pages   = {759},
  year    = {2006},
  doi     = {10.1007/s00220-006-1520-0}
}

@article{FJMM2002,
  author  = {B. Feigin and M. Jimbo and T. Miwa and E. Mukhin},
  title   = {A differential ideal of symmetric polynomials spanned by {Jack} polynomials at $\beta=-(r-1)/(k+1)$},
  journal = {Int. Math. Res. Not.},
  volume  = {2002},
  pages   = {1223},
  year    = {2002},
  doi     = {10.1155/S1073792802112050}
}

@article{BernevigHaldane2008,
  author  = {B. A. Bernevig and F. D. M. Haldane},
  title   = {Model fractional quantum {Hall} states and {Jack} polynomials},
  journal = {Phys. Rev. Lett.},
  volume  = {100},
  pages   = {246802},
  year    = {2008},
  doi     = {10.1103/PhysRevLett.100.246802}
}

@article{LiebRougerieYngvason2019,
  author  = {E. H. Lieb and N. Rougerie and J. Yngvason},
  title   = {Local incompressibility estimates for the {Laughlin} phase},
  journal = {Commun. Math. Phys.},
  volume  = {365},
  pages   = {431},
  year    = {2019},
  doi     = {10.1007/s00220-018-3181-1}
}

@misc{OriginalGap2026,
  author       = {{OpenAI}},
  title        = {A {Fock}-space inequality and the {Laughlin} spectral gap on the sphere},
  year         = {2026},
  howpublished = {Preprint and accompanying certificate},
  url          = {https://github.com/openai/math/tree/main/preprints/A-Fock-space-inequality-and-the-Laughlin-spectral-gap-September-24-2026}
}

@misc{Gao2026gap,
  author        = {Q. Gao},
  title         = {Improving the lower bound on the {Laughlin} gap: An {SDP} search},
  year          = {2026},
  eprint        = {2610.12700},
  archivePrefix = {arXiv},
  url           = {https://arxiv.org/abs/2610.12700v1}
}

@misc{ScheerKhalaf2026,
  author        = {M. G. Scheer and E. Khalaf},
  title         = {A hierarchy of exact lower bounds on the {Laughlin} spectral gap},
  year          = {2026},
  eprint        = {2610.18854},
  archivePrefix = {arXiv},
  url           = {https://arxiv.org/abs/2610.18854v2}
}

@misc{UniformStability2026,
  author       = {{OpenAI}},
  title        = {Uniform stability of the spherical {Laughlin} gap},
  year         = {2026},
  howpublished = {Preprint, especially Sec.~7},
  url          = {https://github.com/openai/math/tree/main/preprints/Uniform-Stability-of-the-Spherical-Laughlin-Gap-October-5-2026}
}

@article{Weerasinghe2016,
  author  = {A. Weerasinghe and T. Mazaheri and A. Seidel},
  title   = {Bounds for low-energy spectral properties of center-of-mass conserving positive two-body interactions},
  journal = {Phys. Rev. B},
  volume  = {93},
  pages   = {155135},
  year    = {2016},
  doi     = {10.1103/PhysRevB.93.155135}
}

@article{Moitra2026,
  author  = {S. Moitra and I. {Sodemann Villadiego}},
  title   = {Instability of {Laughlin} {FQH} liquids into gapless power-law correlated states with continuous exponents in ideal {Chern} bands: Rigorous results from plasma mapping},
  journal = {Phys. Rev. B},
  volume  = {113},
  pages   = {L161102},
  year    = {2026},
  doi     = {10.1103/3y87-96dw}
}

@article{Stillinger1968,
  author  = {F. H. Stillinger and R. Lovett},
  title   = {General Restriction on the Distribution of Ions in Electrolytes},
  journal = {J. Chem. Phys.},
  volume  = {49},
  pages   = {1991},
  year    = {1968},
  doi     = {10.1063/1.1670358}
}

@article{Caillol1982,
  author  = {J. M. Caillol and D. Levesque and J. J. Weis and J. P. Hansen},
  title   = {A {Monte Carlo} study of the classical two-dimensional one-component plasma},
  journal = {J. Stat. Phys.},
  volume  = {28},
  pages   = {325},
  year    = {1982},
  doi     = {10.1007/BF01012609}
}

@article{Clerouin1987,
  author  = {J. Cl{\'e}rouin and J.-P. Hansen and B. Piller},
  title   = {Two-dimensional classical electron gas in a periodic field: Delocalization and dielectric-plasma transition},
  journal = {Phys. Rev. A},
  volume  = {36},
  pages   = {2793},
  year    = {1987},
  doi     = {10.1103/PhysRevA.36.2793}
}

@article{Alastuey1988,
  author  = {A. Alastuey and F. Cornu and B. Jancovici},
  title   = {Comment on ``{Two}-dimensional classical electron gas in a periodic field: Delocalization and dielectric-plasma transition''},
  journal = {Phys. Rev. A},
  volume  = {38},
  pages   = {4916},
  year    = {1988},
  doi     = {10.1103/PhysRevA.38.4916}
}

@article{Choquard1989,
  author  = {P. Choquard and others},
  title   = {Ionization and phase diagram of classical {Thomson} atoms on a triangular lattice},
  journal = {Phys. Rev. A},
  volume  = {40},
  pages   = {931},
  year    = {1989},
  doi     = {10.1103/PhysRevA.40.931}
}

@article{Ramakrishnan1979,
  author  = {T. V. Ramakrishnan and M. Yussouff},
  title   = {First-principles order-parameter theory of freezing},
  journal = {Phys. Rev. B},
  volume  = {19},
  pages   = {2775},
  year    = {1979},
  doi     = {10.1103/PhysRevB.19.2775}
}

@article{Coleman1963,
  author  = {A. J. Coleman},
  title   = {Structure of fermion density matrices},
  journal = {Rev. Mod. Phys.},
  volume  = {35},
  pages   = {668},
  year    = {1963},
  doi     = {10.1103/RevModPhys.35.668}
}

@article{GarrodPercus1964,
  author  = {C. Garrod and J. K. Percus},
  title   = {Reduction of the {$N$}-particle variational problem},
  journal = {J. Math. Phys.},
  volume  = {5},
  pages   = {1756},
  year    = {1964},
  doi     = {10.1063/1.1704098}
}

@article{Erdahl1978,
  author  = {R. M. Erdahl},
  title   = {Representability},
  journal = {Int. J. Quantum Chem.},
  volume  = {13},
  pages   = {697},
  year    = {1978},
  doi     = {10.1002/qua.560130603}
}

@article{Zhao2004,
  author  = {Z. Zhao and B. J. Braams and M. Fukuda and M. L. Overton and J. K. Percus},
  title   = {The reduced density matrix method for electronic structure calculations and the role of three-index representability conditions},
  journal = {J. Chem. Phys.},
  volume  = {120},
  pages   = {2095},
  year    = {2004},
  doi     = {10.1063/1.1636721}
}

@article{Mazziotti2004,
  author  = {D. A. Mazziotti},
  title   = {Realization of Quantum Chemistry without Wave Functions through First-Order Semidefinite Programming},
  journal = {Phys. Rev. Lett.},
  volume  = {93},
  pages   = {213001},
  year    = {2004},
  doi     = {10.1103/PhysRevLett.93.213001}
}

@article{Mazziotti2012,
  author  = {D. A. Mazziotti},
  title   = {Structure of Fermionic Density Matrices: Complete {$N$}-Representability Conditions},
  journal = {Phys. Rev. Lett.},
  volume  = {108},
  pages   = {263002},
  year    = {2012},
  doi     = {10.1103/PhysRevLett.108.263002}
}

@article{Gao2025,
  author  = {Q. Gao and R. A. Lanzetta and P. Ledwith and J. Wang and E. Khalaf},
  title   = {Bootstrapping the Quantum {Hall} Problem},
  journal = {Phys. Rev. X},
  volume  = {15},
  pages   = {031034},
  year    = {2025},
  doi     = {10.1103/PhysRevX.15.031034}
}

@misc{Gao2026,
  author        = {Q. Gao and T. Wang},
  title         = {Solving fractional quantum {Hall} problems with thermodynamic-limit bootstrap},
  year          = {2026},
  eprint        = {2610.21317},
  archivePrefix = {arXiv},
  url           = {https://arxiv.org/abs/2610.21317v2}
}

@article{Rezayi1994,
  author  = {E. H. Rezayi and F. D. M. Haldane},
  title   = {Laughlin state on stretched and squeezed cylinders and edge excitations in the quantum {Hall} effect},
  journal = {Phys. Rev. B},
  volume  = {50},
  pages   = {17199},
  year    = {1994},
  doi     = {10.1103/PhysRevB.50.17199}
}

@article{Bergholtz2006,
  author  = {E. J. Bergholtz and J. Kailasvuori and E. Wikberg and T. H. Hansson and A. Karlhede},
  title   = {Pfaffian quantum {Hall} state made simple: Multiple vacua and domain walls on a thin torus},
  journal = {Phys. Rev. B},
  volume  = {74},
  pages   = {081308(R)},
  year    = {2006},
  doi     = {10.1103/PhysRevB.74.081308}
}

@article{Bergholtz2008,
  author  = {E. J. Bergholtz and A. Karlhede},
  title   = {Quantum {Hall} system in {Tao-Thouless} limit},
  journal = {Phys. Rev. B},
  volume  = {77},
  pages   = {155308},
  year    = {2008},
  doi     = {10.1103/PhysRevB.77.155308}
}

@article{Ardonne2008,
  author  = {E. Ardonne and E. J. Bergholtz and J. Kailasvuori and E. Wikberg},
  title   = {Degeneracy of non-{Abelian} quantum {Hall} states on the torus: Domain walls and conformal field theory},
  journal = {J. Stat. Mech.},
  volume  = {2008},
  pages   = {P04016},
  year    = {2008},
  doi     = {10.1088/1742-5468/2008/04/P04016}
}

@article{Seidel2010,
  author  = {A. Seidel},
  title   = {{$S$}-Duality Constraints on {1D} Patterns Associated with Fractional Quantum {Hall} States},
  journal = {Phys. Rev. Lett.},
  volume  = {105},
  pages   = {026802},
  year    = {2010},
  doi     = {10.1103/PhysRevLett.105.026802}
}

@article{Flavin2011,
  author  = {J. Flavin and A. Seidel},
  title   = {Abelian and Non-{Abelian} Statistics in the Coherent State Representation},
  journal = {Phys. Rev. X},
  volume  = {1},
  pages   = {021015},
  year    = {2011},
  doi     = {10.1103/PhysRevX.1.021015}
}

@article{Voinea2024,
  author  = {C. Voinea and S. Pu and A. Kirmani and P. Ghaemi and A. Rahmani and Z. Papi{\'c}},
  title   = {Deformed {Fredkin} model for the $\nu=5/2$ {Moore-Read} state on thin cylinders},
  journal = {Phys. Rev. Research},
  volume  = {6},
  pages   = {013105},
  year    = {2024},
  doi     = {10.1103/PhysRevResearch.6.013105}
}

@article{Bertsimas2005,
  author  = {D. Bertsimas and I. Popescu},
  title   = {Optimal inequalities in probability theory: A convex optimization approach},
  journal = {SIAM J. Optim.},
  volume  = {15},
  pages   = {780},
  year    = {2005},
  doi     = {10.1137/S1052623401399903}
}

@article{Liang2024,
  author  = {J. Liang and others},
  title   = {Evidence for chiral graviton modes in fractional quantum {Hall} liquids},
  journal = {Nature},
  volume  = {628},
  pages   = {78},
  year    = {2024},
  doi     = {10.1038/s41586-024-07201-w}
}

@article{Weyl1912,
  author  = {H. Weyl},
  title   = {Das asymptotische {Verteilungsgesetz} der {Eigenwerte} linearer partieller {Differentialgleichungen}},
  journal = {Math. Ann.},
  volume  = {71},
  pages   = {441},
  year    = {1912},
  doi     = {10.1007/BF01456804}
}

@article{Gustafson1968,
  author  = {K. Gustafson},
  title   = {The angle of an operator and positive operator products},
  journal = {Bull. Am. Math. Soc.},
  volume  = {74},
  pages   = {488},
  year    = {1968},
  doi     = {10.1090/S0002-9904-1968-11974-3}
}

@article{HarishChandra1957,
  author  = {{Harish-Chandra}},
  title   = {Differential operators on a semisimple {Lie} algebra},
  journal = {Am. J. Math.},
  volume  = {79},
  pages   = {87},
  year    = {1957},
  doi     = {10.2307/2372481}
}

@article{ItzyksonZuber1980,
  author  = {C. Itzykson and J.-B. Zuber},
  title   = {The planar approximation. {II}},
  journal = {J. Math. Phys.},
  volume  = {21},
  pages   = {411},
  year    = {1980},
  doi     = {10.1063/1.524438}
}

@article{Liang2026,
  author  = {B. Liang and W. Qin and Z. Zhang},
  title   = {Topological flat bands and fractional {Chern} insulators in {Rashba} systems with tunable superlattice potentials},
  journal = {Phys. Rev. Lett.},
  volume  = {137},
  pages   = {126604},
  year    = {2026},
  doi     = {10.1103/z4g8-2kwj}
}

@article{Tan2024,
  author  = {T. Tan and A. P. Reddy and L. Fu and T. Devakul},
  title   = {Designing topology and fractionalization in narrow gap semiconductor films via electrostatic engineering},
  journal = {Phys. Rev. Lett.},
  volume  = {133},
  pages   = {206601},
  year    = {2024},
  doi     = {10.1103/PhysRevLett.133.206601}
}

@article{Tang2011,
  author  = {E. Tang and J.-W. Mei and X.-G. Wen},
  title   = {High-temperature fractional quantum {Hall} states},
  journal = {Phys. Rev. Lett.},
  volume  = {106},
  pages   = {236802},
  year    = {2011},
  doi     = {10.1103/PhysRevLett.106.236802}
}

@article{Sun2011,
  author  = {K. Sun and Z. Gu and H. Katsura and S. {Das Sarma}},
  title   = {Nearly flatbands with nontrivial topology},
  journal = {Phys. Rev. Lett.},
  volume  = {106},
  pages   = {236803},
  year    = {2011},
  doi     = {10.1103/PhysRevLett.106.236803}
}

@article{Spanton2018,
  author  = {E. M. Spanton and A. A. Zibrov and H. Zhou and T. Taniguchi and K. Watanabe and M. P. Zaletel and A. F. Young},
  title   = {Observation of fractional {Chern} insulators in a van der {Waals} heterostructure},
  journal = {Science},
  volume  = {360},
  pages   = {62},
  year    = {2018},
  doi     = {10.1126/science.aan8458}
}

@article{Xie2021,
  author  = {Y. Xie and others},
  title   = {Fractional {Chern} insulators in magic-angle twisted bilayer graphene},
  journal = {Nature},
  volume  = {600},
  pages   = {439},
  year    = {2021},
  doi     = {10.1038/s41586-021-04002-3}
}

@article{Reddy2023,
  author  = {A. P. Reddy and F. Alsallom and Y. Zhang and T. Devakul and L. Fu},
  title   = {Fractional quantum anomalous {Hall} states in twisted bilayer {MoTe$_2$} and {WSe$_2$}},
  journal = {Phys. Rev. B},
  volume  = {108},
  pages   = {085117},
  year    = {2023},
  doi     = {10.1103/PhysRevB.108.085117}
}

@article{Wang2024MoTe2,
  author  = {C. Wang and X.-W. Zhang and X. Liu and Y. He and X. Xu and Y. Ran and T. Cao and D. Xiao},
  title   = {Fractional {Chern} insulator in twisted bilayer {MoTe$_2$}},
  journal = {Phys. Rev. Lett.},
  volume  = {132},
  pages   = {036501},
  year    = {2024},
  doi     = {10.1103/PhysRevLett.132.036501}
}

@article{Yu2024,
  author  = {J. Yu and J. Herzog-Arbeitman and M. Wang and O. Vafek and B. A. Bernevig and N. Regnault},
  title   = {Fractional {Chern} insulators versus nonmagnetic states in twisted bilayer {MoTe$_2$}},
  journal = {Phys. Rev. B},
  volume  = {109},
  pages   = {045147},
  year    = {2024},
  doi     = {10.1103/PhysRevB.109.045147}
}

@article{HerzogArbeitman2024,
  author  = {J. Herzog-Arbeitman and others},
  title   = {Moir{\'e} fractional {Chern} insulators. {II}. {First}-principles calculations and continuum models of rhombohedral graphene superlattices},
  journal = {Phys. Rev. B},
  volume  = {109},
  pages   = {205122},
  year    = {2024},
  doi     = {10.1103/PhysRevB.109.205122}
}

@article{Jackson2015,
  author  = {T. S. Jackson and G. M{\"o}ller and R. Roy},
  title   = {Geometric stability of topological lattice phases},
  journal = {Nat. Commun.},
  volume  = {6},
  pages   = {8629},
  year    = {2015},
  doi     = {10.1038/ncomms9629}
}

@article{Claassen2015,
  author  = {M. Claassen and C.-H. Lee and R. Thomale and X.-L. Qi and T. P. Devereaux},
  title   = {Position-momentum duality and fractional quantum {Hall} effect in {Chern} insulators},
  journal = {Phys. Rev. Lett.},
  volume  = {114},
  pages   = {236802},
  year    = {2015},
  doi     = {10.1103/PhysRevLett.114.236802}
}

@article{Estienne2023,
  author  = {B. Estienne and N. Regnault and V. Cr{\'e}pel},
  title   = {Ideal {Chern} bands as {Landau} levels in curved space},
  journal = {Phys. Rev. Research},
  volume  = {5},
  pages   = {L032048},
  year    = {2023},
  doi     = {10.1103/PhysRevResearch.5.L032048}
}

@article{Fujimoto2025,
  author  = {M. Fujimoto and D. E. Parker and J. Dong and E. Khalaf and A. Vishwanath and P. J. Ledwith},
  title   = {Higher vortexability: Zero-field realization of higher {Landau} levels},
  journal = {Phys. Rev. Lett.},
  volume  = {134},
  pages   = {106502},
  year    = {2025},
  doi     = {10.1103/PhysRevLett.134.106502}
}

@article{Nachtergaele2021,
  author  = {B. Nachtergaele and S. Warzel and A. Young},
  title   = {Spectral gaps and incompressibility in a $\nu = 1/3$ fractional quantum {Hall} system},
  journal = {Commun. Math. Phys.},
  volume  = {383},
  pages   = {1093},
  year    = {2021},
  doi     = {10.1007/s00220-021-03997-0}
}

@article{Kull2024,
  author  = {I. Kull and N. Schuch and B. Dive and M. Navascu{\'e}s},
  title   = {Lower bounds on ground-state energies of local {Hamiltonians} through the renormalization group},
  journal = {Phys. Rev. X},
  volume  = {14},
  pages   = {021008},
  year    = {2024},
  doi     = {10.1103/PhysRevX.14.021008}
}

@article{Wang2024Cert,
  author  = {J. Wang and J. Surace and I. Fr{\'e}rot and B. Legat and M.-O. Renou and V. Magron and A. Ac{\'i}n},
  title   = {Certifying ground-state properties of many-body systems},
  journal = {Phys. Rev. X},
  volume  = {14},
  pages   = {031006},
  year    = {2024},
  doi     = {10.1103/PhysRevX.14.031006}
}

@article{Liu2015,
  author  = {Z. Liu and R. N. Bhatt and N. Regnault},
  title   = {Characterization of quasiholes in fractional {Chern} insulators},
  journal = {Phys. Rev. B},
  volume  = {91},
  pages   = {045126},
  year    = {2015},
  doi     = {10.1103/PhysRevB.91.045126}
}

@article{Liou2019,
  author  = {S.-F. Liou and F. D. M. Haldane and K. Yang and E. H. Rezayi},
  title   = {Chiral gravitons in fractional quantum {Hall} liquids},
  journal = {Phys. Rev. Lett.},
  volume  = {123},
  pages   = {146801},
  year    = {2019},
  doi     = {10.1103/PhysRevLett.123.146801}
}

@article{Nakamura2020,
  author  = {J. Nakamura and S. Liang and G. C. Gardner and M. J. Manfra},
  title   = {Direct observation of anyonic braiding statistics},
  journal = {Nat. Phys.},
  volume  = {16},
  pages   = {931},
  year    = {2020},
  doi     = {10.1038/s41567-020-1019-1}
}

@article{Bartolomei2020,
  author  = {H. Bartolomei and others},
  title   = {Fractional statistics in anyon collisions},
  journal = {Science},
  volume  = {368},
  pages   = {173},
  year    = {2020},
  doi     = {10.1126/science.aaz5601}
}

\end{document}